\documentclass{iopjournal-preprint} %

\makeatletter
\newif\ifiopjournal
\@ifclassloaded{iopjournal}{\iopjournaltrue}{}
\@ifclassloaded{iopjournal-preprint}{\iopjournaltrue}{}
\makeatother

\expandafter\let\csname equation*\endcsname\relax
\expandafter\let\csname endequation*\endcsname\relax
\usepackage{amsmath}

\usepackage[T1]{fontenc}
\usepackage[utf8]{inputenc} 
\usepackage{graphicx}
\ifiopjournal\else\usepackage[hidelinks]{hyperref}\fi %
\usepackage{etoolbox}
\usepackage[version=3]{mhchem}
\usepackage{amssymb}
\newcommand{\degree}{\ensuremath{{}^{\circ}}}
\usepackage{longtable}
\usepackage{multirow}
\usepackage{mathtools}
\usepackage{booktabs}

\usepackage{upgreek}

\usepackage{epstopdf}
\makeatletter\def\caption@documentclass{standard}\makeatother %
\usepackage[font={small}]{caption}

\usepackage{color}
\usepackage{xcolor}

\usepackage{graphicx}
\usepackage[labelformat=simple]{subcaption} %

\usepackage{placeins}

\usepackage{mathrsfs}

\usepackage{enumitem}
\usepackage{url}
\usepackage{times}

\usepackage{pgfplots}
\usepgfplotslibrary{groupplots}
\usepgfplotslibrary{fillbetween}
\usepackage{tikz}
\usetikzlibrary{patterns}
\usetikzlibrary{external}
\ifnum\pdfshellescape=1\else\tikzset{external/mode=graphics if exists}\fi %
\usetikzlibrary{spy}

\pgfplotsset{compat=1.18}
\pgfplotsset{
    colormap={violet}{rgb255=(25,25,122) color=(white) rgb255=(238,140,238)}
}

\pgfplotsset{
    colormap={vir_map}{rgb255=(254,188,43) rgb255=(219,92,104) rgb255=(13,8,135)}
}

\usepackage{pgfkeys}
\usetikzlibrary{intersections}
\usetikzlibrary{calc}
\usepackage{listings}

\newlength\Colsep
\newcommand{\ez}{\hat{\vec e}_{z}}

\providecommand{\e}{}\providecommand{\bs}{} %
\renewcommand{\vec}[1]{\boldsymbol{#1}}%

\newcommand{\paren}[1]{\left(#1\right)}
\newcommand{\parenangle}[1]{\left\langle#1\right\rangle}

\newcommand\+{\mkern2mu}

\newcommand{\volInt}[3]{\paren{#1 \+ , #2}_{#3}}

\newcommand{\surInt}[3]{\parenangle{#1 \+ , #2}_{#3}}

\newcommand{\grad}{\textrm{\textbf{grad}}\, }

\renewcommand{\div}{\textrm{div}\, }

\newcommand{\curl}{\textrm{\textbf{curl}}\, }
\newcommand{\curlOnly}{\textrm{\textbf{curl}}}

\renewcommand{\b}{\vec b}

\newcommand{\n}{\vec n}
\newcommand{\h}{\vec h}
\newcommand{\m}{\vec m}

\renewcommand{\e}{\vec e}

\renewcommand{\j}{\vec j}

\newcommand{\dt}{\partial_t}
\newcommand{\ec}{e_{\text{c}}}
\newcommand{\jc}{j_{\text{c}}}
\renewcommand{\bs}{\vec b_{\text{app}}}
\newcommand{\bsS}{b_{\text{app}}} %

\newcommand{\rhoc}{\rho_{\text{c}}}

\renewcommand{\O}{\Omega}

\newcommand{\Oc}{\Omega_{\text{c}}}
\newcommand{\Occ}{\Omega_{\text{c}}^{\text{C}}}

\newcommand{\Osc}{\Omega_{\text{sc}}}
\newcommand{\Onc}{\Omega_{\text{nc}}}

\newcommand{\Gc}{\Gamma_{\text{c}}}
\newcommand{\Gb}{\Gamma_{\text{b}}}
\newcommand{\Gout}{\Gamma_{\text{out}}}

\newcommand{\hpfOnly}{$h$-$\phi$-formulation}

\newcommand{\hsp}{\mathcal{H}}

\newcommand{\vsp}{\mathcal{U}}

\newcommand{\hspz}{\mathcal{H}_{0}}

\usepackage{eso-pic}

\newcommand{\ptot}{p_{\text{tot}}}%
\newcommand{\ptr}{p_{\text{tr}}}%

\newcommand{\phts}{p_{\text{HTS}}}%
\newcommand{\pax}{p_{\text{ax}}}%

\usepackage{color}
\usepackage{xcolor}
\definecolor{myred}{rgb}{0.7,0.15,0.15}
\definecolor{mymaincolor}{rgb}{0.24, 0.36, 0.64}
\definecolor{mysecondcolor}{rgb}{0.21, 0.64, 0.87}
\definecolor{myblue}{rgb}{.2,0.45,0.5} %
\definecolor{myorange}{rgb}{0.78,0.6,0.3}
\definecolor{mygreen}{rgb}{.2,0.38,0.16}
\definecolor{myalert}{rgb}{0.97,0.09,0.21}
\definecolor{myformulation}{rgb}{0.33, 0.29, 0.31}
\definecolor{myformulation_back}{rgb}{1, 0.97, 0.91}
\definecolor{hf}{rgb}{0.93, 0.57, 0.13} %
\definecolor{hf_2}{rgb}{1.0, 0.89, 0.77} %
\definecolor{hf_3}{rgb}{1.0, 0.22, 0.0} %
\definecolor{hf_4}{rgb}{1.0, 0.4, 0.1} %
\definecolor{burlywood}{rgb}{0.87, 0.72, 0.53}
\definecolor{burntorange}{rgb}{0.8, 0.33, 0.0}
\definecolor{burntsienna}{rgb}{0.91, 0.45, 0.32}
\definecolor{af}{rgb}{0.4, 0.53, 0.34}
\definecolor{af_2}{rgb}{0.74, 0.77, 0.47}
\definecolor{af_3}{rgb}{0.12, 0.3, 0.17}
\definecolor{af_4}{rgb}{0.03, 0.34, 0.25}
\definecolor{haf}{rgb}{0.6, 0.51, 0.48}
\definecolor{haf_2}{rgb}{1, 0.97, 0.91}
\definecolor{taf}{rgb}{0, 0.55, 0.5}
\definecolor{ajf}{rgb}{0.29, 0.59, 0.82}
\definecolor{hbf}{rgb}{0.87, 0.36, 0.51}
\definecolor{prussianblue}{rgb}{0.0, 0.19, 0.33}
\definecolor{regalia}{rgb}{0.32, 0.18, 0.5}
	
\definecolor{myred}{rgb}{0.7,0.15,0.15}
\definecolor{mygreen}{rgb}{0.13,0.55,0.13}
\definecolor{myblue}{rgb}{0.25,0.41,0.88}

\definecolor{darkblue}{rgb}{0,0,0.54}
\definecolor{halfblack}{rgb}{0.5,0.5,0.5}

\definecolor{col_hyst}{RGB}{10, 144, 144}
\definecolor{col_eddy}{RGB}{255, 140, 0}
\definecolor{col_IF}{RGB}{0, 100, 0}
\definecolor{col_IS}{RGB}{139, 0, 0}
\definecolor{col_ohm}{RGB}{255, 0, 255}

\definecolor{vir_0}{rgb}{0.993248, 0.906157, 0.143936}
\definecolor{vir_1}{rgb}{0.565498, 0.84243 , 0.262877}
\definecolor{vir_2}{rgb}{0.20803 , 0.718701, 0.472873}
\definecolor{vir_3}{rgb}{0.128729, 0.563265, 0.551229}
\definecolor{vir_4}{rgb}{0.190631, 0.407061, 0.556089}
\definecolor{vir_5}{rgb}{0.267968, 0.223549, 0.512008}
\definecolor{vir_6}{rgb}{0.267004, 0.004874, 0.329415}

\definecolor{bw_6}{rgb}{0.05, 0.03, 0.53}
\definecolor{bw_5}{rgb}{0.42, 0.  , 0.66}
\definecolor{bw_4}{rgb}{0.69, 0.17, 0.56}
\definecolor{bw_3}{rgb}{0.88, 0.39, 0.38}
\definecolor{bw_2}{rgb}{0.99, 0.65, 0.21}
\definecolor{bw_1}{rgb}{0.94, 0.98, 0.13}

\definecolor{figInk}{HTML}{1E2328}
\definecolor{figMuted}{HTML}{6B737C}
\definecolor{figRule}{HTML}{DDE2E6}
\definecolor{figBand}{HTML}{E6EAED}
\definecolor{figHTS}{HTML}{2F6DB5}
\definecolor{figTr}{HTML}{E0782F}
\definecolor{figAx}{HTML}{B02B8F}
\definecolor{figMark}{HTML}{C0392B}
\definecolor{sw1}{HTML}{C2AB2C}
\definecolor{sw2}{HTML}{41994C}
\definecolor{sw3}{HTML}{066E73}
\definecolor{sw4}{HTML}{1E3976}
\definecolor{sw5}{HTML}{170E27}
\pgfplotsset{
    paper/.style={
        axis lines*=box, axis line style={figMuted, line width=0.5pt},
        tick style={figMuted, line width=0.4pt}, major tick length=2.5pt, minor tick length=1.3pt,
        grid=major, major grid style={figRule, line width=0.35pt},
        tick label style={font=\footnotesize, text=figInk}, label style={font=\small, text=figInk},
        title style={font=\small, text=figInk}, every axis title/.style={at={(0.5,1)}, above, yshift=-0.02cm},
        legend style={font=\footnotesize, text=figInk, draw=none, fill=none, /tikz/every even column/.append style={column sep=0.6em}},
        legend cell align=left, unbounded coords=jump,
        every axis plot/.append style={line width=1pt},
    },
    refmarks/.style={only marks, mark=o, mark size=1.4pt, mark options={solid, line width=0.6pt}},
    circuit/.style={dash pattern=on 4pt off 1.5pt on 1pt off 1.5pt},
    points/.style={only marks, mark size=1.9pt, mark options={draw=white, line width=0.3pt}},
    colormap={loss_map}{rgb255=(244,248,247) rgb255=(198,225,220) rgb255=(134,192,187) rgb255=(66,152,153) rgb255=(6,110,115) rgb255=(6,75,88)},
    colormap={ratio_map}{rgb255=(84,48,5) rgb255=(140,81,10) rgb255=(191,129,45) rgb255=(223,194,125) rgb255=(246,232,195) rgb255=(245,245,245) rgb255=(199,234,229) rgb255=(128,205,193) rgb255=(53,151,143) rgb255=(1,102,94) rgb255=(0,60,48)},
    papermap/.style={paper, scale only axis, width=5.4cm, height=5.4cm, xmin=0.01, xmax=1000, ymin=2, ymax=20, grid=none,
        xtick={0.01,0.1,1,10,100,1000}, ytick={2,3,5,7,10,14,20}, yticklabels={}, minor y tick style={draw=none},
        xlabel={$1/\tau_\text{d}$ (s$^{-1}$)}, axis on top, clip=false},
    mapbar/.style={width=0.18cm, axis lines*=box, axis line style={figMuted, line width=0.4pt}, tick label style={font=\footnotesize, text=figInk}, ylabel style={font=\small, text=figInk}, title style={font=\footnotesize, text=figInk}},
    maplabel/.style={only marks, mark=none, nodes near coords, point meta=explicit symbolic,
        every node near coord/.style={font=\scriptsize, anchor=center, text=figInk, fill=white, fill opacity=0.75, text opacity=1, inner sep=0.8pt}},
    contour/.style={figInk, line width=0.45pt},
}

\begin{document}

\newcommand{\paperkeywords}{AC loss, stacked-tape cable, coupling loss, finite element method.}
\ifiopjournal
\newcommand{\corresp}{$^{*}$}
\articletype{Paper}
\else
\newcommand{\corresp}{\footnote{Author to whom any correspondence should be addressed.}}
\fi
\title{Coupling currents and transient loss in stacked-tape cables: the distributed CATI method}

\author{Julien~Dular$^{1,2}$\corresp, Carol~Halvarsson$^{2}$, Louis~Denis$^{1}$, Erik~Schnaubelt$^{2}$, Mariusz~Wozniak$^{2}$%
}

\ifiopjournal
\affil{$^1$ University of Liège, Belgium}

\affil{$^2$ CERN, Geneva, Switzerland}

\affil{$^*$ Author to whom any correspondence should be addressed.}

\email{julien.dular@uliege.be}

\else
\address{$^1$ University of Liège, Belgium\\ $^2$ CERN, Geneva, Switzerland}
\ead{julien.dular@uliege.be}
\vspace{10pt}
\begin{indented}
\item[]\today
\end{indented}
\fi

\begin{abstract}
Stacks of high-temperature superconducting (HTS) tapes, twisted or not, are potential cables for high-field accelerator and fusion magnets. In transient conditions, their loss depends on currents that couple the tapes through the contacts and the normal conducting layers. We propose the distributed coupled axial and transverse currents (CATI) method for twisted stacked-tape cables. It couples 2D models of the axial and transverse currents along the twist pitch, over the whole conducting domain, and accounts at once for the screening currents in the HTS layers, the eddy currents in the normal conducting layers, the coupling currents and the transport current. We show that the method reproduces the limits of fully uncoupled tapes at low rates and fully coupled tapes at high rates, and computes the transition between them in agreement with a reference 3D model within about $1\,\%$ on the loss, while being more than an order of magnitude faster to simulate. We then apply the method to a 40-tape cable under a wide range of discharge rates. We find that the twist pitch length, the contact resistivity and the discharge time affect the loss mainly through the ratio of a coupling time constant to the discharge time constant, which sets where each limit applies and where, in between, the coupling currents must be computed. Finally, we compare the loss of a twisted cable with that of a non-twisted one, far from the terminals and in a uniform field, as a function of the field angle and discharge rate.
\end{abstract}

\ifiopjournal\else
\vspace{1pc}
\fi

\section{Introduction}\label{sec_introduction}

Rare-earth barium copper oxide (ReBCO) coated conductors (tapes) are now produced in large quantities and with reproducible performance~\cite{molodyk2021development}. They are the conductor of choice for compact fusion magnets~\cite{bruzzone2018high,hartwig2024sparc}, and they are considered for the next generation of high-field accelerator magnets, for fields beyond the reach of Nb$_3$Sn conductors and operating temperatures up to 20~K~\cite{hfm2025high,fcc2025feasibility}. For accelerators, many questions are still open~\cite{hfm2025high}. Among them are the magnetization of the conductor, which affects the field quality~\cite{bortot2020numerical}, and the power loss during current and field ramps and discharges.

Magnets operating at high current require cables made of many tapes, and several cable concepts exist~\cite{uglietti2019review}. In Roebel cables, the tapes are cut in a zigzag pattern and transposed~\cite{goldacker2014roebel}. In conductors on round core, they are wound helically on a former~\cite{vanderlaan2019status}. Both concepts distribute the current more evenly among the tapes. In stacked-tape cables, the tapes are stacked on top of each other, possibly soldered, without transposition. The stacks can be twisted, forming twisted stacked-tape cables~\cite{takayasu2012hts,takayasu2016present}. These are building blocks of several fusion cables~\cite{hartwig2020viper,sanabria2024development} and their simple geometry makes them a convenient first case for the method proposed in this paper.

Whether stacks should be twisted, and whether the currents coupling the tapes matter, is still debated. In~\cite{uglietti2020non}, twisting a stack is estimated to reduce its hysteresis loss by less than $36\,\%$ and to have little effect on the current imbalance between the tapes, such that non-twisted stacks are proposed as simpler and more robust designs, from small high-field magnets to large fusion cables. On the other hand, the currents in the normal conducting parts can dominate the loss of cables made of soldered twisted stacks. This was observed for the coupling currents within and, mostly, between the strands of a fusion cable prototype~\cite{bykovsky2018ac}, and for the eddy currents in the copper former of the VIPER cable~\cite{hartwig2020viper}, which had to be partitioned for the pulsed central solenoid of SPARC, giving the PIT VIPER cable~\cite{sanabria2024development}. Measurements of the coupling between the tapes also differ. At 4.2~K, with field rates of the order of 0.1~T/s and the field parallel to the tapes of the non-twisted samples, no coupling was seen in a 27~mm long straight stack of soldered tapes~\cite{sumption2026measurement}, whereas a clear coupling loss was measured in stacked conductors with lengths of 0.3 to 0.5~m, twisted or not~\cite{yagotintsev2020ac}. Besides the length of the sample or its twist pitch, the coupling loss depends on the contact resistance between the tapes, which can vary by more than an order of magnitude between samples~\cite{yagotintsev2020ac,lee2026intertape}.

The coupling currents also grow with the rate of change of the field, and thus matter most in fast transients, such as those of quench protection. Recent protection methods for low-temperature superconducting accelerator magnets heat the coils through the transient loss induced by fast field changes: coupling-loss induced quench (CLIQ) introduces an oscillating current in the coil with a capacitive discharge~\cite{ravaioli2014new,ravaioli2015cliq}, external CLIQ (E-CLIQ) applies a local oscillating field with small external coils~\cite{mulder2023external, hfm2025high}, and energy shift with coupling (ESC) transfers the stored energy to magnetically coupled auxiliary coils, with field changes of hundreds of tesla per second~\cite{Ravaioli2025Shift, ravaioli2025first}. Similar coupling-based quench protection techniques have not yet been applied to full-scale high-temperature superconducting (HTS) magnets, whose protection is more challenging~\cite{hfm2025high} and remains an open topic~\cite{cooley2025roadmaps}. Designing such protection for HTS magnets requires models that predict the transient loss of multi-tape cables, including that of the coupling currents between the tapes.

State-of-the-art numerical models of non-twisted and twisted stacked-tape cables cover this problem only partly. Full 3D models have been used for twisted stacked-tape cables, including contact resistances at the current terminations~\cite{kruger2015three}, and for the coupling currents between soldered tapes or striated filaments~\cite{pardo2016three}. Their computational cost, however, makes parametric studies with tens of tapes impractical~\cite{wiseman2026numerical}. The 2D scanning method~\cite{wiseman2025development,wiseman2026magnetization,wiseman2026numerical} considers independent cross-sections along the twist pitch, which is fast and accurate for the loss in the HTS layers. The cross-sections are however not connected along the cable, and only the HTS layers are modelled, the tapes being considered as electrically insulated~\cite{wiseman2026numerical}. This method therefore gives the uncoupled limit, and cannot represent the coupling currents between the tapes driven by the twist. As noted in~\cite{wiseman2026numerical}, the electrical contact between the tapes not only adds a coupling loss, but can also increase the hysteresis loss, and the extent to which this happens in stacked-tape cables is not yet clear. Circuit and network models represent coupling and current sharing with lumped parameters~\cite{bykovsky2018ac,kang2023current,macchiagodena2026circuit}, and analytical formulae cover limit regimes~\cite{takayasu2012hts,macchiagodena2023analytical,macchiagodena2024analytical}. What is still missing is an efficient model that accounts at the same time for the loss in the HTS layers, the eddy currents in the normal conducting layers, and the coupling currents through the contacts and the normal conducting layers.

In this paper, we propose a finite element method that captures all these effects at the cost of a few coupled 2D models, and that can be used to compare the behaviour of twisted and non-twisted stacked-tape cables. The starting point is the coupled axial and transverse currents (CATI) method that was initially proposed for twisted multifilamentary strands~\cite{dular2024coupled} and adapted for Rutherford cables~\cite{dular2024simulation}. In its original form~\cite{dular2024coupled}, it consists of a pair of 2D models, one for the axial currents and one for the transverse currents, coupled through circuit equations linking the net currents and voltages of the superconducting subdomains. Extending it to twisted stacked-tape cables requires two modifications. First, the cable must be represented by several pairs of 2D models, or slices, along one twist pitch to capture the rotation, as done in~\cite{halvarsson2026finite}. Second, to account correctly for the contacts between the tapes, the slices must be coupled pointwise over the whole conducting domain, instead of through global circuit equations for the superconducting subdomains only. Otherwise, as shown in Section~\ref{sec:verif_linear_circuit}, eddy currents can return through another tape without crossing the contacts, which causes large errors.

We call this new method the distributed CATI method. After describing the cables and the loss contributions in Section~\ref{sec:stacked_tape_cables}, we derive the method from the 3D equations in Section~\ref{sec:method}. In Section~\ref{sec:verification}, we verify it, first with linear materials against an exact reference, then with nonlinear HTS layers against the two limits of uncoupled and coupled tapes, and against a 3D model of one twist pitch in the transition between them. In Section~\ref{sec:discussion}, we apply it to a 40-tape cable at 4.2~K, in discharges with time constants from 1~ms to 100~s, spanning situations from fast quench protection to slow energy extraction. We determine when the coupling currents must be computed, and we compare the loss in twisted and non-twisted cables.

The material properties, the sampling error of the field angle and the transverse loss at low rates are given in Appendices~\ref{app:materials}, \ref{app:starting_angle} and~\ref{app:closed_form}. The models are implemented in the free and open-source framework FiQuS~\cite{vitrano2023open}, with GetDP~\cite{getdp} and Gmsh~\cite{gmsh}. Input files for the simulations are provided online\footnote{Available online: \url{https://gitlab.cern.ch/steam/analyses/tstc-cati-model}, for FiQuS release 2026.12.0 and CERNGetDP release 2026.12.2 (a copy of GetDP with additional functions).}.

\section{Stacked-tape cables}\label{sec:stacked_tape_cables}

\begin{figure}[!ht]
\begin{center}
\includegraphics[width=\linewidth]{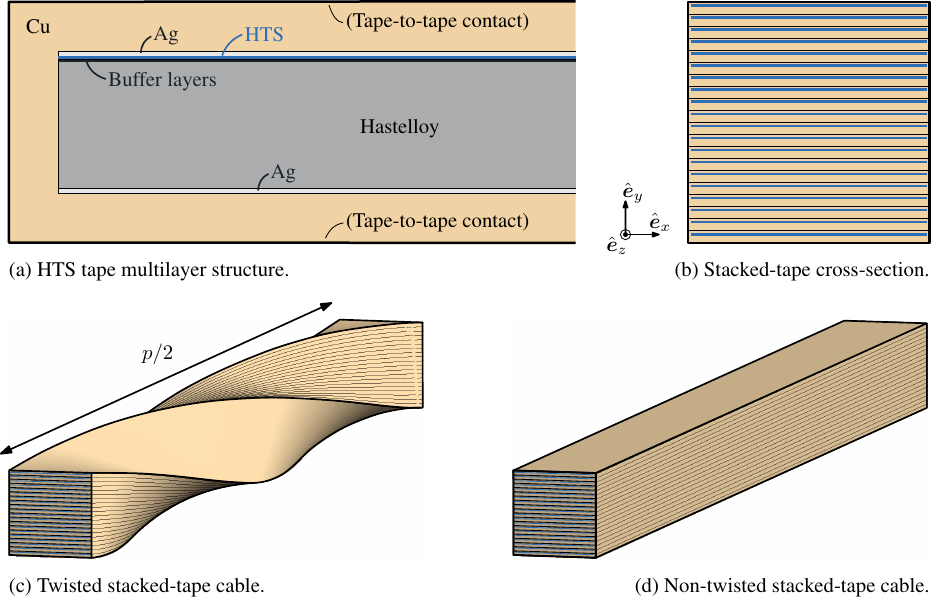}
\caption{Geometry of the HTS tape, of the twisted and non-twisted stacked-tape cables, and conventions for the coordinate axes. Illustrative example with $N=20$ tapes. In (b), (c), and (d), the individual normal conducting layers are not represented explicitly for better visibility, but they are part of the numerical model (Table~\ref{tab:test_cases_geometry}).}
\label{tape_stack_geometry}
\end{center}
\end{figure}

We consider stacks of HTS tapes such as those represented in Fig.~\ref{tape_stack_geometry}. The HTS tapes are multilayer structures made of a thin HTS layer in direct contact with normal conducting materials, except on the substrate side, from which the HTS layer is separated by thin oxide buffer layers~\cite{molodyk2021development}, which are assumed to be electrically insulating~\cite{xue2024current}. Tapes are stacked on top of each other in direct contact and possibly soldered, which allows current to flow between the tapes across their contact surfaces. The stack of tapes can either be twisted, with twist pitch length $p$ (m), or non-twisted. We simply call the resulting cables \textit{twisted cables} and \textit{non-twisted cables} in the rest of this paper. We also refer to fields aligned with the main cable direction $\ez$ as \textit{axial} fields, and to those perpendicular to it as \textit{transverse} fields.

When the cable is subject to a time-varying applied field $\bs$ or a transport current $I_\text{t}$, or a combination of both, a current density distribution develops in it. The current density distribution is typically non-uniform and causes field distortion, power loss and changes in inductance. The total instantaneous power loss per unit length $\ptot$ (W/m) is a direct function of the overall current density and electric field distributions, but it is convenient to split the total loss into different contributions~\cite{campbell1982general} to facilitate interpretation of the results. We decompose the loss into three contributions: (i)~the loss in the HTS layers, $\phts$, (ii)~the axial loss, $\pax$, associated with axial currents flowing in the normal conducting parts of the cable, such as eddy currents or transport currents near and above the critical current, and (iii)~the transverse (or coupling) loss, $\ptr$, associated with transverse currents in the normal conducting parts of the cable, including across the contact interfaces between the tapes. The total loss $\ptot$ is the sum of these contributions:
\begin{align}\label{eq_lossDecomposition}
\ptot = \phts + \pax + \ptr.
\end{align}

\section{Distributed CATI method}\label{sec:method}

The CATI method solves separately for axial currents (AI) and transverse currents (TI), with 2D finite element models, and couples them along the conductor, using the periodicity of its geometry. It was proposed for multifilamentary strands in~\cite{dular2024coupled}, based on ideas from~\cite{satiramatekul2007magnetization}, with a coupling through circuit equations for the net currents and voltages of the superconducting regions. For twisted cables, we need to adapt it for two reasons.

\begin{figure}[!ht]
\begin{center}
\includegraphics[width=0.85\linewidth]{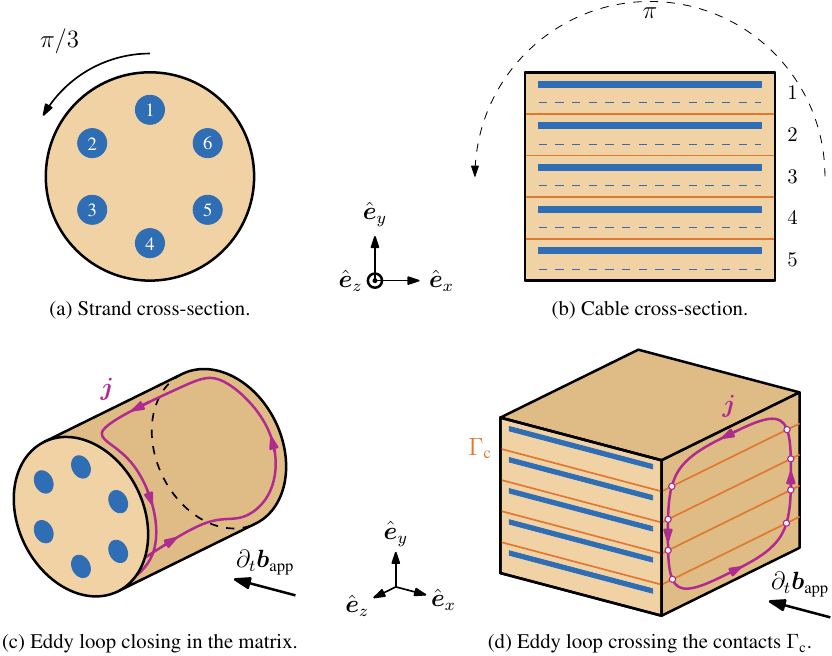}
\caption{Two differences between a multifilamentary strand (left) and a twisted cable (right) that motivate the distributed CATI method. Blue regions are superconducting, beige regions are normal conducting. (a)~The strand cross-section is invariant under a rotation by $\pi/3$, up to a permutation of the filaments. (b)~The cross-section of the twisted cable is only invariant under a full rotation by $2\pi$ (it is only approximately invariant under a rotation by $\pi$, see dashed segments). (c)~In a strand, an eddy current loop $\j$ induced by a transverse field variation $\dt\bs$ closes through the continuous matrix. (d)~In a twisted cable, a similar loop must cross the contact surfaces $\Gc$ (white dots) to close.}
\label{cati_motivation}
\end{center}
\end{figure}

First, the cross-section of the twisted cable is only invariant under a full rotation by $2\pi$, giving a periodicity length of a full pitch, whereas the cross-section of a multifilamentary strand is typically invariant under a rotation by $\pi/3$, see Fig.~\ref{cati_motivation}(a) and (b). To represent the evolution of the fields along the cable, several AI and TI models must be staggered along its axis, each representing a slice of it.

Second, the different tapes are separated by contact surfaces. An eddy current loop that flows in the normal conducting layers of one tape and returns in those of another tape must cross these contacts to close itself, and that crossing must be described by the TI model (Fig.~\ref{cati_motivation}(c) and (d)). Such an effect is absent in the CATI method of~\cite{dular2024coupled}, in which only the currents and voltages of the \textit{superconducting} parts are coupled through the TI problem, while the eddy current loops only enter the AI problem. This is a reasonable approximation for a continuous matrix (the resistance along the transverse path closing the eddy current loops is small compared to the resistance along the axial path), but not for a cable with contact surfaces. To account for this, we couple the AI and TI models in a distributed way, i.e., pointwise over the whole conducting domain. We refer to the resulting method as the distributed CATI method. For clarity, we refer to the original method of~\cite{dular2024coupled} as the circuit CATI method.

\subsection{Cross-section and slices}\label{sec:slices}

\begin{figure}[!ht]
\begin{center}
\includegraphics[width=0.55\linewidth]{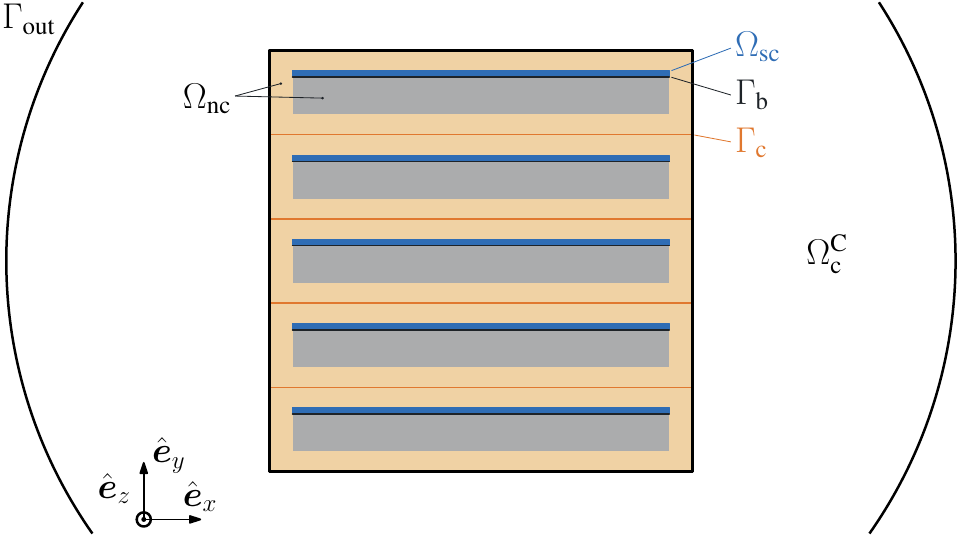}
\caption{Computational domain for one cross-section of the twisted cable. The conducting domain $\Oc$ is the union of $\Osc$ and $\Onc$. The normal conducting domain $\Onc$ includes the substrates (grey) and the other normal conducting layers (beige), which are not represented individually. Example with a cable of $N=5$ tapes, not to scale.}
\label{cable_5_tapes_geometry}
\end{center}
\end{figure}

The 2D computational domain $\O$ includes the cable cross-section as a conducting domain $\Oc$, and the surrounding medium, modelled as air, as a non-conducting domain $\Occ$. This is shown in Fig.~\ref{cable_5_tapes_geometry}. The cable cross-section is decomposed into two parts: (i) the union of all HTS layers, $\Osc = \cup_{i=1}^N \Omega_{\text{sc},i}$, and (ii) the remaining regions of the cable cross-section, $\Onc$, which are normal conducting. We denote the contact surfaces between the tapes by $\Gc$, and the interfaces between the HTS layers and their substrates, which represent the buffer layers, by $\Gb$. The computational domain $\O$ is bounded by a circular boundary $\Gout$.

\begin{figure}[!ht]
\begin{center}
\includegraphics[width=0.86\linewidth]{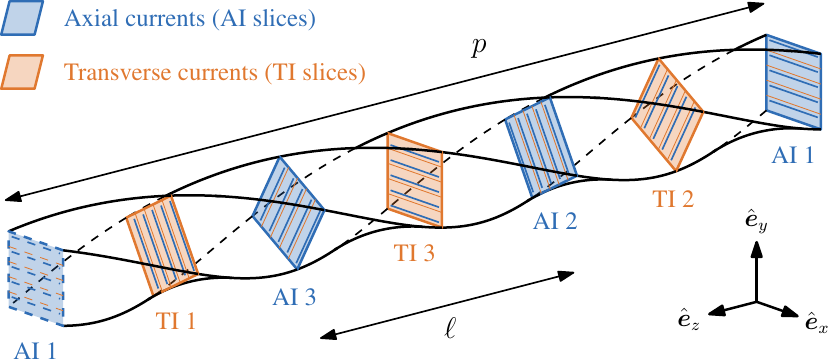}
\caption{AI and TI slices along one twist pitch, for $K=3$ on a twisted cable with $N=5$ tapes. TI slice $k$ lies between AI slices $k-1$ and $k$, and consecutive AI slices are separated by $\ell = p/K$. The dashed AI slice is AI slice $1$ shifted by one pitch length, which closes the periodic chain. On each slice, the HTS layers are in blue and the contact surfaces $\Gc$ are the thin orange lines. Tape thickness is artificially increased for better visibility. The axes are those of the frame of the tapes at AI slice 1.}
\label{cati_slices}
\end{center}
\end{figure}

We sample the evolution of the fields along the cable with $K$ cross-sections for the AI model, referred to as AI slices, evenly distributed over one twist pitch and separated by a distance $\ell = p/K$, and $K$ cross-sections for the TI model, referred to as TI slices, staggered between the AI slices. The TI slice $k$ is at the middle position between AI slices $k-1$ and $k$, as shown in Fig.~\ref{cati_slices}. Each slice therefore represents a section of length $\ell$ of the cable. Indices are periodic over the pitch: AI/TI slice $K+1$ is AI/TI slice $1$. The number of slices $K$ is a key parameter of the method, whose choice results from a trade-off between accuracy and computational cost, which both increase with $K$.

We work in a frame attached to the tapes, which rotates with them along the cable axis $\ez$. In this frame, all slices share the same geometry, and the AI slices differ only in the direction of the applied field. In AI slice $k$, a uniform transverse applied field $\bs(t)$ of fixed direction is at an angle
\begin{align}
\theta_k = \theta_1 + \frac{2\pi (k-1)}{K}
\end{align}
with the normal to the wide surface of the tapes (simply called the normal to the tapes in the following), where the starting angle $\theta_1$ of the first AI slice is a free parameter. Its influence is assessed in Section~\ref{sec:verif_slices} and Appendix~\ref{app:starting_angle}.

In reality, the tapes are tilted with respect to $\ez$, by an angle that increases with the distance to the cable axis. For a typical twist pitch length $p\gtrsim 120$~mm and cable cross-section of about $4\times 4$~mm, the tilt angle of the extreme tape corners is at most about $8.5\degree$, so that the tapes are at most about $1/\cos(8.5\degree) - 1 = 1.1\,\%$ longer than the cable. We neglect this tilt, and assume that axial currents flow along $\ez$ and transverse currents in the $x$-$y$ plane. The resulting model error is assessed in Section~\ref{sec:verif_linear}, against a reference model that does not make this assumption on the current flow direction. In the following, $x$ and $y$ are the coordinates in the frame of the tapes, and $\partial_z$ is the derivative at a fixed position in this frame.

Extruding the rectangular cross-section along the twist is also an approximation. In a real twisted cable, the tapes are rotated rather than extruded, and keep their nominal thickness perpendicular to their surface. The extruded tapes are thinner than real ones by the factor $1/\sqrt{1+(2\pi\xi/p)^2}$ at a distance $\xi$ from the centre of their width, i.e., by about $0.5\,\%$ at the tape edges for $p = 0.12$~m.

\subsection{From the 3D equations to the slice models}\label{sec:equations}

The fields are governed by Maxwell's equations in the magnetodynamic (or magneto-quasistatic) regime:
\begin{equation}\label{eq_MQS}
\left\{\begin{aligned}
\div\b &= 0,\\
\curl\h &= \j,\\
\curl\e &= -\dt \b,
\end{aligned}\right. \quad \text{with} \quad  \left\{\begin{aligned}
\b &= \mu\, \h,\\
\e &= \rho\, \j,
\end{aligned}\right.
\end{equation}
where $\b$, $\h$, $\j$, $\e$, $\mu$, and $\rho$ are the magnetic flux density (T), the magnetic field (A/m), the current density (A/m$^2$), the electric field (V/m), the permeability (H/m), and the resistivity ($\Omega$m), respectively. We take $\mu = \mu_0 = 4\pi \times 10^{-7}$~H/m in the whole domain. In $\Occ$, $\rho \to \infty$ and $\j = \vec 0$. In $\Osc$, the resistivity follows a power law~\cite{rhyner1993magnetic}:
\begin{align}\label{eq_powerLaw}
\rho(\j, \b) = \frac{\ec}{\jc(\b)} \paren{\frac{\|\j\|}{\jc(\b)}}^{n-1},
\end{align}
with $\ec = 10^{-4}$~V/m, $n$ the power index, and $\jc(\b)$ the critical current density (A/m$^2$). Assuming a constant thermal and mechanical environment, the critical current density depends only on the local field amplitude and on the angle between $\b$ and the normal to the tape. The $\jc(\b)$ model and the resistivities in $\Onc$ are given in Section~\ref{sec:verification} and Appendix~\ref{app:materials}. The power index $n$ is assumed to be constant.

We decompose vector quantities into transverse and axial parts, e.g., $\j = \j_\perp + j_z\,\ez$, and we denote by $\grad_\perp$ and $\div_\perp$ the gradient and divergence in the $x$-$y$ plane. Besides the neglected tilt of the tapes (Section~\ref{sec:slices}), the method assumes that the magnetic field is purely transverse, $\b = \b_\perp$. There is no axial applied field and the magnetic field produced by the transverse currents is neglected, as in~\cite{dular2024coupled}. The validity of this assumption is assessed in Section~\ref{sec:verification}.

With a transverse $\b$, the axial component of Faraday's law reads $(\curl \e_\perp)\cdot\ez = 0$. In each cross-section, the transverse electric field therefore derives from a scalar potential, $\e_\perp = -\grad_\perp v$, and transverse currents are driven by differences of potential, as in an electrokinetic problem (current loops within the cross-section can only appear together with an axial magnetic field, which is neglected). The transverse components of Faraday's law contain the axial electric field and the variation of the transverse electric field along the cable:
\begin{align}\label{eq_faraday_transverse}
\curl (e_z\, \ez) + \ez \times \partial_z \e_\perp = -\dt \b.
\end{align}
With $\e_\perp = -\grad_\perp v$, the second term is $\curl (\partial_z v\, \ez)$. Ohm's law, $e_z = \rho\, j_z$, and Ampère's law for the axial current density then give in $\Oc$
\begin{align}\label{eq_faraday_perp}
\curl \big( (\rho\, j_z + \partial_z v)\, \ez \big) = -\dt(\mu\, \h),\qquad j_z = (\curl \h)\cdot\ez,
\end{align}
with $\curl\h = \vec 0$ in $\Occ$. This equation is the strong form of the AI model, before its discretization along the cable. Without the term $\partial_z v$, Eq.~\eqref{eq_faraday_perp} is the equation of a classical 2D model with axial currents, in which Faraday's law determines the axial electric field up to one constant per conductor, its voltage per unit length. Here, this constant is replaced by a field: the axial derivative of the transverse potential, which can vary over the whole conducting domain.

To obtain the strong form of the TI model, we take the divergence of Ampère's law. With $\div\curlOnly = 0$, this gives current conservation, $\div\j = 0$, i.e.,
\begin{align}\label{eq_div}
\div_\perp \j_\perp = -\partial_z j_z.
\end{align}
A change of the axial current density along the cable is therefore a source of transverse currents. In $\Onc$, $\j_\perp = -\sigma\, \grad_\perp v$, with $\sigma = \rho^{-1}$ the electric conductivity (S/m). The contact surfaces $\Gc$ are described by a contact resistivity $\rhoc$ ($\Omega$m$^2$) and the potential $v$ is allowed to be discontinuous across $\Gc$. With $\n$ a unit normal vector on $\Gc$ and $[\![ v ]\!]$ the jump of $v$ across $\Gc$ in the direction of $\n$, the normal current density through the contact is $\j_\perp\cdot\n = -[\![ v ]\!]/\rhoc$. The buffer layers are insulating, so $v$ is also allowed to be discontinuous across $\Gb$, and we have $\j_\perp\cdot\n = 0$ on $\Gb$, as on the cable boundary.

As in~\cite{dular2024coupled}, the potential $v$ is assumed to be uniform on each HTS layer in the cross-section. This relies on the HTS layer being a much better conductor than the surrounding normal conducting materials. Under this assumption, the transverse current density distribution inside the HTS layers does not need to be described explicitly: the current that HTS layer $i$ receives from its surroundings, per unit length of cable, simply equals the rate of increase of its net axial current along the cable. The validity of this assumption is assessed in Section~\ref{sec:verif_linear}.

Equations~\eqref{eq_faraday_perp} and \eqref{eq_div} are coupled through the axial derivatives $\partial_z v$ and $\partial_z j_z$. We approximate them by centred finite differences on the staggered slices of Section~\ref{sec:slices}. Denoting by $z_k$ the position of AI slice $k$, by $\h_k$ and $j_{z,k} = (\curl \h_k)\cdot \ez$ its fields, and by $v_k$ the potential of TI slice $k$, we write
\begin{align}\label{eq_fd}
\partial_z v\,(z_k) \approx \frac{v_{k+1} - v_k}{\ell},\qquad \partial_z j_z\,(z_k - \ell/2) \approx \frac{j_{z,k} - j_{z,k-1}}{\ell},
\end{align}
with $v_{K+1} = v_1$ and $j_{z,0} = j_{z,K}$. Since all slices share the same geometry in the frame of the tapes, the fields of neighbouring slices are defined on the same cross-section, and the differences~\eqref{eq_fd} are evaluated pointwise, at the same local coordinates in each slice.

\subsection{Weak formulations}\label{sec:weak}

\subsubsection{Axial currents (AI).}
The chosen weak form for the AI model is a 2D \hpfOnly~\cite{bossavit1985two,dular2000dual,dular2019finite}, which is well suited to the power law~\eqref{eq_powerLaw}. It is obtained from Eq.~\eqref{eq_faraday_perp} using the finite differences of Eq.~\eqref{eq_fd}, integrated over the slice length $\ell$ along $\ez$. For slice $k\in\{1,\dots,K\}$, it reads: from an initial solution at $t=0$, find $\h_k\in\hsp(\O)$ such that, for $t>0$ and $\forall \h_k' \in \hspz(\O)$,
\begin{align}\label{eq_AI}
\volInt{\ell\, \dt(\mu\, \h_k)}{\h_k'}{\O} + \volInt{\ell\, \rho\, \curl \h_k}{\curl \h_k'}{\Oc} &+ \volInt{v_{k+1} - v_k}{(\curl \h_k')\cdot\ez}{\Oc}\notag\\
&= \surInt{\ell\, \n\cdot\dt\vec b_{\text{app},k}}{\phi_k'}{\Gout} + V_{\text{t},k}\, \mathcal{I}_{\text{t}}(\h_k'),
\end{align}
where $\volInt{f}{g}{\O}$ (resp. $\surInt{f}{g}{\Gamma}$) denotes the integral over $\O$ (resp. $\Gamma$) of the product of any two scalar or vector fields $f$ and $g$, and $\vec b_{\text{app},k}$ is the applied field seen by AI slice $k$, in the frame of the tapes. The function space $\hsp(\O)$ is the subspace of $H(\curlOnly;\O)$ of the transverse vector fields that are curl-free in $\Occ$, carry the transport current $I_\text{t}$, the same in all slices, and satisfy appropriate boundary conditions. The transport current is imposed in this work, for simplicity. The space $\hspz(\O)$ is the same space with homogeneous conditions.

The two terms on the right-hand side come from the scalar potential of the test function in $\Occ$, $\h_k' = \grad\phi_k'$, which is multivalued if $\h_k'$ carries a net current. We make it single-valued with a cut $\Sigma$, a curve in $\Occ$ from the boundary of the cable to $\Gout$, across which $\phi_k'$ jumps by $\mathcal{I}_{\text{t}}(\h_k')$, the net current through $\Oc$ associated with $\h_k'$. The first term imposes the applied field weakly, through the normal component of $\dt\b$ on $\Gout$, with $\n$ the outward unit normal. It does not depend on the additive constant of $\phi_k'$, as the flux of $\vec b_{\text{app},k}$ through $\Gout$ vanishes. The second term is due to the jump of $\phi_k'$. The voltage $V_{\text{t},k}$ (V) is $\ell$ times the axial electric field at the point where $\Sigma$ meets $\Gout$, i.e., the voltage associated with the transport current over the length $\ell$. The discretization of the function spaces and of the cut is described in Section~\ref{sec:discretization}.

By contrast with~\cite{dular2024coupled}, there is no global voltage for individual conductors in Eq.~\eqref{eq_AI}. Instead, the potential difference between two successive TI slices acts locally, at every point in $\Oc$.

\subsubsection{Transverse currents (TI).}
The TI model describes the electric scalar potential $v_k$ for the transverse current density. Its weak form is obtained from Eq.~\eqref{eq_div} using the finite differences of Eq.~\eqref{eq_fd}, integrated over $\ell$. For slice $k\in\{1,\dots,K\}$, it reads: find $v_k \in \vsp(\Oc)$ such that, $\forall v_k'\in \vsp(\Oc)$,
\begin{align}\label{eq_TI}
\volInt{\ell\, \sigma\, \grad_\perp v_k}{\grad_\perp v_k'}{\Onc} + \surInt{\ell\, \rhoc^{-1} [\![ v_k ]\!]}{[\![ v_k' ]\!]}{\Gc} + \volInt{j_{z,k} - j_{z,k-1}}{v_k'}{\Oc} = 0.
\end{align}
The function space $\vsp(\Oc)$ contains the functions that are in $H^1$ on each side of $\Gc$ and $\Gb$, discontinuous across them, and uniform on each HTS layer. Note that, by contrast with~\cite{dular2024coupled}, the potential is also defined inside the HTS layers, because it enters the coupling term there. With $v_k' = 1$ on HTS layer $i$, the coupling term includes the change of the net axial current of the layer between AI slices $k-1$ and $k$, and the other terms include the current that the layer receives from the normal conducting domain. The surface term on $\Gc$ represents the contact resistance between the tapes, which is usually the main obstacle to transverse current flow in the stack.

The contact resistivity $\rhoc$ enters the model only through this surface term. It does not appear in the AI model, because axial currents flow parallel to $\Gc$ (under the assumptions of the model). Similarly, the buffer layers only enter the TI model, through the discontinuity of $v$ across $\Gb$, without any surface term since no current crosses them. For soldered stacks, $\rhoc$ is small and the transverse resistance is shared between the contacts and the normal conducting layers. For pressed, non-soldered stacks, $\rhoc$ is typically much larger and dominates~\cite{yagotintsev2020ac,lu2017contact}. Non-uniform values of $\rhoc$ can be introduced directly in Eq.~\eqref{eq_TI}.

\subsubsection{Gauge.}
Adding a constant $c_k$ to $v_k$ leaves Eq.~\eqref{eq_TI} unchanged, and changes the coupling terms of Eq.~\eqref{eq_AI} in AI slices $k-1$ and $k$ by $\pm c_k$ times the net current through $\Oc$ of the test function. These changes vanish for test functions without net current, and sum to zero over the pitch for the transport current. The constant is therefore a true gauge. It changes the voltages $V_{\text{t},k}$ of the individual slices, but not their sum over the pitch, which is the voltage seen by the source. We fix it by setting $v_k = 0$ on the HTS layer of the first tape, in every TI slice. Equation~\eqref{eq_TI} is then only tested with functions that vanish on that layer. The missing equation follows from the others: with $v_k' = 1$ everywhere on $\Oc$, Eq.~\eqref{eq_TI} reduces to the equality of the transport currents of AI slices $k-1$ and $k$. Both arguments hold whether the transport current is imposed or not, as for a voltage source or a circuit coupling, provided that it is a single quantity shared by all slices.

The voltages $V_{\text{t},k}$ also depend on the point where $\Sigma$ meets $\Gout$, but their sum over the pitch does not, since the applied fields $\vec b_{\text{app},k}$ of the $K$ slices sum to zero.

\subsubsection{Loss.}
The instantaneous power loss per unit length is obtained by averaging over the slices. The power dissipated in $\Osc$ gives the loss in the HTS layers $\phts$, and the power dissipated in $\Onc$ by axial currents gives the axial loss $\pax$:
\begin{align}\label{eq_loss_AI}
\phts = \frac{1}{K}\sum_{k=1}^K \volInt{\rho\, \curl\h_k}{\curl\h_k}{\Osc},\qquad \pax = \frac{1}{K}\sum_{k=1}^K \volInt{\rho\, \curl\h_k}{\curl\h_k}{\Onc},
\end{align}
computed from the solution of the AI model. The power dissipated by transverse currents, in the normal conducting domain and in the contacts, gives the transverse loss:
\begin{align}\label{eq_loss_TI}
\ptr = \frac{1}{K}\sum_{k=1}^K \paren{\volInt{\sigma\, \grad_\perp v_k}{\grad_\perp v_k}{\Onc} + \surInt{\rhoc^{-1} [\![ v_k ]\!]}{[\![ v_k ]\!]}{\Gc}},
\end{align}
computed from the solution of the TI model.

Note that the two coupling terms in the weak formulations~\eqref{eq_AI}-\eqref{eq_TI} are the transpose of each other, up to the sign. Summed over the slices, the power that they take from the AI models is therefore exactly the power dissipated in the TI models: the coupling neither creates nor dissipates energy, and the total loss equals the power supplied by the sources (transport current and external field) minus the time derivative of the magnetic energy.

\subsection{Length correction}\label{sec:length_correction}

The finite differences~\eqref{eq_fd} are not exact for the variation of the fields imposed by the twist. In the frame of the tapes, the uniform applied field of fixed direction rotates with $z$: its components vary as $\cos(2\pi z/p)$ and $\sin(2\pi z/p)$. For any field of this form, $f(z) = \mathfrak{Re}\big(F\, e^{i 2\pi z/p}\big)$, the centred difference over $\ell$ gives
\begin{align}
\frac{f(z+\ell/2) - f(z-\ell/2)}{\ell} = \frac{\sin(\pi \ell/p)}{\pi\ell/p}\ \partial_z f\,(z),
\end{align}
for all $z\in \mathbb{R}$ and all $F\in \mathbb{C}$. The differences therefore systematically underestimate the derivatives of these first-harmonic fields by a constant factor: $0.827$ for $K=3$, $0.935$ for $K=5$ and $0.980$ for $K=9$. We correct for this, as in~\cite{dular2024coupled}, by replacing the slice length $\ell$ in Eqs.~\eqref{eq_AI} and \eqref{eq_TI} by the corrected length
\begin{align}\label{eq_corr_factor}
\ell^\text{c} = \frac{\sin(\pi \ell/p)}{\pi\ell/p}\, \ell.
\end{align}
The coupling terms are unchanged. This amounts to dividing the differences~\eqref{eq_fd} by $\ell^\text{c}$ instead of $\ell$, which makes them exact for the first harmonic. The voltages $V_{\text{t},k}$ then correspond to the length $\ell^\text{c}$, and the voltage per unit length of the cable is $\sum_k V_{\text{t},k}/(K\ell^\text{c})$. The same factor was obtained in~\cite{dular2024coupled}, with $2\ell$ instead of $\ell$, by averaging sinusoidally varying global quantities.

For linear materials, the correction makes the result independent of $K$. Indeed, with the tilt of the tapes neglected, the equations before the finite differences are invariant along $z$ in the frame of the tapes. With linear materials, their solution is then the sum of a first harmonic in $z$, driven by the applied field~\cite{dular2023helicoidal}, and of a $z$-independent part, driven by the transport current, for which the finite differences vanish exactly. The corrected differences are therefore exact for the whole solution, whatever $K$.

With nonlinear HTS layers, the fields also contain higher harmonics in $z$, which the correction does not treat, and the slices sample the angular dependence of the local loss. These effects decrease with $K$ and are assessed in Section~\ref{sec:verif_slices}.

\subsection{Relation to the circuit coupling}\label{sec:circuit}

The circuit coupling of~\cite{dular2024coupled} is the particular case of the distributed coupling in which the coupling integrals of Eqs.~\eqref{eq_AI} and \eqref{eq_TI} are restricted to the HTS layers. On HTS layer $i$, the potential $v_k$ is uniform, equal to $\tilde V_{k,i}$, so that the restricted terms become
\begin{align}
\volInt{v_{k+1} - v_k}{(\curl\h_k')\cdot\ez}{\Osc} &= \sum_{i=1}^N \big(\tilde V_{k+1,i} - \tilde V_{k,i}\big)\, \mathcal{I}_i(\h_k'),\\
\volInt{j_{z,k} - j_{z,k-1}}{v_k'}{\Osc} &= \sum_{i=1}^N \big(I_{k,i} - I_{k-1,i}\big)\, \tilde{\mathcal V}_i(v_k'),
\end{align}
with $I_{k,i}$ the net current in HTS layer $i$ in AI slice $k$, $\mathcal{I}_i(\h_k')$ the same quantity for the test function, and $\tilde{\mathcal V}_i(v_k')$ the value of the test function on HTS layer $i$. These are the voltage and current laws of the circuit network of~\cite{dular2024coupled}, up to the sign convention of the voltages: the voltage of an HTS layer in an AI slice is the change of its potential between the neighbouring TI slices, and the current that it receives in a TI slice is the change of its net current between the neighbouring AI slices.

The circuit coupling therefore misses the coupling in the normal conducting domain. There, the axial electric field is $\rho\, j_z$, without the term $\partial_z v$, so that the normal conducting layers of all tapes form a single conductor in each AI slice. Moreover, the axial current density in these layers can be distributed differently in each slice, without any transverse current to carry the difference. Eddy current loops such as that of Fig.~\ref{cati_motivation}(d) can then close without crossing the contacts. With the distributed coupling, any change of $j_z$ along the cable in the normal conducting layers is a source in the TI models, and the associated transverse currents cross the contacts and dissipate. The errors of the circuit coupling are assessed in Section~\ref{sec:verif_linear_circuit}.

\subsection{Discretization and implementation}\label{sec:discretization}

The cable cross-section of Fig.~\ref{cable_5_tapes_geometry} is discretized with a 2D mesh generated with Gmsh~\cite{gmsh}. All $K$ AI and $K$ TI slices are described in the frame of the tapes, such that they all share the same mesh, and the AI slices differ only in the direction of the applied field, $\theta_k$. The HTS layers and the normal conducting layers are meshed explicitly. In the HTS layers, we use a structured mesh of quadrangles, with one element across the thickness. Elsewhere, the mesh is made of first-order triangles.

In the AI model, $\h_k$ is discretized with lowest-order Whitney edge functions in $\Oc$, gradients of nodal functions in $\Occ$, and one cohomology basis function~\cite{pellikka2013homology} for the transport current, whose coefficient is $I_\text{t}$ (fixed if the problem is current-driven). The cut $\Sigma$ is the support of the cohomology function, and the discrete potential $\phi_k'$ in the boundary term of Eq.~\eqref{eq_AI} is the nodal potential in $\Occ$, plus, for the cohomology function, a potential with a unit jump across $\Sigma$. The scalar potential in $\Occ$ is gauged by fixing its value at one point. By contrast with the circuit coupling, there are no cohomology functions for the individual HTS layers.

In the TI model, $v_k$ is discretized with nodal functions in $\Onc$. The nodal functions of all the nodes of HTS layer $i$, including those on its boundary, are grouped into one global shape function, whose coefficient is the uniform potential of the layer. This function is defined inside the HTS layer, as required by the coupling term. The discontinuity of $v_k$ across $\Gc$ is represented by additional nodal functions associated with the nodes of $\Gc$, but supported only on the elements on one side of $\Gc$~\cite{dular2003modeling}. Their coefficients are the jumps $[\![ v_k ]\!]$, so that the contact term only involves them. This is equivalent to duplicating the nodes on $\Gc$, without modifying the mesh. The buffer layers $\Gb$ are treated in the same way, with additional functions supported on the substrate side, so that the uniform potential of the HTS layer is unaffected.

The resistivities of the normal conducting materials depend on the magnetic field. In TI slice $k$, they are evaluated with the field of AI slice $k$. Time is discretized with the implicit (backward) Euler method and the nonlinearity of the power law~\eqref{eq_powerLaw} is handled with the Newton--Raphson method~\cite{dular2019finite}. The iterations are stopped when the relative change of the instantaneous power loss between two iterations is smaller than a tolerance, $10^{-6}$ in Section~\ref{sec:verification} and $10^{-5}$ in Section~\ref{sec:discussion}. If the iterations do not converge, the time step is halved and the step is recomputed; after a series of steps that converge quickly, the time step is doubled again, up to its nominal value. The $K$ AI models and the $K$ TI models are assembled into a single system and solved simultaneously at each iteration, with the direct solver MUMPS~\cite{amestoy2000mumps}. The models are implemented in GetDP~\cite{getdp}, within the open-source FiQuS framework~\cite{vitrano2023open}.

\subsection{Summary of the assumptions}\label{sec:assumptions}

The distributed CATI method relies on four assumptions: (i)~the tilt of the tapes with respect to $\ez$ is neglected, (ii)~the magnetic field is transverse, which excludes axial applied fields and neglects the magnetic field of the transverse currents, so that these are driven by differences of potential only, (iii)~the HTS layers are equipotential in the cross-section, and (iv)~the fields are periodic along the cable, with a period equal to the pitch length, which describes a long cable with the same conditions in every pitch, far from its terminals. The errors due to (i), (ii), and (iii) are assessed in Section~\ref{sec:verification}. In addition, the finite differences along the cable introduce a discretization error, which is controlled by $K$. Thermal and mechanical effects are not considered in this paper.

Assumptions (ii) and (iii) are not strict requirements of the method, but are kept for simplicity. The magnetic field of the transverse currents only matters at high frequency, when the skin depth approaches the thickness of the normal conducting layers (Section~\ref{sec:verif_linear}), and its effect could be approximated a posteriori with the dynamic correction of~\cite{dular2024coupled}, adapted to the TI slices. The HTS layers could also be described with a nodal potential, like the normal conducting layers.

Assumption (iv) keeps the unequal sharing of the transport current due to the different inductances of the tapes, which twisting does not remove~\cite{uglietti2020non,michael2026transport}. However, it leaves out the resistances of the terminals, which set how the current is shared among the tapes at low currents~\cite{grilli2015numerical,kang2023current}. It also leaves out the changes of the critical current along the cable, from local defects~\cite{kang2023current} or from the field level along the winding. These changes make the current move between the tapes through the contacts, over a length of the order of a metre in~\cite{kang2023current}.

\section{Model verification}\label{sec:verification}

We verify the distributed CATI method in two steps. In Section~\ref{sec:verif_linear}, we consider linear materials with constant resistivity, for which the helicoidal model of~\cite{dular2023helicoidal} gives an exact reference. This isolates the model error due to the assumptions of Section~\ref{sec:assumptions} and the discretization error along the cable, and shows why the circuit coupling of~\cite{dular2024coupled} is not suited to stacks of tapes. In Section~\ref{sec:verif_nonlinear}, we consider nonlinear materials and discuss the limits of the twisted cable, the number of slices and the starting angle, and we compare the transition between the limits with a 3D model.

Both steps use a stack of 5 tapes, referred to as the thick 5-tape cable, whose geometry is given in Table~\ref{tab:test_cases_geometry}. Its layers are 8 times thicker than those of the more realistic 40-tape cable of Section~\ref{sec:discussion}, so that both stacks have the same amount of superconductor and nearly the same size. With thick layers, visualization of the results is easier and the verification with the 3D model is faster.

The material parameters of the two steps are given in Table~\ref{tab:test_cases_materials}. In the linear verification, the HTS layers are modelled as linear conductors, i.e., Eq.~\eqref{eq_powerLaw} with $n=1$ and a constant $\jc$, and the insulating buffer layers are not modelled, because our implementation of the helicoidal reference model does not include them. In the nonlinear verification, the HTS layers follow the power law~\eqref{eq_powerLaw} with the critical current density $\jc(\b)$ of the fit of~\cite{fleiter2014parameterization} for Fujikura tapes, and the resistivities of copper and silver depend on the magnetic field (Appendix~\ref{app:materials}). A temperature of $4.2$~K is assumed.

\begin{figure}[!ht]
\centering
\includegraphics[width=\linewidth]{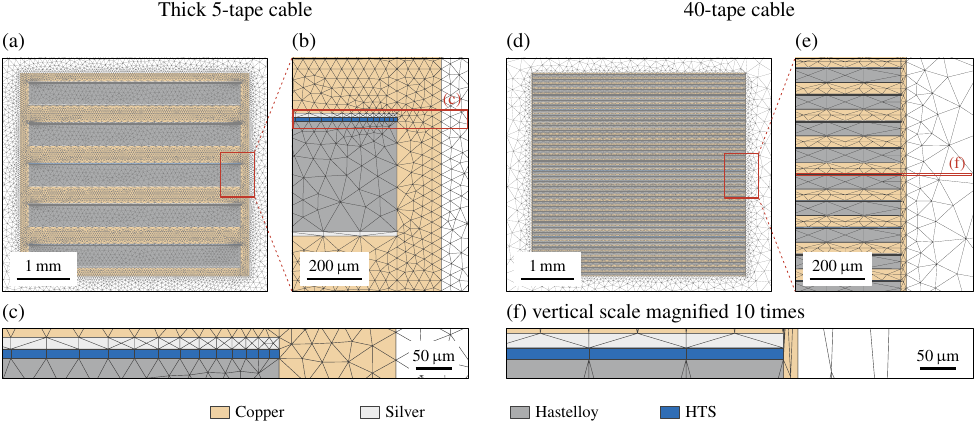}
\caption{Meshes of the thick 5-tape cable (a--c) and of the 40-tape cable (d--f): the stack and the surrounding air (a, d), the edge of the central tapes (b, e), and an HTS layer near the edge (c, f). The HTS layers of the 40-tape cable have 30 uniform quadrangles of $133$~$\upmu$m across their width. The vertical scale of (f) is magnified 10 times.}
\label{fig:mesh}
\end{figure}

In both steps, the applied field is a transverse sinusoidal field, there is no transport current, and we use $K=3$ slices with the length correction, unless stated otherwise. The same mesh is used in both steps (Fig.~\ref{fig:mesh}(a--c)). Each HTS layer has 60 quadrangles across its width, graded from $128$~$\upmu$m in the middle to $13.5$~$\upmu$m at the edges, where the field penetrates first, and one across its thickness. The other layers are meshed with triangles with sides of about $40$~$\upmu$m in the copper, $20$~$\upmu$m in the silver and $70$~$\upmu$m in the substrate.

\begin{table}[!ht]
\centering
\caption{Geometrical parameters of the two test cases. The thick 5-tape cable is used with linear materials in Section~\ref{sec:verif_linear}, and with nonlinear materials in Section~\ref{sec:verif_nonlinear}. The 40-tape cable is used in Section~\ref{sec:discussion} with nonlinear materials. Both stacks are surrounded by air, with an outer boundary at a radius of 60 mm.}
\label{tab:test_cases_geometry}
\small
\begin{tabular}{lcc}
\toprule
 & Thick 5-tape cable & 40-tape cable \\
\midrule
Number of tapes $N$ & 5 & 40 \\
HTS, substrate and silver layer width & $4$~mm & $4$~mm \\
HTS layer thickness & $12.8$~$\upmu$m & $1.6$~$\upmu$m \\
Substrate layer thickness (Hastelloy) & $400$~$\upmu$m & $50$~$\upmu$m \\
Silver layer thickness (top) & $16$~$\upmu$m & $2$~$\upmu$m \\
Silver layer thickness (bottom) & $16$~$\upmu$m & $2$~$\upmu$m \\
Copper coating thickness & $160$~$\upmu$m & $20$~$\upmu$m \\
Stack width $\times$ height & $4.32 \times 3.82$~mm & $4.04 \times 3.82$~mm \\
\bottomrule
\end{tabular}
\end{table}

\begin{table}[!ht]
\centering
\caption{Material parameters in the linear case (thick 5-tape cable, Section~\ref{sec:verif_linear}) and in the nonlinear cases (both cables, Sections~\ref{sec:verif_nonlinear} and~\ref{sec:discussion}, see Appendix~\ref{app:materials} for material properties).}
\label{tab:test_cases_materials}
\small
\begin{tabular}{lcc}
\toprule
 & Linear & Nonlinear \\
\midrule
Resistivity of copper & $2\times 10^{-10}$~$\Omega$m & $\rho_\text{Cu}(\|\b\|)$, RRR $=100$ \\
Resistivity of silver & $2\times 10^{-10}$~$\Omega$m & $\rho_\text{Ag}(\|\b\|)$, RRR $=100$ \\
Resistivity of Hastelloy & $1.25\times10^{-6}$~$\Omega$m & $1.23\times10^{-6}$~$\Omega$m \\
HTS layers & $\ec/\jc = 10^{-13}$~$\Omega$m, $n=1$ & $\jc(\b)$, $n=30$ \\
Buffer layers & not modelled & insulating \\
\bottomrule
\end{tabular}
\end{table}

\subsection{Linear verification}\label{sec:verif_linear}

\subsubsection{Reference model.}
For linear materials and a transverse applied field, the helicoidal model~\cite{dular2023helicoidal} gives the exact solution of the 3D helicoidally symmetric problem of the twisted cable. It uses a helicoidal change of coordinates, in which the geometry of the twisted cable does not depend on the axial coordinate, and the solution is the sum of two modes in $\cos(2\pi z/p)$ and $\sin(2\pi z/p)$. It makes none of the assumptions~(i) to~(iii) of Section~\ref{sec:assumptions}: the tapes are tilted, the magnetic field has all three components, and transverse eddy currents are included. We implemented it in FiQuS, with a contact resistance on $\Gc$. The same mesh as for the distributed CATI model is used (Fig.~\ref{fig:mesh}(a--c)). Like the distributed CATI model, the helicoidal model describes the twisted cable as the extrusion of its cross-section, so that the comparison does not assess this approximation (Section~\ref{sec:slices}).

\subsubsection{Results.}
\begin{figure}[!ht]
\centering
\tikzsetnextfilename{linear_verification}
\begin{tikzpicture}[font=\small]
\begin{groupplot}[paper, group style={group size=3 by 1, horizontal sep=1.5cm}, width=0.345\linewidth, height=5cm,
    xmode=log, xmin=0.1, xmax=10000, xtick={0.1,10,1000}, xticklabels={$0.1$,$10$,$1000$}]
\nextgroupplot[ymode=log, ymin=2, ymax=40, ytick={2,5,10,20}, yticklabels={2,5,10,20}, log ticks with fixed point,
    xlabel={Frequency $f$ (Hz)}, ylabel={Loss per cycle $Q$ (J/m)}, title={(a) Loss, $p = 0.12$~m}]
\addplot[sw1, circuit] table[x=f, y=circ_p0p12]{data/linear_loss_rc0.txt};
\addplot[sw3, circuit] table[x=f, y=circ_p0p12]{data/linear_loss_rc1em10.txt};
\addplot[sw5, circuit] table[x=f, y=circ_p0p12]{data/linear_loss_rc1em08.txt};
\addplot[sw1] table[x=f, y=dist_p0p12]{data/linear_loss_rc0.txt};
\addplot[sw3] table[x=f, y=dist_p0p12]{data/linear_loss_rc1em10.txt};
\addplot[sw5] table[x=f, y=dist_p0p12]{data/linear_loss_rc1em08.txt};
\addplot[sw1, refmarks, mark repeat=2] table[x=f, y=hel_p0p12]{data/linear_loss_rc0.txt};
\addplot[sw3, refmarks, mark repeat=2] table[x=f, y=hel_p0p12]{data/linear_loss_rc1em10.txt};
\addplot[sw5, refmarks, mark repeat=2] table[x=f, y=hel_p0p12]{data/linear_loss_rc1em08.txt};
\nextgroupplot[ymin=-4, ymax=4, ytick={-4,-2,0,2,4}, xlabel={Frequency $f$ (Hz)}, ylabel={Difference (\%)}, ylabel shift=-4pt, title={(b) Difference, $p = 0.12$~m},
    legend columns=3, legend style={at={(0.5,1.15)}, anchor=south}]
\addlegendimage{figInk, refmarks}\addlegendentry{Helicoidal (ref.)}
\addlegendimage{figInk, line width=1pt}\addlegendentry{Distributed CATI}
\addlegendimage{figInk, line width=1pt, circuit}\addlegendentry{Circuit CATI}
\addlegendimage{sw1, line width=2pt}\addlegendentry{$\rhoc = 0$}
\addlegendimage{sw3, line width=2pt}\addlegendentry{$\rhoc = 10^{-10}$~$\Omega$m$^2$}
\addlegendimage{sw5, line width=2pt}\addlegendentry{$\rhoc = 10^{-8}$~$\Omega$m$^2$}
\addplot[sw1, forget plot] table[x=f, y=err_dist_p0p12]{data/linear_loss_rc0.txt};
\addplot[sw3, forget plot] table[x=f, y=err_dist_p0p12]{data/linear_loss_rc1em10.txt};
\addplot[sw5, forget plot] table[x=f, y=err_dist_p0p12]{data/linear_loss_rc1em08.txt};
\nextgroupplot[ymode=log, xmin=7e-3, xmax=0.45, xtick={0.01,0.1}, xticklabels={$0.01$,$0.1$}, ymin=0.007, ymax=1000, ytick={0.01,0.1,1,10,100,1000},
    yticklabels={$0.01$,$0.1$,$1$,$10$,$100$,$1000$}, xlabel={$2\pi r/p$}, ylabel={Largest difference (\%)}, ylabel shift=-4pt, title={(c) All pitch lengths}]
\addplot[figMuted, line width=0.6pt, domain=7e-3:0.45, samples=2, forget plot] {100*x^2};
\node[font=\footnotesize, text=figMuted, anchor=north west, inner sep=1pt] at (axis cs:0.021,0.032) {$\propto (2\pi r/p)^2$};
\addplot[sw1, circuit] table[x expr={sqrt(\thisrow{x})}, y=circ_rc0]{data/linear_error_vs_pitch.txt};
\addplot[sw3, circuit] table[x expr={sqrt(\thisrow{x})}, y=circ_rc1em10]{data/linear_error_vs_pitch.txt};
\addplot[sw5, circuit] table[x expr={sqrt(\thisrow{x})}, y=circ_rc1em08]{data/linear_error_vs_pitch.txt};
\addplot[sw1] table[x expr={sqrt(\thisrow{x})}, y=dist_rc0]{data/linear_error_vs_pitch.txt};
\addplot[sw3] table[x expr={sqrt(\thisrow{x})}, y=dist_rc1em10]{data/linear_error_vs_pitch.txt};
\addplot[sw5] table[x expr={sqrt(\thisrow{x})}, y=dist_rc1em08]{data/linear_error_vs_pitch.txt};
\end{groupplot}
\end{tikzpicture}
\caption{Linear verification on the thick 5-tape cable, $K=3$ with length correction, for three contact resistivities. (a)~Loss per cycle of the helicoidal reference model and of the distributed and circuit CATI methods, for $p = 0.12$~m. (b)~Relative difference of the distributed CATI method with the reference, for $p = 0.12$~m. (c)~Largest relative difference of both CATI methods with the reference over the frequency range, as a function of $2\pi r/p$, for $p$ from $1.92$~m (left) to $0.06$~m (right). Thin grey line: $100\,(2\pi r/p)^2$.}
\label{fig:linear}
\end{figure}
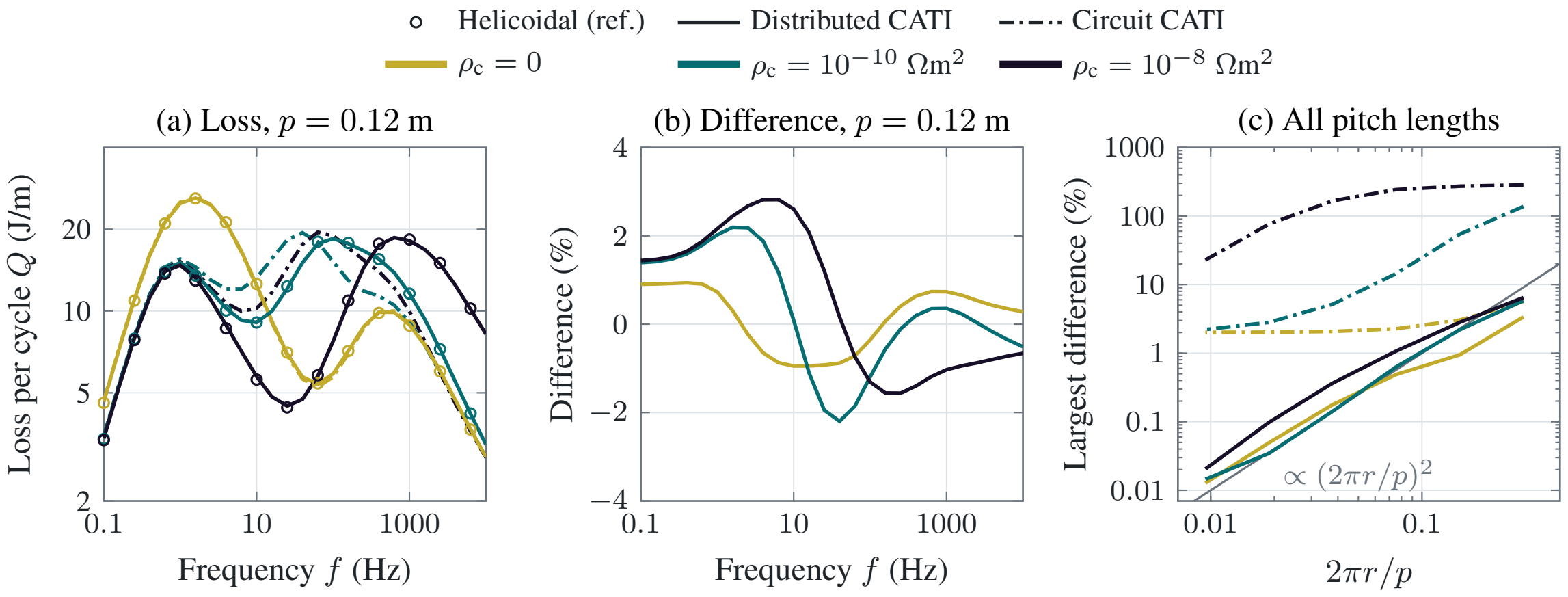

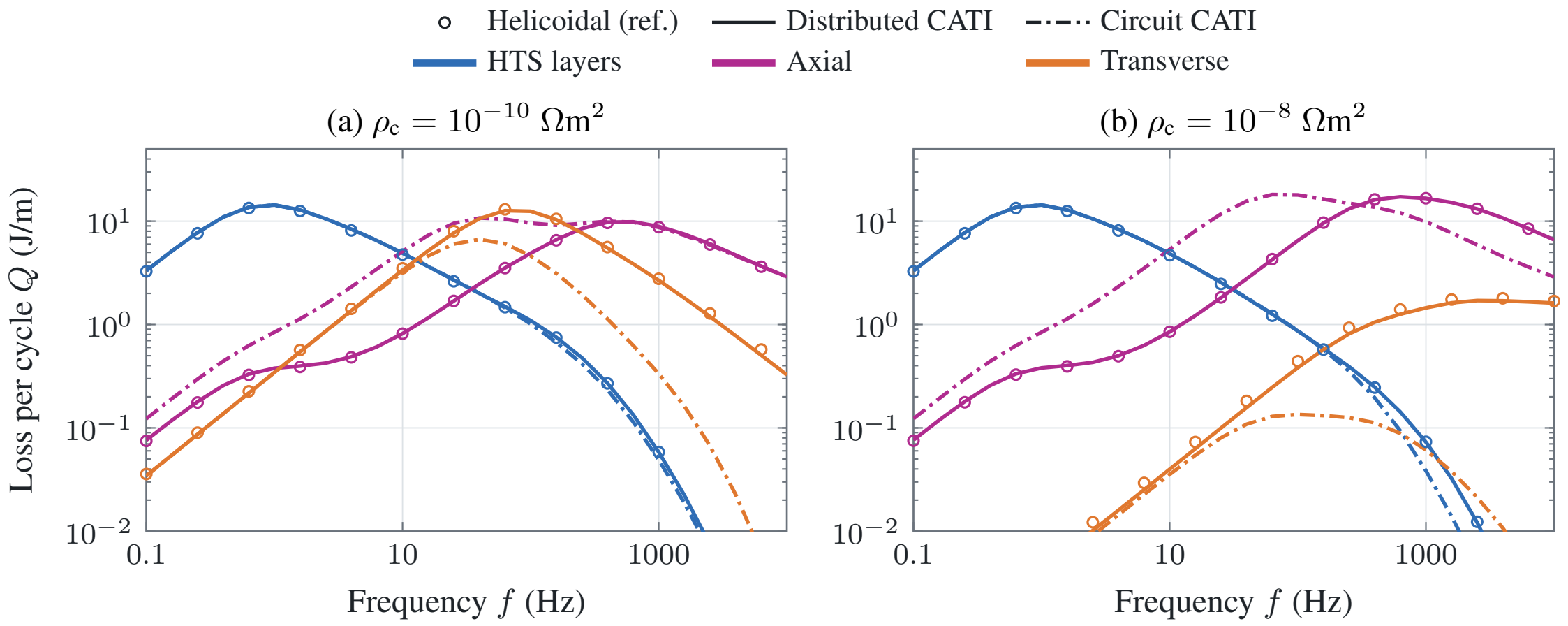
\begin{figure}[!ht]
\centering
\tikzsetnextfilename{linear_components}
\begin{tikzpicture}[font=\small]
\begin{groupplot}[paper, group style={group size=2 by 1, horizontal sep=1.2cm}, width=0.5\linewidth, height=5.2cm,
    xmode=log, xmin=0.1, xmax=10000, xtick={0.1,10,1000}, xticklabels={$0.1$,$10$,$1000$}]
\nextgroupplot[ymode=log, ymin=0.01, ymax=50, xlabel={Frequency $f$ (Hz)}, title={(a) $\rhoc = 10^{-10}$~$\Omega$m$^2$}, ylabel={Loss per cycle $Q$ (J/m)}]
\addplot[figHTS, refmarks, mark repeat=2] table[x=f, y=hts]{data/linear_hel_split_rc1em10.txt};
\addplot[figHTS] table[x=f, y=dist_hts]{data/linear_components_rc1em10.txt};
\addplot[figHTS, circuit] table[x=f, y=circ_hts]{data/linear_components_rc1em10.txt};
\addplot[figAx, refmarks, mark repeat=2] table[x=f, y=eddy]{data/linear_hel_split_rc1em10.txt};
\addplot[figAx] table[x=f, y=dist_eddy]{data/linear_components_rc1em10.txt};
\addplot[figAx, circuit] table[x=f, y=circ_eddy]{data/linear_components_rc1em10.txt};
\addplot[figTr, refmarks, mark repeat=2] table[x=f, y=coupl]{data/linear_hel_split_rc1em10.txt};
\addplot[figTr] table[x=f, y=dist_coupl]{data/linear_components_rc1em10.txt};
\addplot[figTr, circuit] table[x=f, y=circ_coupl]{data/linear_components_rc1em10.txt};
\nextgroupplot[ymode=log, ymin=0.01, ymax=50, xlabel={Frequency $f$ (Hz)}, title={(b) $\rhoc = 10^{-8}$~$\Omega$m$^2$}, legend columns=3, legend style={at={(-0.12,1.15)}, anchor=south}]
\addlegendimage{figInk, refmarks}\addlegendentry{Helicoidal (ref.)}
\addlegendimage{figInk, line width=1pt}\addlegendentry{Distributed CATI}
\addlegendimage{figInk, line width=1pt, circuit}\addlegendentry{Circuit CATI}
\addlegendimage{figHTS, line width=2pt}\addlegendentry{HTS layers}
\addlegendimage{figAx, line width=2pt}\addlegendentry{Axial}
\addlegendimage{figTr, line width=2pt}\addlegendentry{Transverse}
\addplot[figHTS, refmarks, mark repeat=2, forget plot] table[x=f, y=hts]{data/linear_hel_split_rc1em08.txt};
\addplot[figHTS, forget plot] table[x=f, y=dist_hts]{data/linear_components_rc1em08.txt};
\addplot[figHTS, circuit, forget plot] table[x=f, y=circ_hts]{data/linear_components_rc1em08.txt};
\addplot[figAx, refmarks, mark repeat=2, forget plot] table[x=f, y=eddy]{data/linear_hel_split_rc1em08.txt};
\addplot[figAx, forget plot] table[x=f, y=dist_eddy]{data/linear_components_rc1em08.txt};
\addplot[figAx, circuit, forget plot] table[x=f, y=circ_eddy]{data/linear_components_rc1em08.txt};
\addplot[figTr, refmarks, mark repeat=2, forget plot] table[x=f, y=coupl]{data/linear_hel_split_rc1em08.txt};
\addplot[figTr, forget plot] table[x=f, y=dist_coupl]{data/linear_components_rc1em08.txt};
\addplot[figTr, circuit, forget plot] table[x=f, y=circ_coupl]{data/linear_components_rc1em08.txt};
\end{groupplot}
\end{tikzpicture}
\caption{Loss components of the three models, thick 5-tape cable, $p = 0.12$~m, linear materials: loss in the HTS layers, axial loss (axial currents in the normal conducting layers) and transverse loss (transverse currents in the normal conducting layers and in the contacts).}
\label{fig:linear_components}
\end{figure}

Both the distributed CATI and the reference models are solved in the frequency domain, for frequencies from $0.1$~Hz to $10$~kHz, twist pitch lengths from $0.06$ to $1.92$~m, and contact resistivities $\rhoc = 0$, $10^{-10}$ and $10^{-8}$~$\Omega$m$^2$. The applied field amplitude is $1$~T. Figure~\ref{fig:linear}(a) shows the loss per cycle for $p = 0.12$~m, and Fig.~\ref{fig:linear_components} its components. With $\rhoc = 10^{-10}$~$\Omega$m$^2$, the HTS layers, the coupling currents and the eddy currents in the normal conducting layers dominate the loss in turn as the frequency increases, so that the comparison tests all the terms of the model. Note that with their constant resistivity, the HTS layers behave as very good normal conductors, without hysteresis loss.

The distributed CATI method follows the reference over the whole frequency range. At $p = 0.12$~m, the difference on the loss is below $3\,\%$ for all contact resistivities (Fig.~\ref{fig:linear}(b)). Figure~\ref{fig:linear}(c) gives the largest difference over the frequency as a function of $2\pi r/p$, the tangent of the tilt angle of the tape corners, with $r = 2.88$~mm the half diagonal of the stack. It scales roughly as $(2\pi r/p)^2$, which is consistent with an error due to the neglected tilt of the tapes (assumption~(i) of Section~\ref{sec:assumptions}).

\begin{figure}[!ht]
\centering
\includegraphics[width=\linewidth]{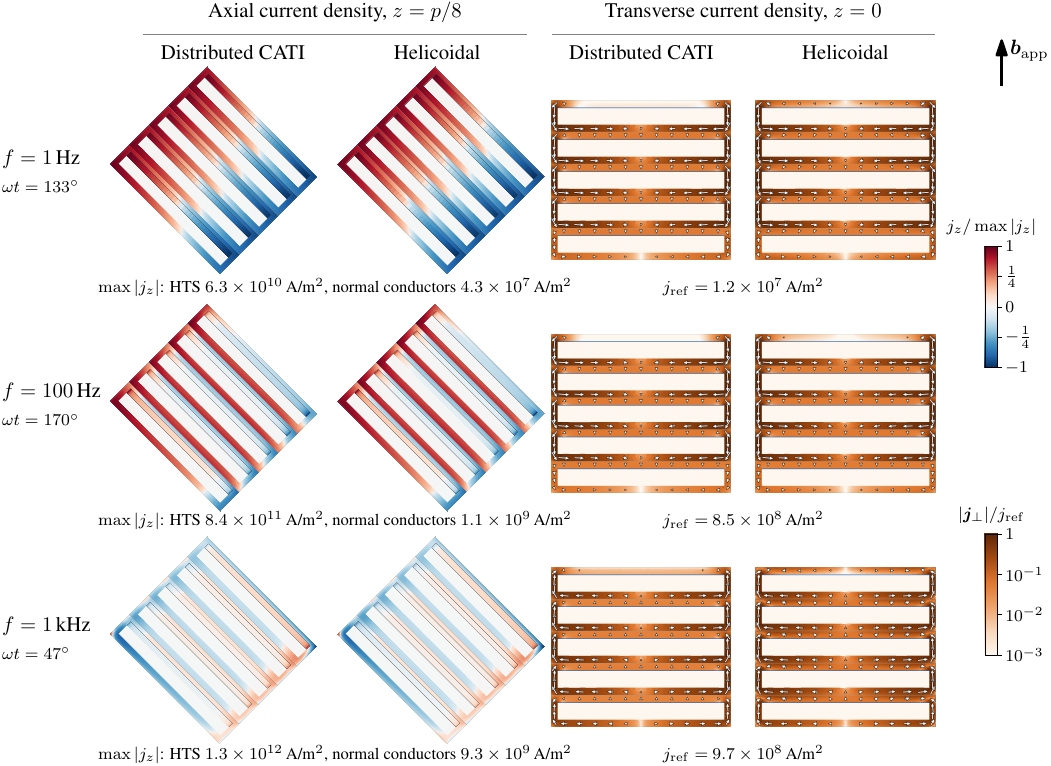}
\caption{Current densities of the distributed CATI method and of the helicoidal reference model, thick 5-tape cable, $p = 0.12$~m, $\rhoc = 10^{-10}$~$\Omega$m$^2$, at three frequencies, each at the instant at which the axial current density of the reference is the largest. Left: axial current density on the cross-section $z = p/8$, where the applied field is at $45\degree$ to the normal to the tapes (AI slice 1 of a distributed CATI model with $\theta_1 = 45\degree$). Right: magnitude of the transverse current density on the cross-section $z = 0$, where the applied field is normal to the tapes (TI slice 1 of a distributed CATI model with $\theta_1 = 60\degree$), with arrows for its direction and amplitude. On the left maps, the HTS layers (outlined) are drawn 12 times thicker than they are, which hides a narrow band of the normal conducting layers, and the current density is divided by its largest value, separately in the HTS layers and in the normal conductors. The blue lines in the right maps are the HTS layers.}
\label{fig:linear_maps}
\end{figure}

The current densities of the two models also agree (Fig.~\ref{fig:linear_maps}), for mostly uncoupled tapes (1~Hz), for strongly coupled tapes (100~Hz), and when the eddy currents dominate (1~kHz). The axial current densities differ by $1$ to $2\,\%$ in $L^2$ norm. The transverse current densities differ more, by $23\,\%$ at 1 and 100~Hz and $46\,\%$ at 1~kHz. At low frequency, the difference comes mostly from the corners at the tape edges, where the current density is singular and where the two formulations approximate it differently on the same mesh. It decreases with mesh refinement. Above about 30~Hz, the transverse currents of the reference are also screened by their own magnetic field in the copper layers, which the TI slices do not account for (assumption~(ii) of Section~\ref{sec:assumptions}). With this contact resistivity, the transverse loss still agrees within about $4\,\%$ up to 1~kHz. With $\rhoc = 10^{-8}$~$\Omega$m$^2$, it is about $14\,\%$ lower than that of the reference from 6 to 160~Hz (Fig.~\ref{fig:linear_components}(b)), but this difference is at most $0.9\,\%$ of the total loss.

\subsubsection{Comparison with the circuit coupling.}\label{sec:verif_linear_circuit}
The circuit CATI method of~\cite{dular2024coupled} gives very different results as soon as there is a non-negligible contact resistance (Fig.~\ref{fig:linear}(a) and (c)). At $p = 0.12$~m, its largest difference with the reference is $54\,\%$ for $\rhoc=10^{-10}$~$\Omega$m$^2$ and $270\,\%$ for $\rhoc=10^{-8}$~$\Omega$m$^2$. Even without contact resistance, a difference of about $2\,\%$ remains at long pitch lengths, whereas the distributed coupling converges to the reference.

The loss components explain these differences (Fig.~\ref{fig:linear_components}). At low frequency, the circuit coupling overestimates the axial loss, because eddy current loops flow in the normal conducting layers of several tapes without crossing the contacts, and hence see a smaller effective resistance. At high frequency and with highly resistive contacts, it underestimates this loss because the normal conducting parts of the stack screen the field as a single conductor, whereas in reality, each tape screens it separately, like the laminations of a transformer core. The transverse loss is also strongly underestimated at high frequency, because in the circuit coupling, the transverse currents are only fed by the HTS layers, which are then screened, and not by the axial currents in the normal conducting layers.

\subsubsection{Number of slices and time step.}
As expected from Section~\ref{sec:length_correction}, the length correction makes the linear distributed CATI model independent of the number of slices. For example, at $p = 0.12$~m with $\rhoc = 10^{-10}$~$\Omega$m$^2$, the losses obtained with $K = 3$ to $9$ differ from those with $K = 15$ by about $10^{-8}$ in relative terms, whereas without the correction, the difference is $21\,\%$ for $K=3$ and still $0.8\,\%$ for $K=15$. The number of slices therefore only matters through the nonlinearity (Section~\ref{sec:verif_nonlinear}). In the time domain, the implicit Euler method converges at first order to the frequency-domain result. With 200 time steps per period, as used in Section~\ref{sec:verif_nonlinear}, the loss differs from it by about $1.4\,\%$ at 1~Hz. These two checks were done on a coarser mesh, with elements of about $80$~$\upmu$m.

\subsubsection{Equipotential HTS layers.}
To assess assumption~(iii) of Section~\ref{sec:assumptions}, we replaced the uniform potential of each HTS layer by a nodal potential, so that the HTS layers conduct transverse currents with their linear resistivity, like the normal conducting layers. Over all contact resistivities and frequencies, the loss changes by at most $0.4\,\%$ for $p \geq 0.12$~m, and by $1.7\,\%$ at $p = 0.06$~m, so that the assumption is not a limiting one in the linear case. It should hold as well in the nonlinear case, where the resistivity of the HTS layers at their critical current density, $\ec/\jc$, is even lower (below $5\times10^{-15}$~$\Omega$m at 4.2~K up to 20~T, Appendix~\ref{app:materials}), unless they are driven well above their critical current density. This is supported by the comparison with a 3D model in Section~\ref{sec:verif_3d}.

\subsection{Nonlinear verification}\label{sec:verif_nonlinear}

With nonlinear materials, the HTS layers carry screening current densities of the order of their critical current density, which penetrate from the edges of the tapes. Their loss is a hysteresis loss, which depends only weakly on the frequency, instead of the eddy current loss of the linear case. Because this loss depends on the angle between the field and the tapes, the result also depends on the number of slices and on their starting angle. There is no exact reference for this problem. To verify the results, we check that the twisted cable tends to the expected limits at low and high frequencies in Section~\ref{sec:verif_limits}, we choose the number of slices and the starting angle in Section~\ref{sec:verif_slices}, and we compare the transition between the limits with a 3D model in Section~\ref{sec:verif_3d}. We then describe the loss and the magnetization in this transition in Section~\ref{sec:verif_transition}. Unless stated otherwise, the starting angle is $\theta_1 = 45\degree$ (see Section~\ref{sec:verif_slices}). The simulated time is 2.5 periods, with 200 equidistant time steps per period, and the loss per cycle is computed for the last period. The applied field amplitude is $2$~T.

\subsubsection{Limits of the twisted cable.}\label{sec:verif_limits}
Two limits of the twisted cable can be computed with 2D models of its cross-section, averaged over the field angle. At low rates, the coupling currents between the tapes are negligible. In this situation, each tape behaves as if it were insulated from the others, and each cross-section of the cable sees the field at its own angle. The loss is then the average over the field angle of that of a non-twisted cable with uncoupled tapes, which is what the 2D scanning method computes~\cite{wiseman2025development}. At high rates, the coupling currents screen the stack as a whole, and the loss tends to the angular average of that of a non-twisted cable with coupled tapes. These limits are the regimes reached at low and at high rates of excitation, not bounds on the loss. They also serve as references in Section~\ref{sec:discussion}.

Far from the terminals, there are no transverse currents in a non-twisted cable, so that both limits are computed with a classical 2D \hpfOnly~\cite{dular2019finite}, on the same mesh, with the field at an angle $\theta$ with respect to the normal to the tapes. The averages over the field angle are computed with the trapezoidal rule from 7 angles between 0 and $90\degree$, which cover $360\degree$ by symmetry (they differ by less than $0.05\,\%$ from those obtained with 13 angles). The two models differ only in how the tapes are connected. With uncoupled tapes, the contact surfaces are put in the non-conducting domain, and the net current $I_\text{t}/N$ of each tape, i.e., of its HTS layer and its normal conducting layers, is imposed with one additional cohomology basis function per contact surface. With coupled tapes, the stack is one conductor carrying the transport current $I_\text{t}$. The tapes have the same voltage per unit length, as if connected in parallel through ideal terminals, and share the current freely. 

\begin{figure}[!ht]
\centering
\tikzsetnextfilename{nonlinear_limits}
\begin{tikzpicture}[font=\small]
\begin{groupplot}[paper, group style={group size=3 by 1, horizontal sep=0.95cm}, width=0.36\linewidth, height=5.2cm,
    unbounded coords=discard, xmode=log, ymode=log, xmin=0.01, xmax=10000, xtick={0.01,1,100,10000}, xlabel={Frequency $f$ (Hz)}]
\nextgroupplot[ymin=8, ymax=120, ytick={1,10,100}, yticklabels={1,10,100}, ylabel={Loss per cycle $Q$ (J/m)}, title={(a) Total loss},
    legend columns=2, legend to name=leglimits]
\addplot[sw1, unbounded coords=discard] table[x=f, y=Q_p0p12]{data/nonlinear_limits.txt}; %
\addplot[sw2] table[x=f, y=Q_p0p24]{data/nonlinear_limits.txt};
\addplot[sw3] table[x=f, y=Q_p0p48]{data/nonlinear_limits.txt};
\addplot[sw4] table[x=f, y=Q_p0p96]{data/nonlinear_limits.txt};
\addplot[figInk, densely dashed] table[x=f, y=unc]{data/nonlinear_limits.txt};
\addplot[figInk, densely dotted] table[x=f, y=cpl]{data/nonlinear_limits.txt};
\legend{$p=0.12$~m, $p=0.24$~m, $p=0.48$~m, $p=0.96$~m, Uncoupled, Coupled}
\nextgroupplot[ymin=8, ymax=120, ytick={1,10,100}, yticklabels={1,10,100}, title={(b) Components, $p = 0.12$~m}]
\addplot[figHTS, densely dashed] table[x=f, y=hts_unc]{data/nonlinear_components.txt};
\addplot[figHTS, densely dotted] table[x=f, y=hts_cpl]{data/nonlinear_components.txt};
\addplot[figInk] table[x=f, y=tot_p0p12]{data/nonlinear_components.txt};
\addplot[figHTS] table[x=f, y=hts_p0p12]{data/nonlinear_components.txt};
\addplot[figAx] table[x=f, y=eddy_p0p12]{data/nonlinear_components.txt};
\addplot[figTr] table[x=f, y=coupl_p0p12]{data/nonlinear_components.txt};
\nextgroupplot[ymin=8, ymax=120, ytick={1,10,100}, yticklabels={1,10,100}, title={(c) Components, $p = 0.96$~m},
    legend columns=2, transpose legend, legend to name=legcomponents]
\addplot[figHTS, densely dashed] table[x=f, y=hts_unc]{data/nonlinear_components.txt};
\addplot[figHTS, densely dotted] table[x=f, y=hts_cpl]{data/nonlinear_components.txt};
\addplot[figInk] table[x=f, y=tot_p0p96]{data/nonlinear_components.txt};
\addplot[figHTS] table[x=f, y=hts_p0p96]{data/nonlinear_components.txt};
\addplot[figAx] table[x=f, y=eddy_p0p96]{data/nonlinear_components.txt};
\addplot[figTr] table[x=f, y=coupl_p0p96]{data/nonlinear_components.txt};
\legend{HTS layers{,} uncoupled, HTS layers{,} coupled, Total, HTS layers, Axial, Transverse}
\end{groupplot}
\node[anchor=south, inner sep=0pt] at ([yshift=0.6cm]group c1r1.north) {\pgfplotslegendfromname{leglimits}};
\node[anchor=south, inner sep=0pt] at ([yshift=0.6cm]$(group c2r1.north)!0.5!(group c3r1.north)$) {\pgfplotslegendfromname{legcomponents}};
\end{tikzpicture}
\caption{Thick 5-tape cable with nonlinear HTS layers, $2$~T sinusoidal applied field, $\rhoc = 10^{-10}$~$\Omega$m$^2$, $K=3$. (a)~Loss per cycle of the twisted cable for four pitch lengths, and its two limits, i.e., the loss of the non-twisted cable with uncoupled (dashed) and with coupled (dotted) tapes, averaged over the field angle. (b, c)~Loss components of the twisted cable for the shortest and the longest pitch length, and loss in the HTS layers of the two limits.}
\label{fig:limits}
\end{figure}
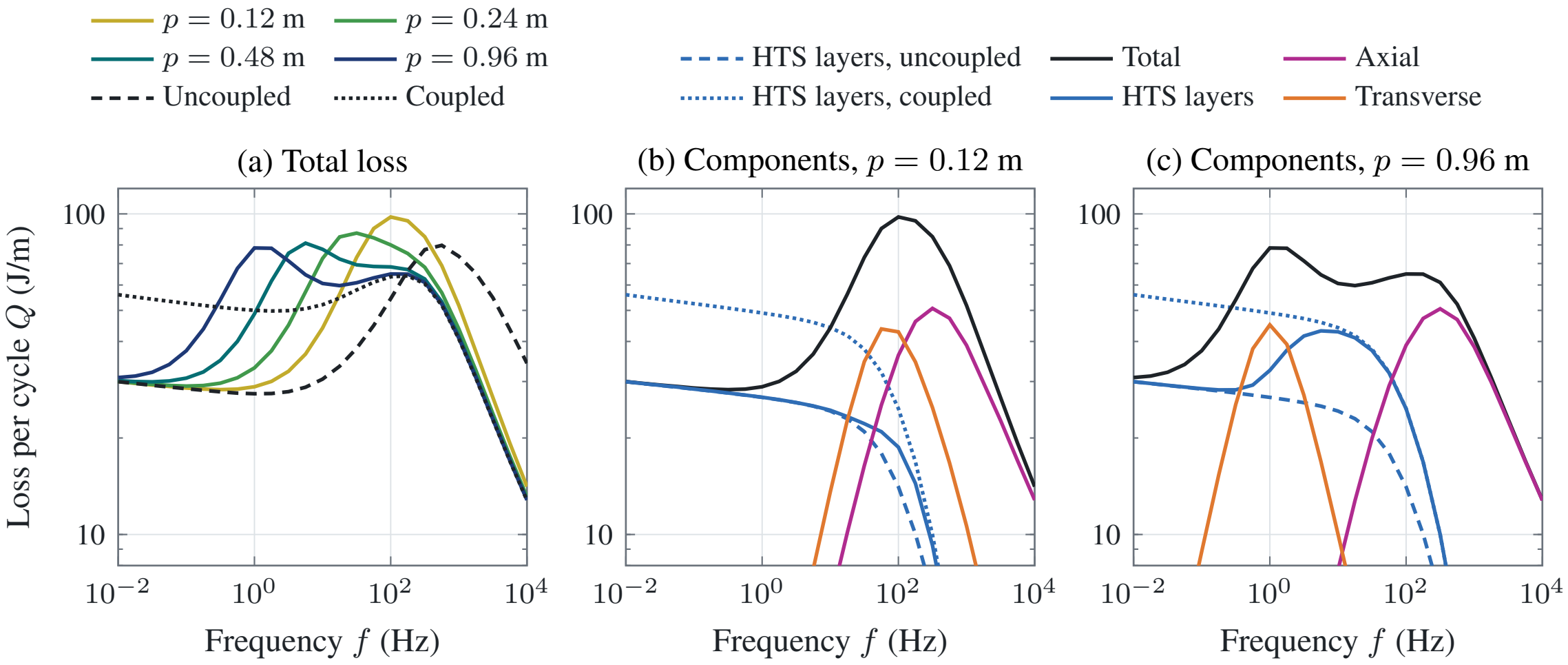

The twisted cable reproduces both limits (Fig.~\ref{fig:limits}(a)). At $0.01$~Hz, its loss is within $1\,\%$ of the uncoupled limit for $p \leq 0.48$~m, and $3\,\%$ above it for $p = 0.96$~m, whose tapes are already slightly coupled. At $10$~kHz, it is within $3\,\%$ of the coupled limit for $p \geq 0.24$~m, and $10\,\%$ above it for $p = 0.12$~m. Both deviations are due to the transverse loss, which the limits do not include. The magnetization, presented in Section~\ref{sec:verif_transition}, tends to the same limits. For $p = 0.48$~m, it agrees with the uncoupled limit within $0.2\,\%$ of its amplitude at $0.01$~Hz, and with the coupled limit within $0.4\,\%$ at $1$~kHz.

\subsubsection{Number of slices and starting angle.}\label{sec:verif_slices}
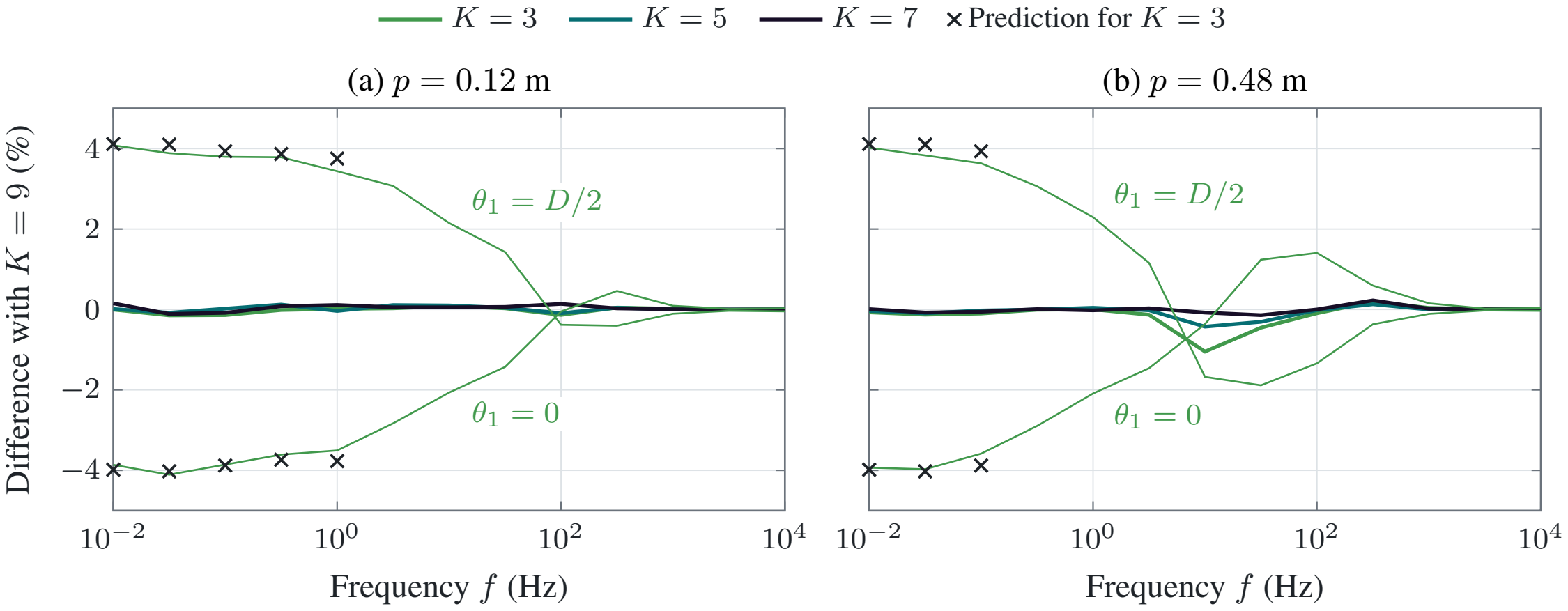
\begin{figure}[!ht]
\centering
\tikzsetnextfilename{nonlinear_K}
\begin{tikzpicture}[font=\small]
\begin{groupplot}[paper, group style={group size=2 by 1, horizontal sep=0.8cm, ylabels at=edge left, yticklabels at=edge left},
    width=0.52\linewidth, height=5.4cm, xmode=log, xmin=0.01, xmax=10000, ymin=-5, ymax=5, xtick={0.01,1,100,10000},
    xlabel={Frequency $f$ (Hz)}, ylabel={Difference with $K=9$ (\%)}]
\nextgroupplot[title={(a) $p = 0.12$~m},
    legend columns=4, legend style={at={(1.03,1.15)}, anchor=south}]
\addplot[sw2] table[x=f, y=d_K3]{data/nonlinear_K_p0p12.txt};
\addplot[sw3] table[x=f, y=d_K5]{data/nonlinear_K_p0p12.txt};
\addplot[sw5] table[x=f, y=d_K7]{data/nonlinear_K_p0p12.txt};
\addplot[sw2, line width=0.5pt, forget plot] table[x=f, y=d_K3_0]{data/nonlinear_starting_angle_p0p12.txt};
\addplot[sw2, line width=0.5pt, forget plot] table[x=f, y=d_K3_half]{data/nonlinear_starting_angle_p0p12.txt};
\addplot[figInk, only marks, mark=x, mark size=2.5pt, mark options={line width=0.7pt}, mark repeat=2] table[x=f, y expr={\thisrow{f} <= 1.0001 ? \thisrow{p_K3_0_unc} : nan}]{data/nonlinear_starting_angle_prediction.txt};
\addplot[figInk, only marks, mark=x, mark size=2.5pt, mark options={line width=0.7pt}, mark repeat=2, forget plot] table[x=f, y expr={\thisrow{f} <= 1.0001 ? \thisrow{p_K3_half_unc} : nan}]{data/nonlinear_starting_angle_prediction.txt};
\legend{$K=3$, $K=5$, $K=7$, Prediction for $K=3$}
\node[font=\footnotesize, text=sw2, anchor=south west, fill=white, inner sep=1.2pt, outer sep=1.5pt] at (axis cs:13,2.05) {$\theta_1 = D/2$};
\node[font=\footnotesize, text=sw2, anchor=north west, fill=white, inner sep=1.2pt, outer sep=1.5pt] at (axis cs:13,-2.05) {$\theta_1 = 0$};
\nextgroupplot[title={(b) $p = 0.48$~m}]
\addplot[sw2] table[x=f, y=d_K3]{data/nonlinear_K_p0p48.txt};
\addplot[sw3] table[x=f, y=d_K5]{data/nonlinear_K_p0p48.txt};
\addplot[sw5] table[x=f, y=d_K7]{data/nonlinear_K_p0p48.txt};
\addplot[sw2, line width=0.5pt, forget plot] table[x=f, y=d_K3_0]{data/nonlinear_starting_angle_p0p48.txt};
\addplot[sw2, line width=0.5pt, forget plot] table[x=f, y=d_K3_half]{data/nonlinear_starting_angle_p0p48.txt};
\addplot[figInk, only marks, mark=x, mark size=2.5pt, mark options={line width=0.7pt}, mark repeat=2] table[x=f, y expr={\thisrow{f} <= 0.10001 ? \thisrow{p_K3_0_unc} : nan}]{data/nonlinear_starting_angle_prediction.txt};
\addplot[figInk, only marks, mark=x, mark size=2.5pt, mark options={line width=0.7pt}, mark repeat=2] table[x=f, y expr={\thisrow{f} <= 0.10001 ? \thisrow{p_K3_half_unc} : nan}]{data/nonlinear_starting_angle_prediction.txt};
\node[font=\footnotesize, text=sw2, anchor=south west, fill=white, inner sep=1.2pt, outer sep=1.5pt] at (axis cs:1.25,2.2) {$\theta_1 = D/2$};
\node[font=\footnotesize, text=sw2, anchor=north west, fill=white, inner sep=1.2pt, outer sep=1.5pt] at (axis cs:1.25,-2.1) {$\theta_1 = 0$};
\end{groupplot}
\end{tikzpicture}
\caption{Thick 5-tape cable with nonlinear HTS layers, $2$~T sinusoidal applied field, $\rhoc = 10^{-10}$~$\Omega$m$^2$. Relative difference of the loss per cycle with $K=9$ (at $\theta_1 = 45\degree$), for $\theta_1 = 45\degree$ (thick lines) and other starting angles (thin lines). Markers: average loss of the non-twisted cable with uncoupled tapes at the slice angles, relative to its average over all the angles (estimated from 7 angles between 0 and $90\degree$, Section~\ref{sec:verif_limits}), shown in the frequency range where the tapes of the twisted cable are uncoupled (up to $1$~Hz for $p = 0.12$~m and $0.1$~Hz for $p=0.48$~m).}
\label{fig:nonlinear_K}
\end{figure}

With nonlinear HTS layers, the result depends on $K$ through the higher harmonics along the cable and the sampling of the angular dependence of the loss (Section~\ref{sec:length_correction}). Figure~\ref{fig:nonlinear_K} shows the difference between the losses obtained with $K$ slices and those with $K = 9$ (chosen as a reference). With $\theta_1 = 45\degree$, $K = 3$, $5$ and $7$ agree with $K = 9$ within about $0.2\,\%$, except for $p = 0.48$~m just above the peak of the loss (Fig.~\ref{fig:limits}(a)), around 10~Hz, where the difference reaches $-1.0\,\%$ for $K = 3$.

The starting angle matters more. With $\theta_1 = 0$ or $D/2$, with $D = 180\degree/K$ (the angular spacing of the slices modulo $180\degree$), the loss with $K=3$ differs by about $\pm 4\,\%$ at low frequency. With $K = 5$, the difference decreases to $0.3\,\%$ (not shown in Fig.~\ref{fig:nonlinear_K}).

This can be explained as follows. At low frequency (uncoupled tapes) and at high frequency (coupled tapes), the twisted cable behaves locally as a non-twisted cable in a field of the same direction. The distributed CATI method then gives the average of the losses of the non-twisted cable at the $K$ slice angles, instead of their average over all angles. This sampling error can be computed from the non-twisted cable alone (markers in Fig.~\ref{fig:nonlinear_K}), and agrees with the observed differences within about $0.3\,\%$ at low frequency. At high frequency, the error is much smaller, because the coupled tapes screen the field as a single conductor with a nearly square cross-section, whose loss depends little on the field angle.

The sampling error vanishes at leading order for $\theta_1 = 45\degree$ with any odd $K$, and decreases quickly with $K$ (Appendix~\ref{app:starting_angle} and~\cite{halvarsson2026finite}). This justifies the choice of $K = 3$ and $\theta_1 = 45\degree$ for the runs of this section. The same conclusions hold on the 40-tape cable of Section~\ref{sec:discussion}, for which $K = 3$ and $K = 9$ agree within $0.12\,\%$ with $\theta_1=45\degree$, at $p = 0.12$ and $0.48$~m.

\subsubsection{Comparison with a 3D model.}\label{sec:verif_3d}
Between the two limits, there is no simple reference. We therefore compare the distributed CATI method with a 3D model of one pitch of the twisted cable, which makes none of the assumptions~(i) to~(iii) of Section~\ref{sec:assumptions}. It is a 3D \hpfOnly{} with periodic conditions between the two ends of the pitch, written in the helicoidal coordinates of the reference model of Section~\ref{sec:verif_linear}~\cite{dular2023helicoidal}, in which the twisted cable becomes a straight extrusion and the twist enters the equations through metric tensors. The 2D mesh of the cross-section is extruded into $L$ layers per pitch, with hexahedra in the HTS layers, and prisms elsewhere. The HTS layers follow the power law~\eqref{eq_powerLaw}, with $\jc$ evaluated from the local field and its angle to the tapes, the contacts are resistive surfaces, and the buffer layers are surfaces with a large resistivity ($10^{-6}$~$\Omega$m$^2$). Only the reaction field to the uniform applied field is discretized, which avoids interpolating the potential of the applied field between the layers.

We first verify this 3D model with the linear materials of Section~\ref{sec:verif_linear}. Its loss differs from that of the helicoidal model by at most $1.3\,\%$ with $L = 12$ and $0.32\,\%$ with $L = 24$, at $p = 0.12$ and $0.48$~m from $0.1$~Hz to $10$~kHz. This error decreases as $1/L^2$, and the extrapolated loss $Q_\infty = (4\,Q_{24} - Q_{12})/3$ (Richardson extrapolation for order 2~\cite{richardson1911approximate}), with $Q_L$ the loss with $L$ layers, is within $0.004\,\%$ of the reference.

We then compare the two models on the thick 5-tape cable with nonlinear materials and $\rhoc = 10^{-10}$~$\Omega$m$^2$, at five points of the transition of Fig.~\ref{fig:limits}(a): $p = 0.48$~m at $0.32$, $1.8$ and $5.6$~Hz, from the start of the transition to the peak of the loss, and $p = 0.12$~m at $17.8$ and $100$~Hz, where the tilt of the tapes is the largest. Both models use the same 2D mesh, with the HTS layers of Fig.~\ref{fig:mesh}(a--c) and triangular elements with a side of about $80$~$\upmu$m in the other layers (5\,794 nodes, 9\,376 elements in the conducting domain), 200 equidistant time steps per period, and a relative tolerance of $10^{-6}$ for the convergence criterion. Starting from the virgin state, we compare the loss over the first field reversal, from $t = T/4$ to $3T/4$, with $T$ the period, doubled to give a loss per cycle.

\begin{table}[!ht]
\centering
\caption{Distributed CATI method against the 3D model, thick 5-tape cable with nonlinear materials, $2$~T sinusoidal applied field, $\rhoc = 10^{-10}$~$\Omega$m$^2$. Loss $Q_\infty$ of the 3D model, extrapolated from $L = 12$ and $24$ (twice the loss from $T/4$ to $3T/4$), and relative difference of the distributed CATI method with $K = 3$ and $9$ slices ($\theta_1 = 45\degree$; $K = 9$ not computed at $p = 0.12$~m). $^\ast$At $5.6$~Hz, the run with $L = 24$ was not completed, and the reference is the loss $Q_{12}$ with $L = 12$.}
\label{tab:verif_3d}
\small
\begin{tabular}{ccccc}
\toprule
$p$ (m) & $f$ (Hz) & $Q_\infty$, 3D model (J/m) & $K = 3$ & $K = 9$ \\
\midrule
$0.48$ & $0.32$ & $34.32$ & $+0.08\,\%$ & $+0.20\,\%$ \\
$0.48$ & $1.8$ & $61.14$ & $-0.27\,\%$ & $-0.30\,\%$ \\
$0.48$ & $5.6$ & $80.08^\ast$ & $-0.12\,\%^\ast$ & $-0.09\,\%^\ast$ \\
$0.12$ & $17.8$ & $55.33$ & $+0.62\,\%$ & -- \\
$0.12$ & $100$ & $96.90$ & $-1.09\,\%$ & -- \\
\bottomrule
\end{tabular}
\end{table}

Table~\ref{tab:verif_3d} gives the results. The losses $Q_{24}$ are within $0.31\,\%$ of $Q_\infty$, so that the 3D model is converged along the cable. With $K = 3$, the distributed CATI method agrees with $Q_\infty$ within $0.3\,\%$ at $p = 0.48$~m and within $1.1\,\%$ at $p = 0.12$~m, and its instantaneous power differs from that of the 3D model with $L = 24$ by at most $2.1\,\%$ of the largest power over the reversal. With $K = 9$, the differences are nearly the same, so that they do not come from the slices, but from the assumptions of the method and from the remaining discretization errors. At $p = 0.12$~m, they are of the order of the differences of the linear case at this pitch length (Fig.~\ref{fig:linear}(b)), mostly due to the neglected tilt of the tapes. The assumptions of the distributed CATI method therefore cause errors on the total loss of about $1\,\%$ or less in the transition regime.

The distributed CATI method is also much cheaper. On the same hardware, one core of a laptop computer (Apple M5 Max), a Newton iteration takes $0.30$~s for the distributed CATI model with $K = 3$ (60\,306 unknowns), $4.0$~s for the 3D model with $L = 12$ (238\,584 unknowns) and $11.1$~s with $L = 24$ (477\,168 unknowns). All the models need a similar number of iterations, from about 3\,900 to 5\,300 up to $t = 3T/4$, so that a run takes less than half an hour with the distributed CATI method, against 12 to 16~h for the converged 3D model ($L = 24$), with $0.3$~GB of memory instead of about 6~GB. This gain of more than an order of magnitude, here for five tapes, grows with the size of the problem. It makes detailed studies affordable, such as the parameter sweeps and maps for the twisted 40-tape cable in the next section.

\subsubsection{Loss and magnetization in the transition.}\label{sec:verif_transition}
Figure~\ref{fig:limits}(b, c) splits the loss of the twisted cable into its components. At low frequency, the loss is the hysteresis loss of the HTS layers. As the frequency increases, the coupling currents grow and affect the loss in two ways. They dissipate, almost only in the contacts here, which gives the transverse loss. They also raise the loss in the HTS layers, from the hysteresis loss of the uncoupled limit towards that of the coupled limit, about twice as high at this field amplitude, which it reaches for $p = 0.96$~m. The electrical contact between the tapes therefore increases the hysteresis loss, as noted in~\cite{wiseman2026numerical}. Together, these two effects bring the total loss more than $50\,\%$ above the coupled limit for the four pitch lengths. At higher frequencies, the axial loss, due to eddy currents in the normal conducting layers, dominates whatever the pitch length, and the eddy currents screen the HTS layers, whose loss vanishes.

The transition moves to lower frequencies as the pitch length increases, by about a factor of four when the pitch length doubles, as expected from coupling currents whose time constant grows with $p^2$~\cite{wilson1983superconducting}. Section~\ref{sec:discussion} studies this transition in detail for discharges.

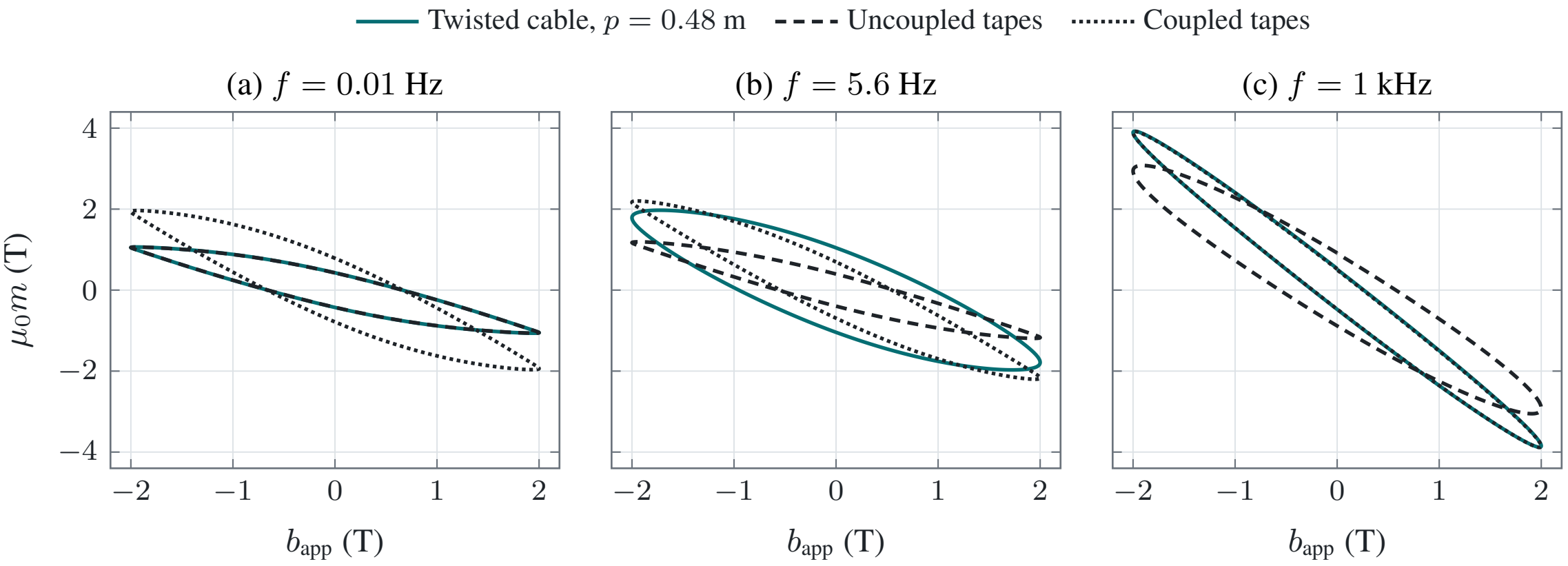
\begin{figure}[!ht]
\centering
\tikzsetnextfilename{nonlinear_magnetization}
\begin{tikzpicture}[font=\small]
\begin{groupplot}[paper, group style={group size=3 by 1, horizontal sep=0.5cm, yticklabels at=edge left}, width=0.385\linewidth, height=5cm,
    ymin=-4.4, ymax=4.4, ytick={-4,-2,0,2,4}, xmin=-2.2, xmax=2.2, xtick={-2,-1,0,1,2}, xlabel={$\bsS$ (T)}]
\nextgroupplot[title={(a) $f = 0.01$~Hz}, ylabel={$\mu_0 m$ (T)}]
\addplot[sw3] table[x=B_f0p01, y=tw_f0p01]{data/nonlinear_magnetization.txt};
\addplot[figInk, densely dashed] table[x=B_f0p01, y=unc_f0p01]{data/nonlinear_magnetization.txt};
\addplot[figInk, densely dotted] table[x=B_f0p01, y=cpl_f0p01]{data/nonlinear_magnetization.txt};
\nextgroupplot[title={(b) $f = 5.6$~Hz}]
\addplot[sw3] table[x=B_f5p62, y=tw_f5p62]{data/nonlinear_magnetization.txt};
\addplot[figInk, densely dashed] table[x=B_f5p62, y=unc_f5p62]{data/nonlinear_magnetization.txt};
\addplot[figInk, densely dotted] table[x=B_f5p62, y=cpl_f5p62]{data/nonlinear_magnetization.txt};
\nextgroupplot[title={(c) $f = 1$~kHz}, legend columns=3, legend to name=legmagnthick]
\addplot[sw3] table[x=B_f1000, y=tw_f1000]{data/nonlinear_magnetization.txt};
\addplot[figInk, densely dashed] table[x=B_f1000, y=unc_f1000]{data/nonlinear_magnetization.txt};
\addplot[figInk, densely dotted] table[x=B_f1000, y=cpl_f1000]{data/nonlinear_magnetization.txt};
\legend{{Twisted cable, $p = 0.48$~m}, Uncoupled tapes, Coupled tapes}
\end{groupplot}
\node[anchor=south, inner sep=0pt] at ([yshift=0.6cm]group c2r1.north) {\pgfplotslegendfromname{legmagnthick}};
\end{tikzpicture}
\caption{Thick 5-tape cable with nonlinear HTS layers, $2$~T sinusoidal applied field, $\rhoc = 10^{-10}$~$\Omega$m$^2$, $K=3$. Magnetization along the applied field over the last period, for the twisted cable with $p = 0.48$~m, and averaged over the field angle for the non-twisted cable with uncoupled and with coupled tapes (the limits of Fig.~\ref{fig:limits}(a)), at (a)~$0.01$~Hz, (b)~$5.6$~Hz, where the loss of the twisted cable is the largest, and (c)~$1$~kHz.}
\label{fig:magnetization_thick}
\end{figure}

Figure~\ref{fig:magnetization_thick} shows the transition on the magnetization of the cable. On each AI slice, we compute the magnetic moment per unit volume, $\m = (1/a)\,\int_{\Oc} \vec x \times \j \,\mathrm{d}\Omega$, with $\vec x$ the position vector and $a$ the cross-section of the stack, in the frame of the applied field, and average it over the slices. The usual factor $1/2$ does not appear, because the currents that close the loops contribute as much as the axial currents. The component of $\m$ along $\bs$ gives the magnetization $m$. The magnetization loop goes from that of the uncoupled limit to that of the coupled limit. In between, where the loss is the largest, it is wider than both, as its area is proportional to the loss per cycle.

\FloatBarrier
\section{Transient loss of a 40-tape cable}\label{sec:discussion}
The objective of this section is to determine when the coupling currents between the tapes matter, i.e., when the distributed CATI method must be used instead of the uncoupled limit computed by the 2D scanning method, and how the twisted cable compares with a non-twisted cable. To cover both novel quench protection techniques~\cite{ravaioli2014new,mulder2023external,Ravaioli2025Shift} and slow energy extraction, we consider transport current discharges with time constants from 1~ms to 100~s.

All the simulations are done on the 40-tape cable of Table~\ref{tab:test_cases_geometry} at 4.2~K, with insulating buffer layers and the material parameters of Table~\ref{tab:test_cases_materials}, and the mesh of Fig.~\ref{fig:mesh}(d--f). The cable carries a transport current $I(t)$ and is exposed to a uniform transverse applied field proportional to it, $b(t) = b_\text{op}\,I(t)/I_\text{op}$, as in a magnet, where the field level $b_\text{op}$ depends on the position of the cable in the coil. The operating current is $I_\text{op} = 4$~kA, and we consider values of $b_\text{op}$ between 2 and 20~T. At 4.2~K, the critical current of the twisted cable (criterion $10^{-4}$~V/m) decreases from 27.5~kA at 2~T to 5.94~kA at 20~T, so that $I_\text{op}/I_\text{c}$ goes from 0.15 to 0.67. Starting from the virgin state, the current is ramped up to $I_\text{op}$ in 1000~s and held for 100~s. It then decays as $I_\text{op}\,e^{-t/\tau_\text{d}}$, with $t$ the time from the start of the decay and $\tau_\text{d}$ a chosen discharge time constant, up to $t = 10\,\tau_\text{d}$, after which it is kept at zero for 100~s. The reported loss is the energy dissipated from the start of the decay to the end of these 100~s.

We use $K = 5$ slices at $\theta_1 = 45\degree$ (a margin over the $K = 3$ of Section~\ref{sec:verif_slices}). The ramp up, the hold and the final hold have 200 time steps each, and the decay 270. The non-twisted cable is simulated at different field angles $\theta$ from $0\degree$ (field \textit{normal} to the tapes, i.e., along their thickness) to $90\degree$ (field \textit{parallel} to the tapes, i.e., along their width), with coupled and with uncoupled tapes. Its averages over the angle are the limits $Q_\text{unc}$ and $Q_\text{cpl}$ of the twisted cable (Section~\ref{sec:verif_limits}), and its losses at fixed angles are those of a long non-twisted cable far from its terminals, in a uniform field of fixed direction (Section~\ref{sec:disc_nontwisted}).

In Section~\ref{sec:disc_regimes}, we illustrate the different regimes and propose a criterion to determine whether the coupling currents must be computed. In Section~\ref{sec:disc_nontwisted}, we map the loss of a twisted cable over the field level and the discharge time constant, and compare it with non-twisted cables.

\subsection{Coupling regimes}\label{sec:disc_regimes}
Coupling currents depend on the twist pitch length and on the transverse resistance between the tapes, as in twisted multifilamentary wires~\cite{wilson1983superconducting}. We characterize the transverse resistance by an effective transverse resistivity $\rho_\text{eff}$ (in $\Omega$m), the uniform resistivity between successive HTS layers that would dissipate the same power. It accounts for the contacts and for the normal conducting layers, and it can be computed from a static TI computation on one cross-section (Eq.~\eqref{eq_TI} without the coupling term), with the potentials of the HTS layers prescribed as a uniform gradient $g$ (in V/m) across the stack. The transverse power per unit length is then $G\,g^2$, with $G = (N-1)\,w\,d/\rho_\text{eff}$ the transverse conductance (in S\,m), where $w$ is the width of the tapes and $d$ the distance between successive HTS layers. For $\rhoc \geq 10^{-9}$~$\Omega$m$^2$, the contribution of the contacts dominates, and $\rho_\text{eff} \approx \rhoc/d$. That of the normal conducting layers is always present, but it only becomes visible at lower contact resistivities. There, $\rho_\text{eff}$ increases with the field through their magnetoresistance, by about a factor of three between 0 and 20~T for $\rhoc = 10^{-12}$~$\Omega$m$^2$.

At low rates, the twist makes the potentials of the HTS layers vary linearly across the stack, with a gradient $g = (p/2\pi)\,\dot b\cos\theta$ that changes along the pitch with the angle $\theta$ between the field and the normal to the tapes. The transverse loss per unit length is then $\ptr = G\,p^2\dot b^2/(8\pi^2)$ (Appendix~\ref{app:closed_form}). Writing it as $\ptr = 2\tau_\text{c}a\dot b^2/\mu_0$, as for twisted multifilamentary wires~\cite{wilson1983superconducting}, with $a$ the cross-section of the stack, defines the coupling time constant:
\begin{align}\label{eq_tau_c}
\tau_\text{c} = \frac{\mu_0\,G\,p^2}{16\pi^2 a} \approx \frac{\mu_0\,p^2}{16\pi^2 \rho_\text{eff}}.
\end{align}
The growth of this loss with the square of the pitch length is known for stacks~\cite{takayasu2012hts,uglietti2020non,wiseman2026numerical}, but design studies estimate it with a time constant taken from other conductors~\cite{zappatore2023impact,demarzi2025analytical}. Here, $\tau_\text{c}$ comes from the cable itself, with one static computation. With $\rho_\text{eff}$ at zero field, it goes from $1.1$~$\upmu$s ($p = 0.12$~m, $\rhoc = 10^{-8}$~$\Omega$m$^2$) to $0.12$~s ($p = 0.96$~m, $\rhoc = 10^{-12}$~$\Omega$m$^2$) for the cables considered here.

\begin{figure}[!ht]
\centering
\tikzsetnextfilename{cycles_master_curve}
\begin{tikzpicture}[font=\small]
\begin{semilogxaxis}[paper, width=\linewidth, height=6.4cm,
    xmin=1e-7, xmax=45, ymin=-5, ymax=185, xtick={1e-7,1e-6,1e-5,1e-4,1e-3,1e-2,1e-1,1,10}, ytick={0,50,100,150},
    xlabel={$\tau_\text{c}/\tau_\text{d}$}, ylabel={$Q/Q_\text{unc} - 1$ (\%)},
    legend columns=6, legend style={at={(0.5,1.03)}, anchor=south, nodes={inner xsep=3pt}}]
\fill[figBand] (axis cs:1e-7,87.4) rectangle (axis cs:45,103.2); %
\node[font=\footnotesize, text=figMuted, anchor=west] at (axis cs:1.3e-7,95.3) {Coupled limit};
\addplot[figMuted, line width=0.6pt, domain=1e-7:45, samples=2, forget plot] {5};
\node[font=\footnotesize, text=figMuted, anchor=south west, inner ysep=1.5pt] at (axis cs:1.3e-7,5) {$5\,\%$ above the uncoupled limit};
\addplot[sw1, points, mark=*, forget plot] table[x=X_p0p12_rc1em12, y=E_p0p12_rc1em12]{data/cycles_master_curve.txt};
\addplot[sw2, points, mark=*, forget plot] table[x=X_p0p12_rc1em11, y=E_p0p12_rc1em11]{data/cycles_master_curve.txt};
\addplot[sw3, points, mark=*, forget plot] table[x=X_p0p12_rc1em10, y=E_p0p12_rc1em10]{data/cycles_master_curve.txt};
\addplot[sw4, points, mark=*, forget plot] table[x=X_p0p12_rc1em09, y=E_p0p12_rc1em09]{data/cycles_master_curve.txt};
\addplot[sw5, points, mark=*, forget plot] table[x=X_p0p12_rc1em08, y=E_p0p12_rc1em08]{data/cycles_master_curve.txt};
\addplot[sw1, points, mark=square*, forget plot] table[x=X_p0p24_rc1em12, y=E_p0p24_rc1em12]{data/cycles_master_curve.txt};
\addplot[sw2, points, mark=square*, forget plot] table[x=X_p0p24_rc1em11, y=E_p0p24_rc1em11]{data/cycles_master_curve.txt};
\addplot[sw3, points, mark=square*, forget plot] table[x=X_p0p24_rc1em10, y=E_p0p24_rc1em10]{data/cycles_master_curve.txt};
\addplot[sw4, points, mark=square*, forget plot] table[x=X_p0p24_rc1em09, y=E_p0p24_rc1em09]{data/cycles_master_curve.txt};
\addplot[sw5, points, mark=square*, forget plot] table[x=X_p0p24_rc1em08, y=E_p0p24_rc1em08]{data/cycles_master_curve.txt};
\addplot[sw1, points, mark=triangle*, mark size=2.6pt, forget plot] table[x=X_p0p48_rc1em12, y=E_p0p48_rc1em12]{data/cycles_master_curve.txt};
\addplot[sw2, points, mark=triangle*, mark size=2.6pt, forget plot] table[x=X_p0p48_rc1em11, y=E_p0p48_rc1em11]{data/cycles_master_curve.txt};
\addplot[sw3, points, mark=triangle*, mark size=2.6pt, forget plot] table[x=X_p0p48_rc1em10, y=E_p0p48_rc1em10]{data/cycles_master_curve.txt};
\addplot[sw4, points, mark=triangle*, mark size=2.6pt, forget plot] table[x=X_p0p48_rc1em09, y=E_p0p48_rc1em09]{data/cycles_master_curve.txt};
\addplot[sw5, points, mark=triangle*, mark size=2.6pt, forget plot] table[x=X_p0p48_rc1em08, y=E_p0p48_rc1em08]{data/cycles_master_curve.txt};
\addplot[sw1, points, mark=diamond*, mark size=2.6pt, forget plot] table[x=X_p0p96_rc1em12, y=E_p0p96_rc1em12]{data/cycles_master_curve.txt};
\addplot[sw2, points, mark=diamond*, mark size=2.6pt, forget plot] table[x=X_p0p96_rc1em11, y=E_p0p96_rc1em11]{data/cycles_master_curve.txt};
\addplot[sw3, points, mark=diamond*, mark size=2.6pt, forget plot] table[x=X_p0p96_rc1em10, y=E_p0p96_rc1em10]{data/cycles_master_curve.txt};
\addplot[sw4, points, mark=diamond*, mark size=2.6pt, forget plot] table[x=X_p0p96_rc1em09, y=E_p0p96_rc1em09]{data/cycles_master_curve.txt};
\addplot[sw5, points, mark=diamond*, mark size=2.6pt, forget plot] table[x=X_p0p96_rc1em08, y=E_p0p96_rc1em08]{data/cycles_master_curve.txt};
\addplot[figMuted, only marks, mark=triangle, mark size=2.5pt, mark options={line width=0.6pt}, forget plot] table[x=X10_rc1em12, y=E10_rc1em12]{data/cycles_master_curve.txt};
\addplot[figMuted, only marks, mark=triangle, mark size=2.5pt, mark options={line width=0.6pt}, forget plot] table[x=X10_rc1em11, y=E10_rc1em11]{data/cycles_master_curve.txt};
\addplot[figMuted, only marks, mark=triangle, mark size=2.5pt, mark options={line width=0.6pt}, forget plot] table[x=X10_rc1em10, y=E10_rc1em10]{data/cycles_master_curve.txt};
\addplot[figMuted, only marks, mark=triangle, mark size=2.5pt, mark options={line width=0.6pt}, forget plot] table[x=X10_rc1em09, y=E10_rc1em09]{data/cycles_master_curve.txt};
\addplot[figMuted, only marks, mark=triangle, mark size=2.5pt, mark options={line width=0.6pt}, forget plot] table[x=X10_rc1em08, y=E10_rc1em08]{data/cycles_master_curve.txt};
\addplot[figInk, only marks, mark=x, mark size=2.6pt, mark options={line width=0.7pt}, forget plot] table[x=X5_rc1em12, y=E5_rc1em12]{data/cycles_master_curve.txt};
\addplot[figInk, only marks, mark=x, mark size=2.6pt, mark options={line width=0.7pt}, forget plot] table[x=X5_rc1em11, y=E5_rc1em11]{data/cycles_master_curve.txt};
\addplot[figInk, only marks, mark=x, mark size=2.6pt, mark options={line width=0.7pt}, forget plot] table[x=X5_rc1em10, y=E5_rc1em10]{data/cycles_master_curve.txt};
\addplot[figInk, only marks, mark=x, mark size=2.6pt, mark options={line width=0.7pt}, forget plot] table[x=X5_rc1em09, y=E5_rc1em09]{data/cycles_master_curve.txt};
\addplot[figInk, only marks, mark=x, mark size=2.6pt, mark options={line width=0.7pt}, forget plot] table[x=X5_rc1em08, y=E5_rc1em08]{data/cycles_master_curve.txt};
\addplot[sw1, points, mark=triangle*, mark size=2.6pt, forget plot] table[x=X_line, y=E_line]{data/cycles_master_s6a.txt};
\addplot[sw1, only marks, mark=o, mark size=2.7pt, mark options={line width=0.6pt}, forget plot] table[x=X_ic_rc1em12, y=E_ic_rc1em12]{data/cycles_master_s6a.txt};
\addplot[sw2, only marks, mark=o, mark size=2.7pt, mark options={line width=0.6pt}, forget plot] table[x=X_ic_rc1em11, y=E_ic_rc1em11]{data/cycles_master_s6a.txt};
\addplot[sw3, only marks, mark=o, mark size=2.7pt, mark options={line width=0.6pt}, forget plot] table[x=X_ic_rc1em10, y=E_ic_rc1em10]{data/cycles_master_s6a.txt};
\addplot[sw4, only marks, mark=o, mark size=2.7pt, mark options={line width=0.6pt}, forget plot] table[x=X_ic_rc1em09, y=E_ic_rc1em09]{data/cycles_master_s6a.txt};
\addplot[sw5, only marks, mark=o, mark size=2.7pt, mark options={line width=0.6pt}, forget plot] table[x=X_ic_rc1em08, y=E_ic_rc1em08]{data/cycles_master_s6a.txt};
\addlegendimage{figInk, points, mark=*}\addlegendentry{$p = 0.12$~m}
\addlegendimage{figInk, points, mark=square*}\addlegendentry{$p = 0.24$~m}
\addlegendimage{figInk, points, mark=triangle*, mark size=2.6pt}\addlegendentry{$p = 0.48$~m}
\addlegendimage{figInk, points, mark=diamond*, mark size=2.6pt}\addlegendentry{$p = 0.96$~m}
\addlegendimage{figMuted, only marks, mark=triangle, mark size=2.5pt, mark options={line width=0.6pt}}\addlegendentry{From 10~T}
\addlegendimage{figInk, only marks, mark=x, mark size=2.6pt, mark options={line width=0.7pt}}\addlegendentry{From 5~T}
\addlegendimage{sw1, points, mark=square*, mark size=2.6pt}\addlegendentry{$\rhoc = 10^{-12}$~$\Omega$m$^2$}
\addlegendimage{sw2, points, mark=square*, mark size=2.6pt}\addlegendentry{$10^{-11}$~$\Omega$m$^2$}
\addlegendimage{sw3, points, mark=square*, mark size=2.6pt}\addlegendentry{$10^{-10}$~$\Omega$m$^2$}
\addlegendimage{sw4, points, mark=square*, mark size=2.6pt}\addlegendentry{$10^{-9}$~$\Omega$m$^2$}
\addlegendimage{sw5, points, mark=square*, mark size=2.6pt}\addlegendentry{$10^{-8}$~$\Omega$m$^2$}
\addlegendimage{figInk, only marks, mark=o, mark size=2.7pt, mark options={line width=0.6pt}}\addlegendentry{With 5.3~kA}
\draw[figMark, line width=0.9pt] (axis cs:0.0029009,2.2149) circle[radius=4pt];
\node[figMark, anchor=south east, font=\footnotesize, inner sep=1pt, xshift=-3pt, yshift=3pt] at (axis cs:0.0029009,2.2149) {(a)};
\draw[figMark, line width=0.9pt] (axis cs:0.29009,75.3771) circle[radius=4pt];
\node[figMark, anchor=east, font=\footnotesize, inner sep=1pt, xshift=-6pt] at (axis cs:0.29009,75.3771) {(b)};
\draw[figMark, line width=0.9pt] (axis cs:2.9009,92.3506) circle[radius=4pt];
\node[figMark, anchor=north, font=\footnotesize, inner sep=1pt, yshift=-6pt] at (axis cs:2.9009,92.3506) {(c)};
\end{semilogxaxis}
\end{tikzpicture}
\caption{Loss above the uncoupled limit against the ratio of the coupling time constant, Eq.~\eqref{eq_tau_c}, to the discharge time constant, for discharges of the twisted 40-tape cable at $4.2$~K, with $\tau_\text{d}$ from $1$~ms to $100$~s. Filled markers: discharges from 20~T with 4~kA, for four pitch lengths (marker) and five contact resistivities (colour). Other markers: discharges from 10 and 5~T with 4~kA, and from 20~T with 5.3~kA ($0.89\,I_\text{c}$), for $p = 0.48$~m. Shaded band: coupled limit, from $87$ to $103\,\%$ above the uncoupled one depending on the field level, on the current and on $\tau_\text{d}$. The discharges (a), (b) and (c) of Fig.~\ref{fig:maps40} are circled in red.}
\label{fig:master_curve}
\end{figure}
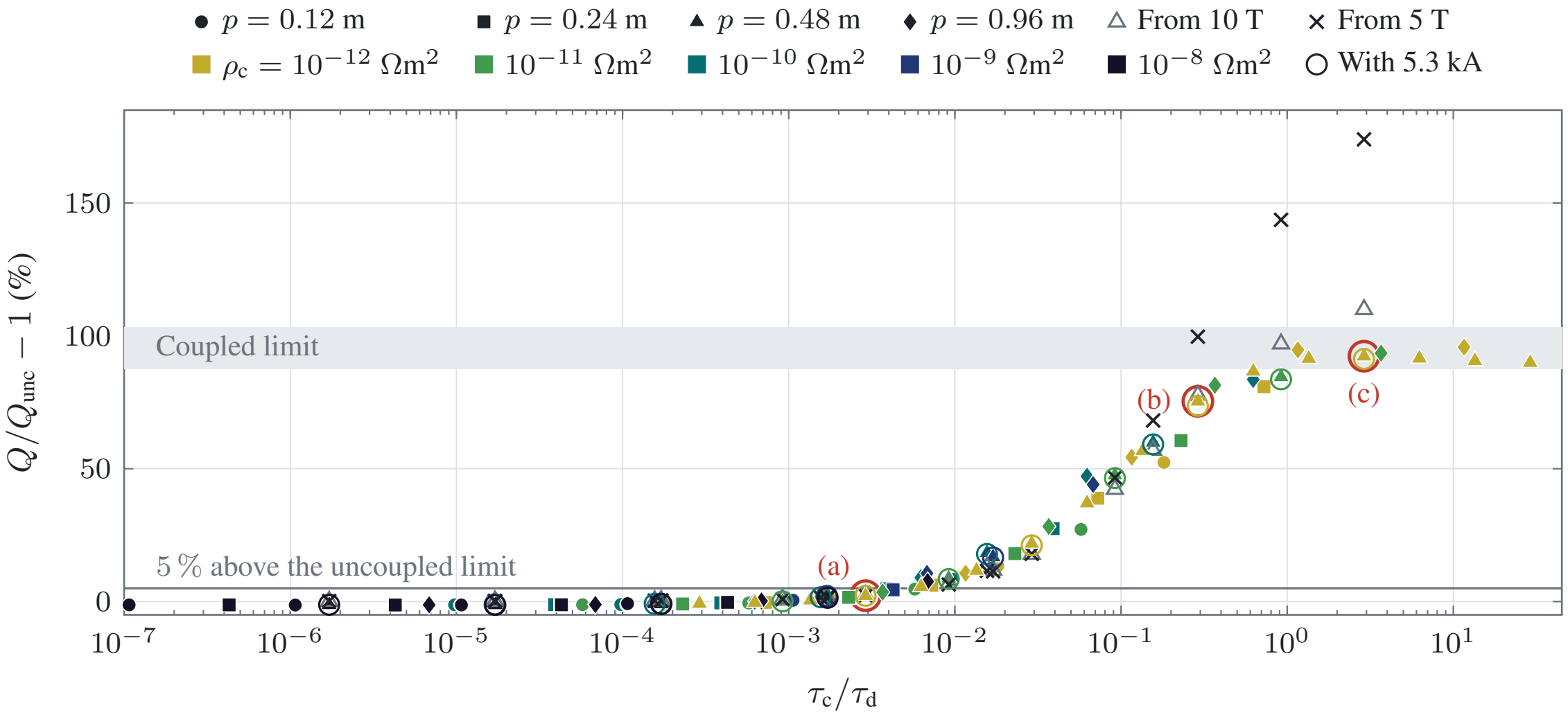

Figure~\ref{fig:master_curve} shows the relative difference between the loss of the twisted cable and the uncoupled limit, against $\tau_\text{c}/\tau_\text{d}$. All the discharges from 20~T fall close to a single curve, with pitch lengths from 0.12 to 0.96~m, contact resistivities from $10^{-12}$ to $10^{-8}$~$\Omega$m$^2$ and $\tau_\text{d}$ from $1$~ms to $100$~s. These three parameters thus act mainly through the ratio $\tau_\text{c}/\tau_\text{d}$. The curve changes little with a higher transport current or a lower field, except at its coupled end, where the loss exceeds the coupled limit at low field (see below).

The curve gives a simple criterion: the loss is within $5\,\%$ of the uncoupled limit for $\tau_\text{c}/\tau_\text{d}$ below about $0.005$, i.e., for discharges slower than about $200\,\tau_\text{c}$. At 20~T, it is within $5\,\%$ of the coupled limit from $\tau_\text{c}/\tau_\text{d} \approx 1$. In between, over more than two decades, neither limit gives the loss, and the coupling currents must be computed.

In this range, discharges from 20~T with the same $\tau_\text{c}/\tau_\text{d}$ still differ by up to 20 percentage points. The ratio therefore indicates the coupling regime, but does not replace the computation of the loss. The spread comes from the transverse conductance, which decreases with the field at low contact resistivity, whereas $\tau_\text{c}$ is defined at zero field, and from the saturation of the coupling currents at the critical current of the tapes.

\begin{figure}[!ht]
\centering
\includegraphics[width=\linewidth]{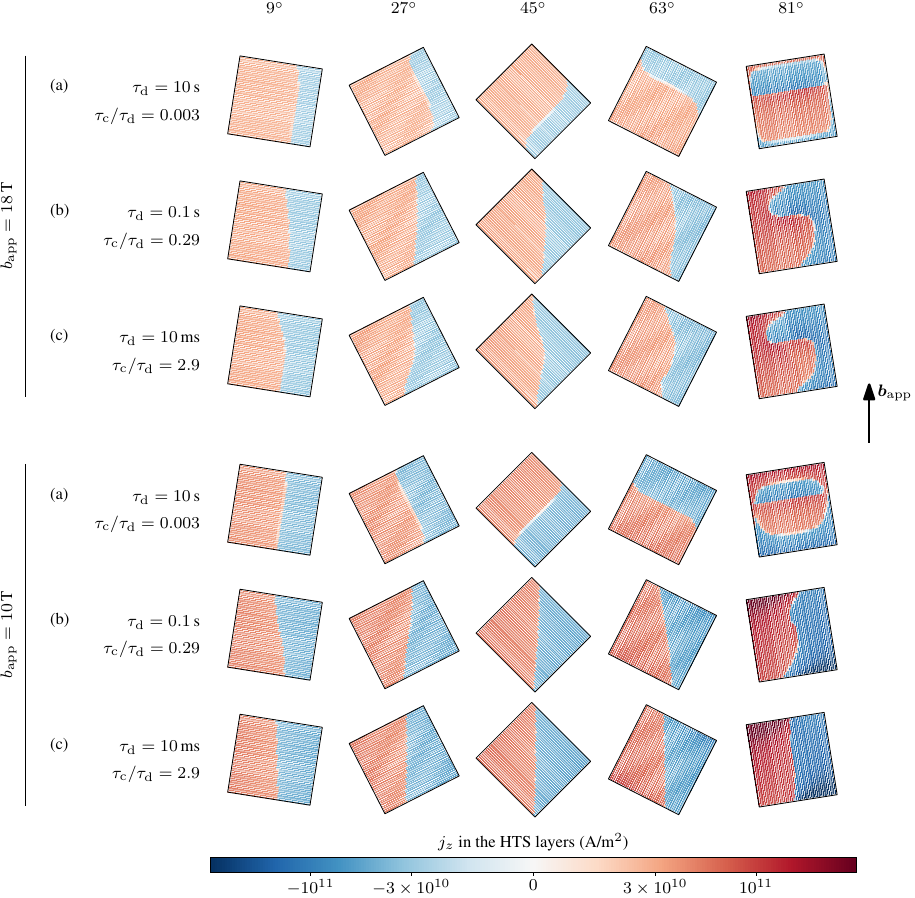}
\caption{Axial current density in the HTS layers of the 40-tape cable with $p = 0.48$~m and $\rhoc = 10^{-12}$~$\Omega$m$^2$ ($\tau_\text{c} = 29$~ms) at $4.2$~K, in discharges from 20~T with 4~kA, for (a)~$\tau_\text{d} = 10$~s, (b)~$0.1$~s and (c)~$10$~ms, marked in Fig.~\ref{fig:master_curve}, when the field has decayed to 18~T (top, $0.1\,\tau_\text{d}$ after the start of the decay, with $3.6$~kA) and to 10~T (bottom, $0.69\,\tau_\text{d}$, with 2~kA). Distributed CATI method with $K = 5$ slices, each drawn in the frame of the applied field $\bs$, at the angle from the normal to the tapes given above each column. The HTS layers are drawn 42 times thicker than they are for readability, and the colour scale, the same for all the panels, is proportional to the square root of $|j_z|$.}
\label{fig:maps40}
\end{figure}

Figure~\ref{fig:maps40} shows the current distributions in three of these discharges, marked (a) to (c) in Fig.~\ref{fig:master_curve}. When the field has decayed to 10~T, the tapes are uncoupled in the slow discharge (a). Each HTS layer screens on its own the change of the field component normal to it, with currents of opposite signs on the two halves of its width. In the fast discharge (c), the tapes are coupled. The stack screens the field change as a single conductor, with currents of opposite signs on either side of a plane parallel to the applied field, and the outer tapes carry large net currents. In the transition (b), the distribution is close to the coupled one, except on the slice where the field is nearly parallel to the tapes. Earlier in the decay, at 18~T, (b) and (c) are nearly identical, because less than $\tau_\text{c}$ has elapsed and the tapes are still coupled in both.

For quench protection, the ratio $\tau_\text{c}/\tau_\text{d}$ indicates which cables have extra loss from their coupling currents in a fast discharge. With $\tau_\text{d} = 10$~ms, the loss is within $5\,\%$ of the uncoupled limit only for $\tau_\text{c} \lesssim 50$~$\upmu$s, e.g., for $\rhoc \geq 10^{-8}$~$\Omega$m$^2$ at $p = 0.48$~m, or $\rhoc \geq 10^{-9}$~$\Omega$m$^2$ at $p = 0.12$~m. With $\rhoc \leq 10^{-10}$~$\Omega$m$^2$, all the considered cables are in the transition or in the coupled regime. In the coupled regime, the coupling currents roughly double the loss of the uncoupled limit at 20~T, and nearly triple it at 5~T.

Note that the two limits do not bound the loss. Fast discharges exceed the coupled limit, slightly at 20~T and by up to $37\,\%$ at 5~T, because the coupling currents of the twisted cable dissipate in the contacts and the normal conducting layers (Section~\ref{sec:disc_nontwisted}). In the fastest discharges, the currents also exceed the critical current of the HTS layers and partly flow in the normal conducting layers. The local heating that this causes is beyond the isothermal model used here.

\subsection{Twisted versus non-twisted cables}\label{sec:disc_nontwisted}
To compare the twisted cable with a non-twisted one, we choose the non-twisted cable with coupled tapes as the reference, as in~\cite{uglietti2020non,zappatore2023impact}. We consider a long and straight cable in a uniform field of fixed direction, with its tapes connected at both ends. Away from the terminals, the tapes then behave as coupled tapes, and the coupling currents driven by the field component parallel to the tapes screen the change of this component. This is the saturated regime of non-twisted conductors longer than their critical length~\cite{wilson1983superconducting}, discussed for stacks of tapes in~\cite{uglietti2020non}. The coupling currents only cross the contacts near the terminals, over a length that decreases with the rate of change of the field, from about two metres in slow ramps to about a centimetre in fast discharges for our cable (Eq.~\eqref{eq_app_lc} in Appendix~\ref{app:closed_form}). The comparison in this section is therefore local. It concerns the loss per unit length far from the terminals, as relevant, e.g., for the local heating in a discharge. In a winding, the coupling currents of a non-twisted cable also cross the contacts wherever the parallel field component changes along the conductor. The loss of whole windings is beyond the scope of this paper.

\begin{figure}[!ht]
\centering
\tikzsetnextfilename{cycles_discharges_angle}
\begin{tikzpicture}[font=\small]
\begin{groupplot}[paper, group style={group size=2 by 1, horizontal sep=1.2cm}, width=0.5\linewidth, height=5.4cm,
    xmin=0, xmax=90, xtick={0,15,30,45,60,75,90}, xlabel={Field angle $\theta$ ($\degree$)}]
\nextgroupplot[ymin=0, ymax=4.5, ylabel={Non-twisted / twisted}, title={(a) Slow discharge, $\tau_\text{d} = 10$~s}]
\addplot[sw1, densely dotted, mark=*, mark size=1.5pt, mark options={solid}] table[x=angle, y=cpl_B2_slow]{data/cycles_discharges_angle.txt};
\addplot[sw2, densely dotted, mark=*, mark size=1.5pt, mark options={solid}] table[x=angle, y=cpl_B5_slow]{data/cycles_discharges_angle.txt};
\addplot[sw3, densely dotted, mark=*, mark size=1.5pt, mark options={solid}] table[x=angle, y=cpl_B10_slow]{data/cycles_discharges_angle.txt};
\addplot[sw4, densely dotted, mark=*, mark size=1.5pt, mark options={solid}] table[x=angle, y=cpl_B14_slow]{data/cycles_discharges_angle.txt};
\addplot[sw5, densely dotted, mark=*, mark size=1.5pt, mark options={solid}] table[x=angle, y=cpl_B20_slow]{data/cycles_discharges_angle.txt};
\addplot[sw1, densely dashed] table[x=angle, y=unc_B2_slow]{data/cycles_discharges_angle.txt};
\addplot[sw2, densely dashed] table[x=angle, y=unc_B5_slow]{data/cycles_discharges_angle.txt};
\addplot[sw3, densely dashed] table[x=angle, y=unc_B10_slow]{data/cycles_discharges_angle.txt};
\addplot[sw4, densely dashed] table[x=angle, y=unc_B14_slow]{data/cycles_discharges_angle.txt};
\addplot[sw5, densely dashed] table[x=angle, y=unc_B20_slow]{data/cycles_discharges_angle.txt};
\addplot[figMuted, line width=0.6pt, domain=0:90, samples=2] {1};
\nextgroupplot[ymin=0, ymax=1.6, title={(b) Fast discharge, $\tau_\text{d} = 10$~ms},
    legend columns=5, legend style={at={(-0.12,1.15)}, anchor=south}]
\addplot[sw1, densely dotted, mark=*, mark size=1.5pt, mark options={solid}, forget plot] table[x=angle, y=cpl_B2_fast]{data/cycles_discharges_angle.txt};
\addplot[sw2, densely dotted, mark=*, mark size=1.5pt, mark options={solid}, forget plot] table[x=angle, y=cpl_B5_fast]{data/cycles_discharges_angle.txt};
\addplot[sw3, densely dotted, mark=*, mark size=1.5pt, mark options={solid}, forget plot] table[x=angle, y=cpl_B10_fast]{data/cycles_discharges_angle.txt};
\addplot[sw4, densely dotted, mark=*, mark size=1.5pt, mark options={solid}, forget plot] table[x=angle, y=cpl_B14_fast]{data/cycles_discharges_angle.txt};
\addplot[sw5, densely dotted, mark=*, mark size=1.5pt, mark options={solid}, forget plot] table[x=angle, y=cpl_B20_fast]{data/cycles_discharges_angle.txt};
\addplot[sw1, densely dashed, forget plot] table[x=angle, y=unc_B2_fast]{data/cycles_discharges_angle.txt};
\addplot[sw2, densely dashed, forget plot] table[x=angle, y=unc_B5_fast]{data/cycles_discharges_angle.txt};
\addplot[sw3, densely dashed, forget plot] table[x=angle, y=unc_B10_fast]{data/cycles_discharges_angle.txt};
\addplot[sw4, densely dashed, forget plot] table[x=angle, y=unc_B14_fast]{data/cycles_discharges_angle.txt};
\addplot[sw5, densely dashed, forget plot] table[x=angle, y=unc_B20_fast]{data/cycles_discharges_angle.txt};
\addplot[figMuted, line width=0.6pt, domain=0:90, samples=2, forget plot] {1};
\addlegendimage{sw1, line width=2pt}\addlegendentry{$b_\text{op} = 2$~T}
\addlegendimage{sw2, line width=2pt}\addlegendentry{$5$~T}
\addlegendimage{sw3, line width=2pt}\addlegendentry{$10$~T}
\addlegendimage{sw4, line width=2pt}\addlegendentry{$14$~T}
\addlegendimage{sw5, line width=2pt}\addlegendentry{$20$~T}
\addlegendimage{figInk, line width=1pt, densely dotted, mark=*, mark size=1.5pt, mark options={solid}}\addlegendentry{Coupled tapes}
\addlegendimage{figInk, line width=1pt, densely dashed}\addlegendentry{Uncoupled tapes}
\end{groupplot}
\end{tikzpicture}
\caption{Loss of the non-twisted cable (40-tape cable at $4.2$~K, with 4~kA following the field) with the field at the angle $\theta$ from the normal to the tapes, with coupled (dotted, with markers) and uncoupled (dashed) tapes, divided by that of the twisted cable ($p = 0.48$~m, $\rhoc = 10^{-12}$~$\Omega$m$^2$, $\tau_\text{c} = 29$~ms), for five field levels, (a)~in a slow discharge ($\tau_\text{c}/\tau_\text{d} = 0.003$) and (b)~in a fast one ($\tau_\text{c}/\tau_\text{d} = 2.9$).}
\label{fig:discharges_angle}
\end{figure}
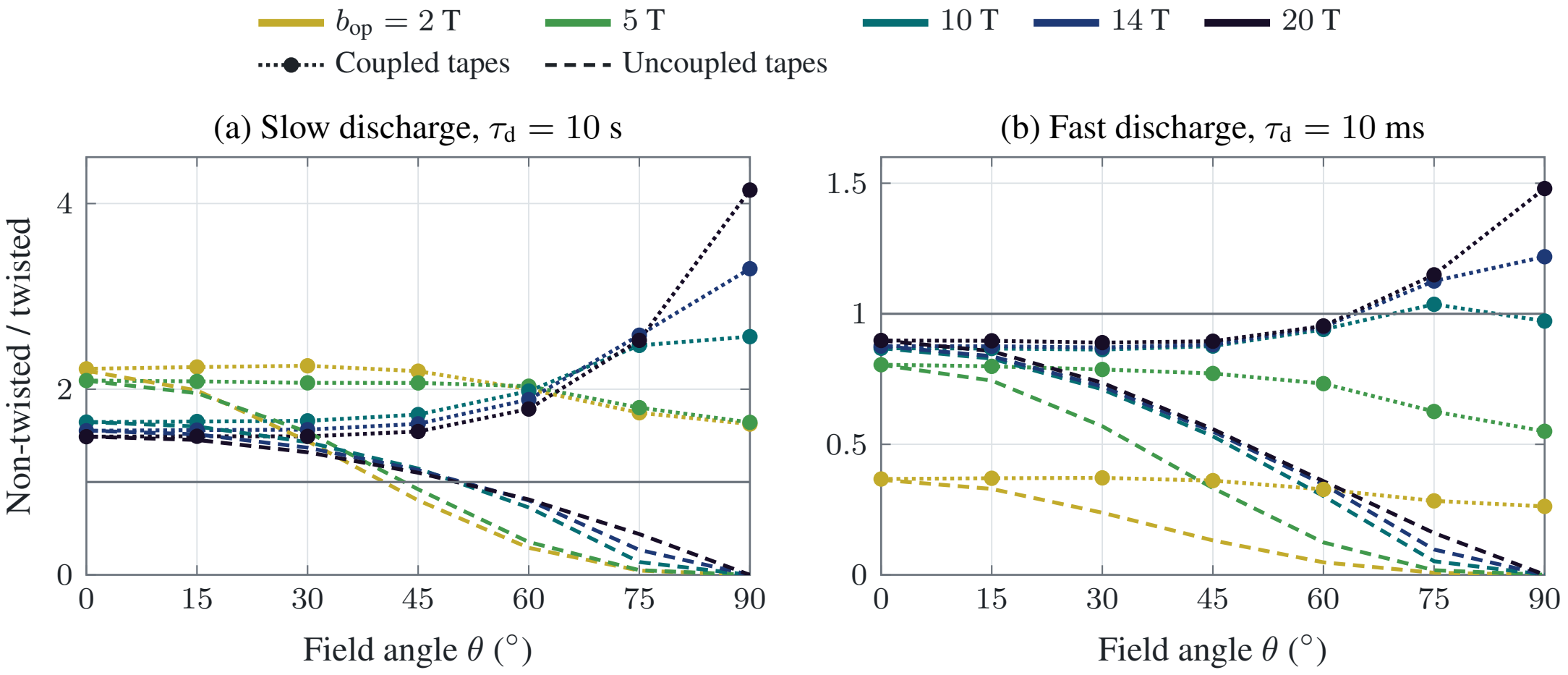

Figure~\ref{fig:discharges_angle} compares the non-twisted cable with the twisted cable of Fig.~\ref{fig:maps40} ($p = 0.48$~m, $\rhoc = 10^{-12}$~$\Omega$m$^2$, $\tau_\text{c} = 29$~ms) at all field angles, in a slow and in a fast discharge. In the slow discharge ($\tau_\text{d} = 10$~s), the loss of the twisted cable is close to the uncoupled limit, and the non-twisted cable with coupled tapes dissipates more at all angles. With the field normal to the tapes ($\theta = 0\degree$), the ratio goes from $2.2$ at 2~T to $1.5$ at 20~T, and it changes little up to about $45\degree$. With the field parallel to the tapes, the non-twisted cable screens the field as a whole, with currents that close through the terminals, and the ratio goes from $1.6$ at 2~T to $4.1$ at 20~T.

At high field, the ratio with the field normal to the tapes is close to $\pi/2 \approx 1.57$, the value obtained when the loss is proportional to the field component normal to the tapes~\cite{takayasu2012hts,grilli2015numerical,uglietti2020non}. From this value, it was concluded in~\cite{uglietti2020non} that twisting reduces the hysteresis loss of a stack by less than $36\,\%$. The ratio is slightly lower here because $\jc$ increases towards the parallel orientation (Appendix~\ref{app:materials}). It is higher at low field, where the stack is not fully penetrated and the loss grows faster than the normal field component, as also found for a single tape in~\cite{grilli2015numerical}.

In the fast discharge ($\tau_\text{d} = 10$~ms), the twisted cable is coupled, and the comparison is reversed at most angles. At 20~T, its loss is close to the coupled limit, and the non-twisted cable dissipates from $0.9$ times as much with the field normal to the tapes to $1.5$ times as much with the field parallel to them. At lower field levels, the twisted cable exceeds the coupled limit more and more (Section~\ref{sec:disc_regimes}), and the ratio decreases at all angles, to about $0.3$ at 2~T.

The dashed lines in Fig.~\ref{fig:discharges_angle} give the loss of a non-twisted cable whose tapes are maintained fully uncoupled, as an idealized case. It is almost the same as with coupled tapes when the field is normal to the tapes, and it nearly vanishes as the field becomes parallel to them. It is lower than the loss of the twisted cable above about 40 to $50\degree$ in the slow discharge, and at all angles in the fast one.

\begin{figure}[!ht]
\centering
\tikzsetnextfilename{cycles_map_loss}
\begin{tikzpicture}[font=\small]
\pgfplotsset{strip/.style={paper, scale only axis, width=5.2cm, height=2.15cm, xmin=0.01, xmax=1000, xtick={0.01,0.1,1,10,100,1000}}}
\begin{loglogaxis}[papermap, name=a, ylabel={$b_\text{op}$ (T)}, yticklabels={2,3,5,7,10,14,20}, title={(a) Total loss},
    colorbar, colormap name=loss_map, point meta min=0, point meta max=3.4771,
    colorbar style={mapbar, ytick={0,0.4771,1,1.4771,2,2.4771,3,3.4771}, yticklabels={1,,10,,100,,1000,}, xshift=-0.2cm, title={J/m}}]
\addplot graphics[xmin=0.01, xmax=1000, ymin=2, ymax=20] {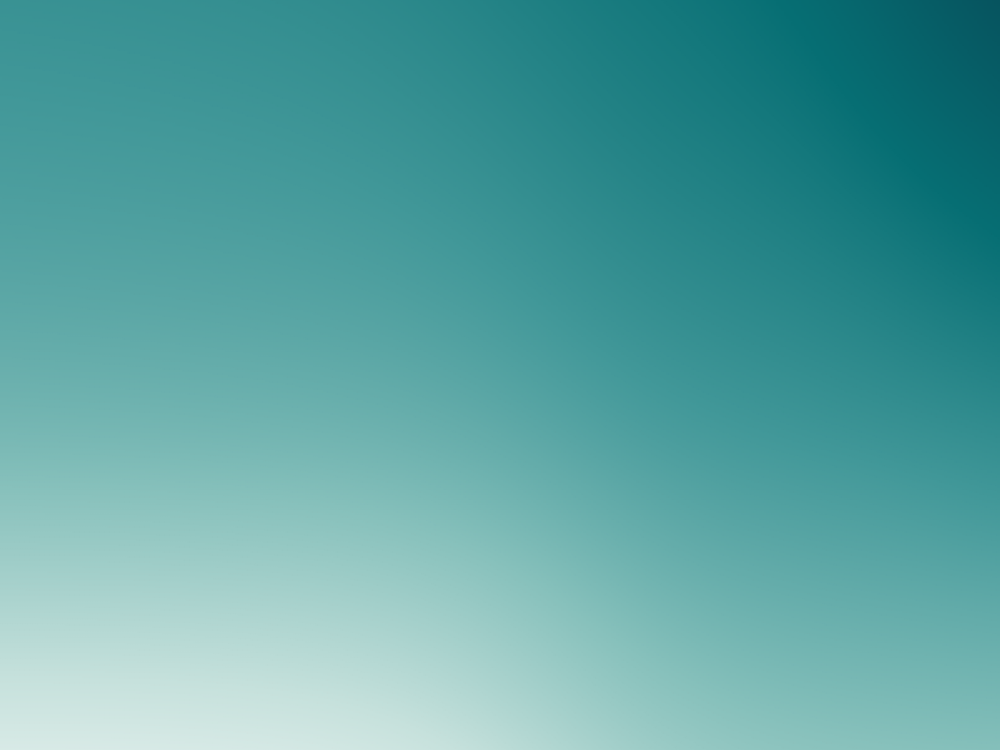};
\addplot[contour] table[x=qx, y=qy]{data/cycles_map_lines.txt};
\addplot[figInk, line width=2.6pt] table[x=dx, y=dy]{data/cycles_map_lines.txt};
\addplot[white, line width=1.6pt] table[x=dx, y=dy]{data/cycles_map_lines.txt};
\addplot[maplabel] table[x=qlx, y=qly, meta=qlab]{data/cycles_map_labels.txt};
\addplot[maplabel] table[x=rlx, y=rly, meta=rlab]{data/cycles_map_labels.txt};
\draw[figMark, line width=0.7pt] (axis cs:0.01,3) -- (axis cs:1000,3) (axis cs:0.01,14) -- (axis cs:1000,14);
\end{loglogaxis}
\begin{loglogaxis}[strip, name=b1, at={($(a.north east)+(2.75cm,0)$)}, anchor=north west, title={(b) $b_\text{op} = 14$~T},
    xticklabels={}, ymin=10, ymax=1e4, ytick={10,100,1000,10000}, yticklabels={$10$,$10^{2}$,$10^{3}$,$10^{4}$},
    legend columns=4, legend style={at={(1,1.32)}, anchor=south east, /tikz/every even column/.append style={column sep=0.3em}}]
\addplot[figInk] table[x=x, y=tot_B14]{data/cycles_map_curves.txt};
\addplot[figHTS] table[x=x, y=hts_B14]{data/cycles_map_curves.txt};
\addplot[figTr] table[x=x, y=tr_B14]{data/cycles_map_curves.txt};
\addplot[figAx] table[x=x, y=ax_B14]{data/cycles_map_curves.txt};
\legend{Total, HTS layers, Transverse, Axial}
\end{loglogaxis}
\begin{loglogaxis}[strip, name=b2, at={($(a.south east)+(2.75cm,0)$)}, anchor=south west, title={(c) $b_\text{op} = 3$~T},
    xlabel={$1/\tau_\text{d}$ (s$^{-1}$)}, ymin=0.5, ymax=500, ytick={1,10,100}, yticklabels={$1$,$10$,$10^{2}$}]
\addplot[figInk] table[x=x, y=tot_B3]{data/cycles_map_curves.txt};
\addplot[figHTS] table[x=x, y=hts_B3]{data/cycles_map_curves.txt};
\addplot[figTr] table[x=x, y=tr_B3]{data/cycles_map_curves.txt};
\addplot[figAx] table[x=x, y=ax_B3]{data/cycles_map_curves.txt};
\end{loglogaxis}
\node[rotate=90, font=\small, text=figInk] at ($(b2.north west)!0.5!(b1.south west)+(-0.85cm,0)$) {Loss (J/m)};
\end{tikzpicture}
\caption{Loss of the twisted 40-tape cable ($p = 0.48$~m, $\rhoc = 10^{-12}$~$\Omega$m$^2$, $\tau_\text{c} = 29$~ms) at $4.2$~K, with 4~kA following the field. (a)~Loss against the inverse of the discharge time constant and the field level before the discharge. Thin lines mark 10, 30, 100, 300 and 1000~J/m. White lines separate the regions where each component dominates. The values are interpolated smoothly (piecewise cubic), in logarithmic scales, between the runs, at the 7 field levels (2, 3, 5, 7, 10, 14, 20~T) and at 3 values of $\tau_\text{d}$ per decade. (b, c)~Total loss and its components for discharges from 14 and 3~T, the red lines of the map.}
\label{fig:map_loss}
\end{figure}
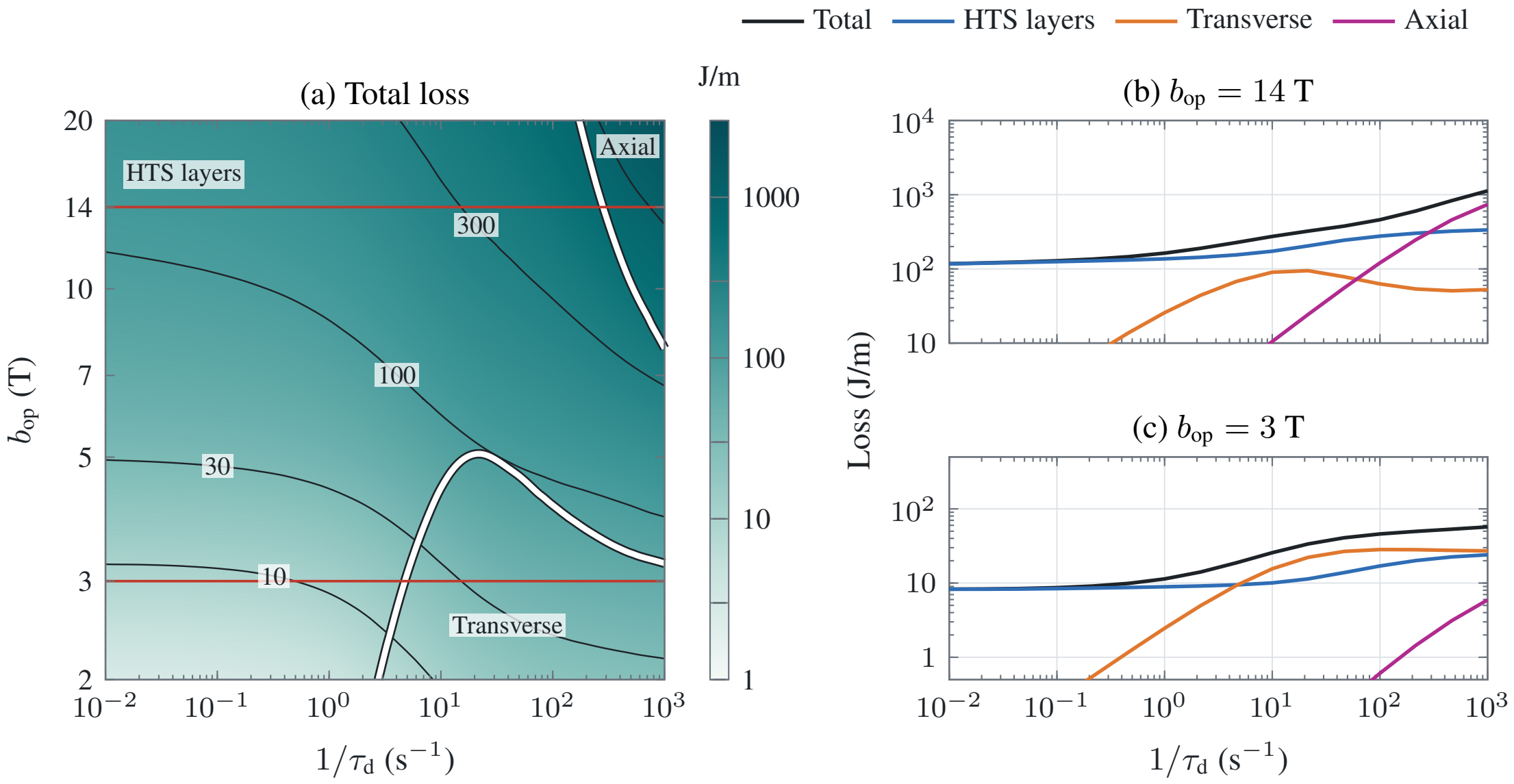

To get a broader picture, we extend the comparison to discharges with $b_\text{op}$ from 2 to 20~T, and $\tau_\text{d}$ from 1~ms to 100~s. Figure~\ref{fig:map_loss} shows the loss of the twisted cable. The loss in the HTS layers dominates over most of the map. The transverse loss dominates at low field levels for $\tau_\text{d}$ below about $0.2$~s, and the axial loss (eddy currents) at high field levels in the fastest discharges.

\begin{figure}[!ht]
\centering
\tikzsetnextfilename{cycles_map_discharges}
\begin{tikzpicture}[font=\small]
\begin{loglogaxis}[papermap, name=a, ylabel={$b_\text{op}$ (T)}, yticklabels={2,3,5,7,10,14,20}, title={(a) Field normal to the tapes ($0\degree$)}]
\addplot graphics[xmin=0.01, xmax=1000, ymin=2, ymax=20] {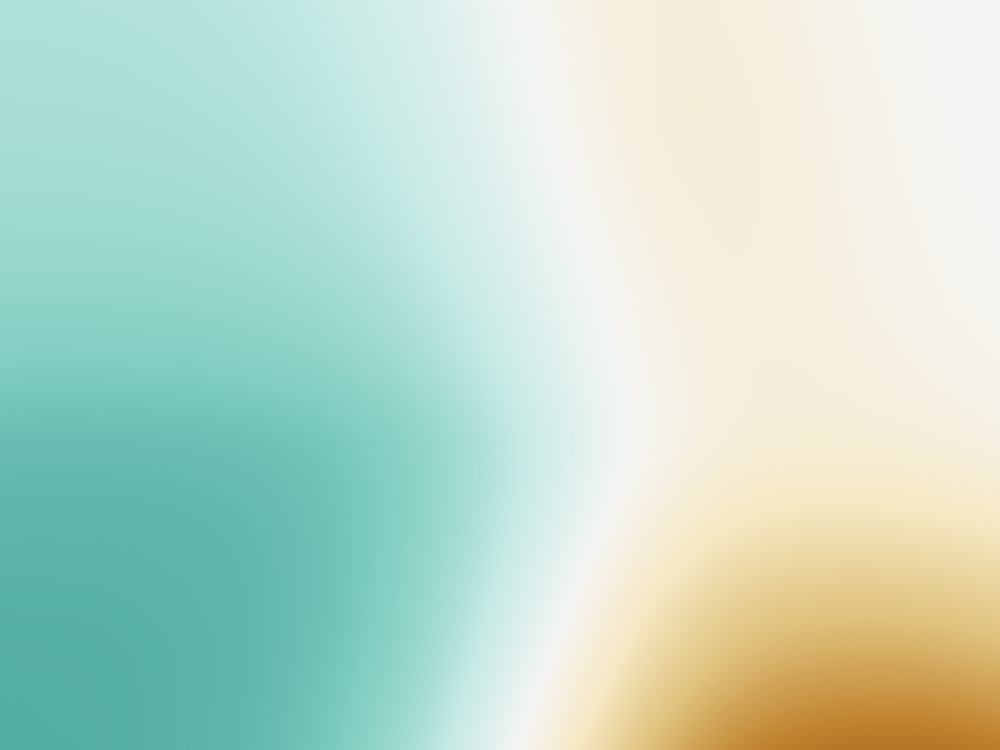};
\addplot[contour] table[x=ax, y=ay]{data/cycles_map_lines.txt};
\addplot[figInk, line width=1.4pt] table[x=a1x, y=a1y]{data/cycles_map_lines.txt};
\addplot[maplabel] table[x=alx, y=aly, meta=alab]{data/cycles_map_labels.txt};
\end{loglogaxis}
\begin{loglogaxis}[papermap, name=b, at={($(a.south east)+(0.75cm,0)$)}, anchor=south west, title={(b) Field parallel to the tapes ($90\degree$)},
    colorbar, colormap name=ratio_map, point meta min=-0.69897, point meta max=0.69897,
    colorbar style={mapbar, ytick={-0.60206,-0.30103,0,0.30103,0.60206}, yticklabels={$0.25$,$0.5$,$1$,$2$,$4$}, ylabel={Non-twisted / twisted}}]
\addplot graphics[xmin=0.01, xmax=1000, ymin=2, ymax=20] {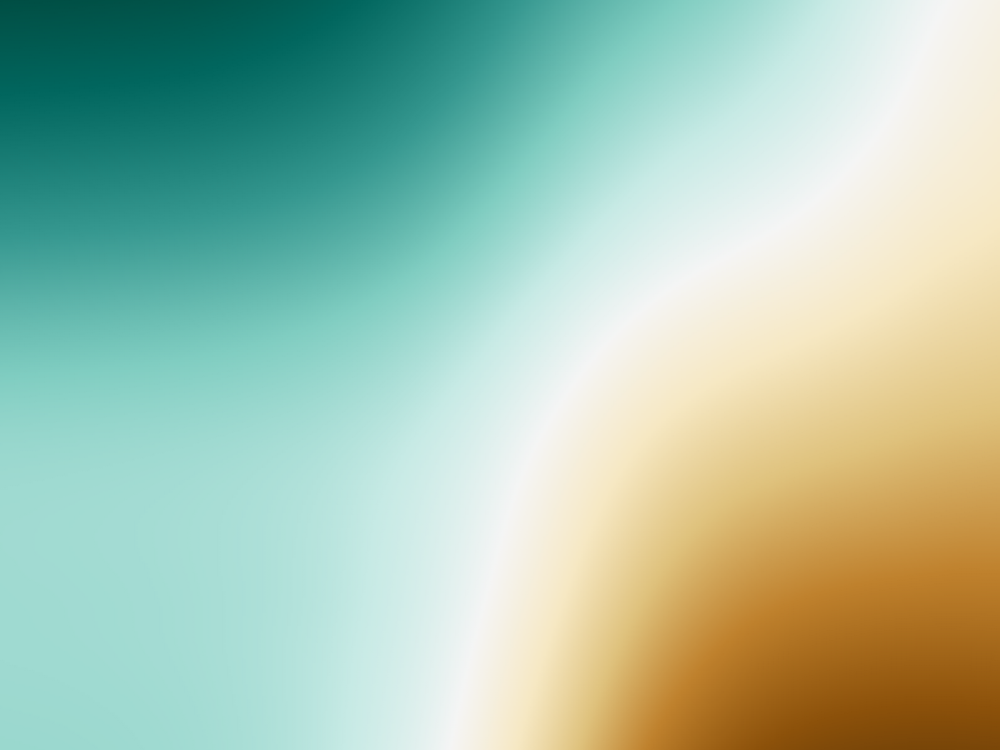};
\addplot[contour] table[x=bx, y=by]{data/cycles_map_lines.txt};
\addplot[figInk, line width=1.4pt] table[x=b1x, y=b1y]{data/cycles_map_lines.txt};
\addplot[maplabel] table[x=blx, y=bly, meta=blab]{data/cycles_map_labels.txt};
\end{loglogaxis}
\end{tikzpicture}
\caption{Loss of the non-twisted cable with coupled tapes, with the field normal (a) and parallel (b) to the tapes, divided by that of the twisted cable of Fig.~\ref{fig:map_loss} ($p = 0.48$~m, $\rhoc = 10^{-12}$~$\Omega$m$^2$, $\tau_\text{c} = 29$~ms), against the inverse of the discharge time constant and the field level before the discharge. The thick line marks a ratio of 1. Interpolated as the map of Fig.~\ref{fig:map_loss}.}
\label{fig:map_discharges}
\end{figure}
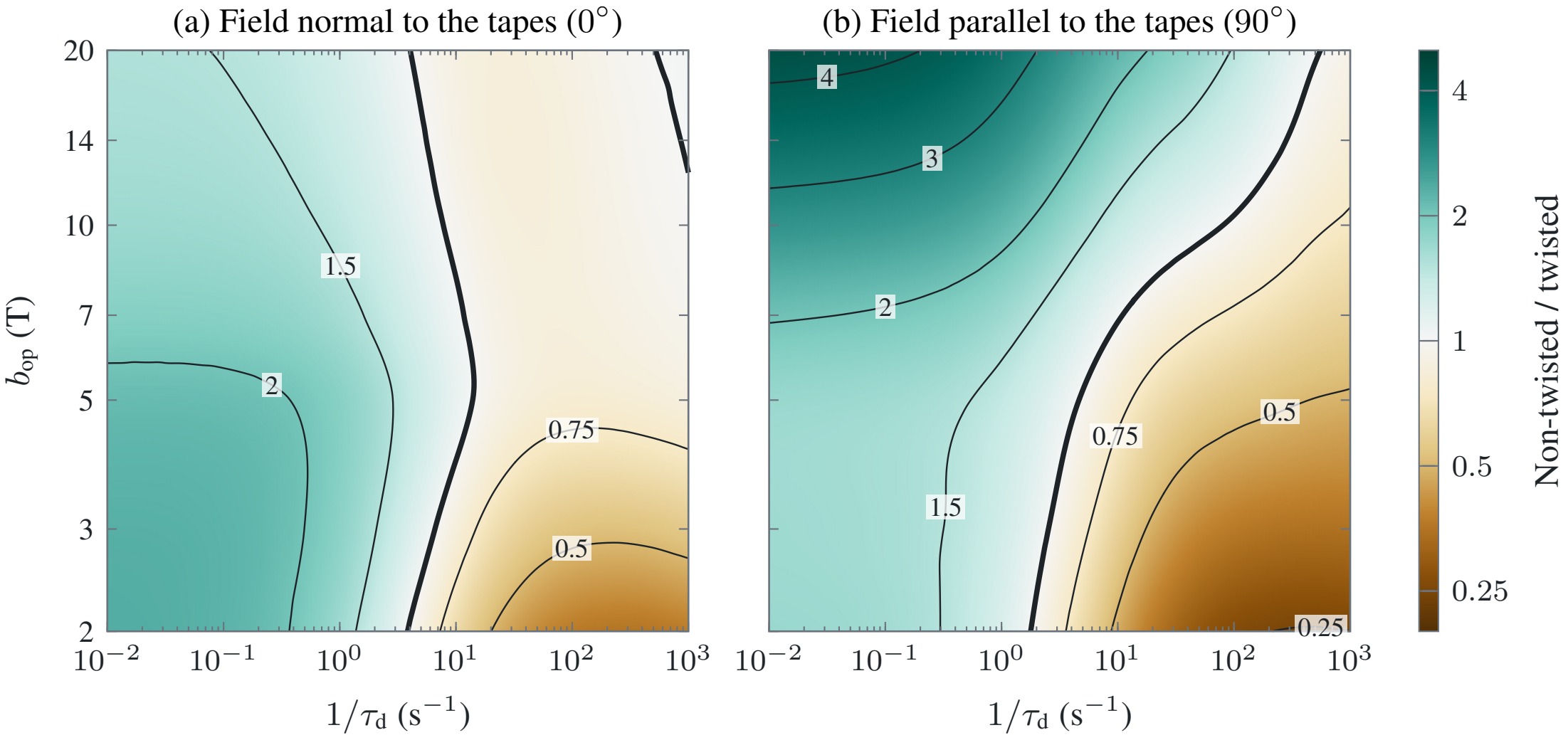

Figure~\ref{fig:map_discharges} compares this loss with that of the non-twisted cable with coupled tapes. With the field normal to the tapes (of the non-twisted cable), the twisted cable dissipates less for $\tau_\text{d}$ larger than $0.07$ to $0.26$~s, depending on the field level, i.e., for $\tau_\text{c}/\tau_\text{d}$ below $0.1$ to $0.4$. With the field parallel to the tapes, the break-even point depends much more on the field level, from $\tau_\text{d} \approx 0.6$~s at 2~T to 2~ms at 20~T. In the slowest discharges, the ratios are within $5\,\%$ of those of Fig.~\ref{fig:discharges_angle}(a). In the fastest ones, the twisted cable dissipates up to 4 times as much at 2~T. These large ratios at low field levels involve little loss, however. From 2~T, the twisted cable dissipates at most 25~J/m, against 155 to 2000~J/m from 20~T.

At low field, the loss of the twisted cable is higher in fast discharges because of its transverse currents. When the field drops in less than $\tau_\text{c}$, the coupling currents screen it and store magnetic energy. They then decay with the time constant $\tau_\text{c}$, and dissipate this energy in the contacts and in the normal conducting layers, as the current of an inductive circuit does in its resistance. As in such a circuit, the dissipated energy should not depend on the resistance, and should hence remain when $\rhoc$ decreases. From 3~T, with $\tau_\text{d}$ up to 10~ms, the transverse currents dissipate about 28~J/m whatever $\tau_\text{d}$ (Fig.~\ref{fig:map_loss}(c)), i.e., half of the magnetic energy $b_\text{op}^2 a/(2\mu_0)$ of the applied field over the cross-section of the stack. The non-twisted cable with coupled tapes has no such loss, since its screening currents flow in the HTS layers and close through ideal terminals. At higher field, the coupling currents are limited by the critical current of the tapes, and the transverse loss is a smaller part of the field energy.

The practical implication of Figs.~\ref{fig:discharges_angle} and~\ref{fig:map_discharges}, for the case considered here, is that the non-twisted cable can have a less favourable loss behaviour in both operating regimes, although for different reasons. At low rates, the non-twisted cable dissipates more energy, by up to a factor of four and typically around a factor of two, compared with the twisted cable. This results in increased heat deposition during normal magnet operation. Conversely, during fast discharges and with a low contact resistivity such as here, the non-twisted cable dissipates, on average over the field angle, about as much as the twisted one at 20~T, but only a third as much at 2~T (for $\tau_\text{d} = 10$~ms). This is a drawback if the magnet protection relies on the transient loss to spread the quench~\cite{ravaioli2014new,Ravaioli2025Shift}.

\FloatBarrier
\section{Conclusion and outlook}\label{sec_conclusion}

We proposed the distributed CATI method for computing the transient loss in twisted stacked-tape cables. Along one twist pitch, the cable is represented by a number ($K$) of 2D models of the axial currents, alternating with $K$ 2D models of the transverse currents, each coupled with its neighbours over the whole conducting domain. This coupling follows from the 3D equations, under the assumptions summarized in Section~\ref{sec:assumptions}. The method accounts at once for the loss in the HTS layers, the eddy currents in the normal conducting layers, the coupling currents, and the transport current. It generalizes the original CATI method with circuit coupling~\cite{dular2024coupled}, in which the coupling is restricted to the HTS layers. With this restriction, the original method fails for stacks with contact resistance between the tapes.

For linear materials, the distributed CATI method agrees with an exact helicoidal model within a few percent for practical pitch lengths, with an error roughly inversely proportional to the square of the twist pitch length. With nonlinear HTS layers, it reproduces the two limits given by cables with fully uncoupled tapes at low rates and fully coupled tapes at high rates, and computes the transition between them in agreement with a 3D model of one pitch, within about $1\,\%$ on the loss. On the same hardware, it is more than an order of magnitude faster than the converged 3D model, already for five tapes, which makes detailed parametric studies possible. We showed that three slices ($K=3$) are enough when the first slice sees the field at $45\degree$ from the normal to the tapes.

We then applied the method to a 40-tape cable carrying a transport current and simulated its response during discharges of various rates. We found that the loss above the uncoupled limit depends mainly on the ratio between a coupling time constant and the discharge time constant. The coupling time constant depends on the material properties and the geometry of the cable and is obtained from one static computation on the cross-section. The uncoupled limit holds only for discharges at least about 200 times slower than the coupling time constant, and the coupled limit is reached, at high field, for discharges faster than this time constant. In between, neither limit is reliable and the coupling currents must be computed, e.g., with the proposed distributed CATI method. For low contact resistivities, the fast discharges achieved with quench protection techniques are in this intermediate regime or in the coupled one.

Finally, to illustrate the use of the method, we compared the twisted cable with a non-twisted one whose tapes are coupled, far from the terminals and in a uniform field. At low rates, the non-twisted cable dissipates about twice as much on average over the field angle, which increases the load on the cryogenic system in normal operation. In fast discharges, with a low contact resistivity, it dissipates about as much at high field and less at low field, which leaves less heat for a quench protection system based on the transient loss.

The distributed CATI method, as presented here, describes a long cable with the same conditions in every pitch and a uniform temperature. It leaves out the terminals, and the changes of the critical current and of the field along the cable, although the latter also drive coupling currents across the contacts of non-twisted cables. It also neglects the magnetic field generated by the transverse currents, which screens them at high frequency. Models of the terminals, for instance with lumped joint resistances~\cite{takayasu2016present,li2020coupling}, and a coupling with the thermal problem would extend the method towards quench protection studies, where the fastest discharges drive the tapes above their critical current and heat them locally. Both are left for future work. The method can also be applied or adapted to other configurations with a different cross-section or different material properties along the cable, such as striated tapes, whose filaments are also coupled~\cite{gomory2026coupling}, tapes with local defects, and stacks with non-uniform gaps~\cite{chen2024high} or with shunts.

\section*{Acknowledgment}

This work was supported by the CERN High-Field Magnet (HFM) programme. J. Dular is a Postdoctoral Researcher of the Fonds de la Recherche Scientifique – FNRS. L. Denis is a Research Fellow of the Fonds de la Recherche Scientifique – FNRS.

During the preparation of this work, the authors used Claude (Anthropic, Opus 5.5 and 5.6) to help develop and test parts of the numerical models and analysis scripts, to set up, run and post-process simulations, to check references, and to draft and edit parts of the text. The authors reviewed, revised and verified all AI-assisted content, and take full responsibility for the content of this article.

\appendix
\makeatletter
\def\thesection{\Alph{section}}
\def\appendix@prefix{Appendix }
\ifiopjournal
\def\appendix@prefix@section{\appendix@prefix}
\renewcommand\@seccntformat[1]{\csname appendix@prefix@#1\endcsname\csname the#1\endcsname. }
\else
\ifcsname NR@sect\endcsname\def\appendix@sectmacro{NR@sect}\else\def\appendix@sectmacro{@sect}\fi
\expandafter\patchcmd\csname\appendix@sectmacro\endcsname
  {\edef\@svsec{\csname the#1\endcsname. }}
  {\edef\@svsec{\ifnum#2=\@ne\appendix@prefix\fi\csname the#1\endcsname. }}
  {}{\PackageWarningNoLine{hts_stack}{Appendix heading patch failed}}
\fi
\makeatother
\section{Material properties}\label{app:materials}

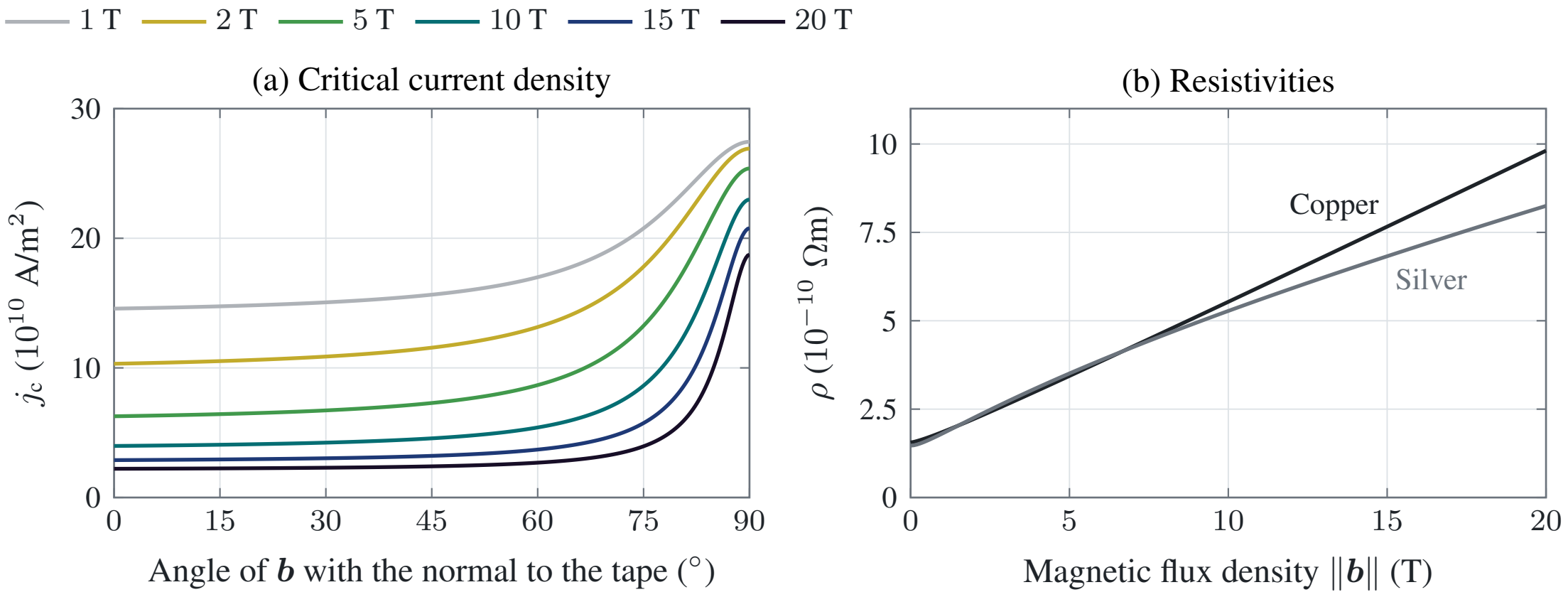
\begin{figure}[!ht]
\centering
\tikzsetnextfilename{materials}
\begin{tikzpicture}[font=\small]
\begin{groupplot}[paper, group style={group size=2 by 1, horizontal sep=1.5cm}, width=0.49\linewidth, height=5.2cm, scaled ticks=false]
\nextgroupplot[xmin=0, xmax=90, xtick={0,15,30,45,60,75,90}, ymin=0, ymax=3e11, ytick={0,1e11,2e11,3e11}, yticklabels={0,10,20,30},
    xlabel={Angle of $\b$ with the normal to the tape ($\degree$)}, ylabel={$\jc$ ($10^{10}$~A/m$^2$)}, title={(a) Critical current density},
    legend columns=6, legend style={at={(0.5,1.15)}, anchor=south, /tikz/every even column/.append style={column sep=0.3em}}]
\addplot[figMuted!55, restrict x to domain=0:90] table[x=theta, y=Jc_1T]{data/jc_fujikura_4K.txt};
\addplot[sw1, restrict x to domain=0:90] table[x=theta, y=Jc_2T]{data/jc_fujikura_4K.txt};
\addplot[sw2, restrict x to domain=0:90] table[x=theta, y=Jc_5T]{data/jc_fujikura_4K.txt};
\addplot[sw3, restrict x to domain=0:90] table[x=theta, y=Jc_10T]{data/jc_fujikura_4K.txt};
\addplot[sw4, restrict x to domain=0:90] table[x=theta, y=Jc_15T]{data/jc_fujikura_4K.txt};
\addplot[sw5, restrict x to domain=0:90] table[x=theta, y=Jc_20T]{data/jc_fujikura_4K.txt};
\legend{$1$~T, $2$~T, $5$~T, $10$~T, $15$~T, $20$~T}
\nextgroupplot[xmin=0, xmax=20, xtick={0,5,10,15,20}, ymin=0, ymax=1.1e-9, ytick={0,2.5e-10,5e-10,7.5e-10,1e-9}, yticklabels={0,2.5,5,7.5,10},
    xlabel={Magnetic flux density $\|\b\|$ (T)}, ylabel={$\rho$ ($10^{-10}$~$\Omega$m)}, title={(b) Resistivities},
    ]
\addplot[figInk] table[x=B, y=rho_Cu]{data/resistivity_4K.txt};
\addplot[figMuted] table[x=B, y=rho_Ag]{data/resistivity_4K.txt};
\node[font=\footnotesize, text=figInk, anchor=south east, inner sep=2pt] at (axis cs:15,7.6e-10) {Copper};
\node[font=\footnotesize, text=figMuted, anchor=north west, inner sep=2pt] at (axis cs:15,6.7e-10) {Silver};
\end{groupplot}
\end{tikzpicture}
\caption{Material properties of the nonlinear simulations, at $4.2$~K. (a)~Critical current density of the HTS layers for six magnetic flux density amplitudes, symmetric with respect to $90\degree$ (field parallel to the tape). (b)~Resistivities of copper and silver.}
\label{fig:materials}
\end{figure}

The nonlinear simulations use the material properties of the STEAM material library~\cite{zachou2024}, at $4.2$~K. Figure~\ref{fig:materials}(a) shows the critical current density of the HTS layers, from the fit of~\cite{fleiter2014parameterization} for Fujikura tapes (function name: \texttt{CFUN\_HTS\_JcFit\_Fujikura\_v1}), as a function of the angle between the magnetic flux density and the normal to the tape. Figure~\ref{fig:materials}(b) shows the resistivities of copper (\texttt{CFUN\_rhoCu\_NIST\_v3})~\cite{simon1992properties} and silver (\texttt{CFUN\_rhoAg\_v1})~\cite{smith1995low}, with RRR~$=100$, as a function of the magnetic flux density. The resistivity of Hastelloy is $1.23\times10^{-6}$~$\Omega$m at $4.2$~K, independent of the field.

\section{Sampling error of the field angle}\label{app:starting_angle}

This appendix derives the error of the distributed CATI model due to the sampling of the field angle by the slices, shown in Fig.~\ref{fig:nonlinear_K} of Section~\ref{sec:verif_slices}. Slice $k$ of the CATI model, $k = 1, \dots, K$, is at $z_k = (k-1)\,p/K$, where the tapes are rotated by $(k-1)\,360\degree/K$. The field there makes an angle
\begin{align}
\theta_k = \theta_1 + (k-1)\,\frac{360\degree}{K}
\end{align}
with the normal to the tapes. When the twisted cable behaves locally as a non-twisted cable, i.e., at the two limits of Section~\ref{sec:verif_limits}, the distributed CATI model gives the average of the losses $Q(\theta_k)$ of the non-twisted cable over the $K$ slices, which all have the same length, whereas the exact value is the average of $Q(\theta)$ over \textit{all angles}, i.e., $\alpha_0$ in the Fourier series
\begin{align}\label{eq_app_fourier}
Q(\theta) = \sum_{m\geq 0} \alpha_m \cos(2m\theta) + \beta_m \sin(2m\theta).
\end{align}
The series has a period of $180\degree$ because the field angles $\theta$ and $\theta + 180\degree$ correspond to opposite fields, which give the same loss over a cycle.

\paragraph{Average over the slice angles.} Each term of the series is the real part of $(\alpha_m - \mathrm{i}\,\beta_m)\,e^{2\mathrm{i}m\theta}$. Its average over the slice angles is therefore
\begin{align}
\frac{1}{K}\sum_{k=1}^{K} \big[\alpha_m \cos(2m\theta_k) + \beta_m \sin(2m\theta_k)\big] &= \mathfrak{Re}\Big[(\alpha_m - \mathrm{i}\,\beta_m)\,e^{2\mathrm{i}m\theta_1}\,S_m\Big],\\
\text{with}\quad S_m &= \frac{1}{K}\sum_{k=1}^{K} \Big(e^{4\pi\mathrm{i}m/K}\Big)^{k-1}.
\end{align}
$S_m$ is the average of the powers of a $K$-th root of unity. If $2m$ is a multiple of $K$, all the terms are equal to 1, and $S_m = 1$. Otherwise, the geometric sum gives $S_m = (1 - e^{4\pi\mathrm{i}m})/\big(K(1 - e^{4\pi\mathrm{i}m/K})\big) = 0$. For odd $K$, $2m$ is a multiple of $K$ if and only if $m$ is. Only the harmonics $m = lK$, $l = 0, 1, 2, \dots$, remain:
\begin{align}
\frac{1}{K}\sum_{k=1}^{K} Q(\theta_k) = \alpha_0 + \sum_{l\geq 1} \big[\alpha_{lK} \cos(2lK\theta_1) + \beta_{lK}\sin(2lK\theta_1)\big].
\end{align}
The relative error with respect to $\alpha_0$ is the sum divided by $\alpha_0$. At leading order, $l = 1$, it is
\begin{align}\label{eq_starting_angle}
\frac{\alpha_K \cos(2K\theta_1) + \beta_K\sin(2K\theta_1)}{\alpha_0}.
\end{align}
The next terms are small because the harmonics of the loss decrease quickly with $m$: for the thick 5-tape cable with uncoupled tapes at $0.01$~Hz, $\alpha_3/\alpha_0 = -4.05\,\%$ and $\alpha_6/\alpha_0 = 0.065\,\%$. With the 7 angles of Section~\ref{sec:verif_limits}, the series has 7 terms ($m \leq 6$), so that the markers of Fig.~\ref{fig:nonlinear_K}, for $K = 3$, contain exactly the terms $l = 1$ and 2, and differ from Eq.~\eqref{eq_starting_angle} by less than $0.1\,\%$ of $\alpha_0$.

\paragraph{Symmetry.} The cross-section is symmetric with respect to the plane $x = 0$, whatever the position of the HTS layer in the thickness of the tape, and $\jc$ only depends on the angle between $\b$ and the normal to the tape. The loss is therefore the same for the field angles $\theta$ and $-\theta$, so that $\beta_m = 0$ for all $m$.

\paragraph{Odd number of slices.} For even $K$, $2m$ is a multiple of $K$ as soon as $m$ is a multiple of $K/2$, so that a lower harmonic, $\alpha_{K/2}$, already contributes. Indeed, the slices $k$ and $k + K/2$ are then at the angles $\theta_k$ and $\theta_k + 180\degree$, which give the same loss: only $K/2$ distinct angles remain. For odd $K$, the $K$ slice angles reduced modulo $180\degree$ are distinct and equally spaced by $D = 180\degree/K$, which makes the best use of the slices.

\paragraph{Dependence on the starting angle.} With $\beta_m = 0$, Eq.~\eqref{eq_starting_angle} reduces to $(\alpha_K/\alpha_0)\cos(2K\theta_1)$. For $\theta_1 = 0$, it is $\alpha_K/\alpha_0$. For $\theta_1 = D/2 = 90\degree/K$, $\cos(2K\theta_1) = \cos 180\degree = -1$, and the error is $-\alpha_K/\alpha_0$: the same magnitude with the opposite sign. It vanishes when $2K\theta_1 = 90\degree + n\,180\degree$, with $n$ an integer, i.e., for $\theta_1 = D/4 + nD/2$. For $\theta_1 = 45\degree$, $2K\theta_1 = 90\degree K$, which, for odd $K$, is $90\degree$ plus a multiple of $180\degree$: the leading term vanishes for any odd $K$. The next term, $l = 2$, then gives $\alpha_{2K}\cos(180\degree K)/\alpha_0 = -\alpha_{2K}/\alpha_0$, i.e., $-0.065\,\%$ for $K = 3$ in the case above.

\section{Transverse loss at low rates}\label{app:closed_form}

This appendix derives the transverse loss at low rates (the usual coupling loss) used in Section~\ref{sec:disc_regimes}. We keep assumptions (i) to (iv) of Section~\ref{sec:assumptions}, and consider an applied field that is uniform along the cable, with magnitude $b(t)$ and a fixed direction. We also make three assumptions. (L1)~The coupling currents are small enough for the HTS layers to remain below their critical current, together with the transport current, and they do not screen the applied field, i.e., the characteristic timescale of the applied-field variation is long compared with the coupling time constant. (L2)~The flux between two HTS layers is that of the applied field component parallel to the tapes, $b_\parallel = b\sin\theta$, with $\theta$ the local angle between $\b$ and the normal to the tapes. This neglects the screening of $b_\parallel$ by the HTS layers in between, within their small thickness. (L3)~The transverse currents fed by the axial eddy currents of the normal conducting layers are negligible.

In the frame of the tapes, this field makes the angle $\theta(z) = \theta_1 + 2\pi z/p$ with the normal to the tapes. Consider HTS layers $i$ and $j$, at positions $y_i$ and $y_j$ across the stack, with the potentials $\tilde V_i$ and $\tilde V_j$ (Section~\ref{sec:circuit}). A loop that runs along layer $i$ from $z$ to $z + \mathrm{d}z$, crosses to layer $j$, and returns along layer $j$ encloses the flux $b_\parallel\,(y_i - y_j)\,\mathrm{d}z$ of the field component parallel to the tapes. If the resistive voltages $\rho\,j_z$ of the two HTS layers are equal, Faraday's law on this loop, i.e., Eq.~\eqref{eq_faraday_perp} integrated from one layer to the other, gives
\begin{align}\label{eq_app_faraday}
\partial_z\big(\tilde V_i - \tilde V_j\big) = -\dot b\,\sin\theta(z)\,(y_i - y_j),
\end{align}
with $\dot b$ the time derivative of $b$, and, after integration along the cable,
\begin{align}\label{eq_app_gradient}
\tilde V_i - \tilde V_j = \frac{p}{2\pi}\,\dot b\,\cos\theta(z)\,(y_i - y_j).
\end{align}
The integration constant vanishes because a (non-zero) potential difference independent of $z$ would drive a transverse current independent of $z$, so that, by Eq.~\eqref{eq_div}, the net currents of some tapes would grow linearly along the cable, which assumption~(iv) of Section~\ref{sec:assumptions} excludes. The potentials of the HTS layers therefore vary linearly across the stack, with the gradient $g(z) = (p/2\pi)\,\dot b\cos\theta(z)$. It is largest where the field is normal to the tapes, after the stack has collected the flux of the parallel component over a quarter pitch.

By assumption~(L3), the TI problem is linear in the potentials of the HTS layers. Its power per unit length is therefore $G\,g(z)^2$, with $G$ the transverse conductance of Section~\ref{sec:disc_regimes} (in S\,m), obtained from the TI problem in which $\tilde V_i = g\,y_i$, with a uniform gradient $g$. Averaged over the pitch, with the average of $\cos^2\theta(z)$ being $1/2$, the transverse loss per unit length is
\begin{align}\label{eq_app_power}
\ptr = \frac{G\,p^2}{8\pi^2}\,\dot b^2.
\end{align}
Writing it as $2\tau_\text{c}a\dot b^2/\mu_0$, with $a$ the cross-section of the stack, gives the coupling time constant of Eq.~\eqref{eq_tau_c}. The approximation in that equation follows from $G = (N-1)\,w\,d/\rho_\text{eff}$ and $a \approx N w d$.

The derivation follows that for twisted multifilamentary wires~\cite{wilson1983superconducting}, whose time constant can be expressed as $\mu_0\,(p/2\pi)^2/(2\rho_\text{t})$, with $\rho_\text{t}$ the transverse resistivity of the matrix. For the same transverse resistivity, $\rho_\text{t} = \rho_\text{eff}$, the time constant of the stack is half as large. In the wire, the whole transverse field drives coupling currents across the composite, in a direction that turns with the field. In the stack, the HTS layers are equipotential across their width, and only the field component parallel to the tapes drives currents across the stack, hence the average of $\cos^2\theta$.

The transport current does not enter Eq.~\eqref{eq_app_power}. In the frame of the tapes, its own field is the same on every cross-section, so that it adds to $\partial_z(\tilde V_i - \tilde V_j)$ a term independent of $z$. Since the potentials are periodic, this term is balanced by differences of the resistive voltages of the HTS layers, which only change how the transport current is shared among the tapes.

Equation~\eqref{eq_app_power} agrees with the full model at low rates, with $G$ evaluated at the field of each instant. For a sinusoidal field of 2~T without transport current ($\rhoc = 10^{-10}$~$\Omega$m$^2$, $p = 0.12$ and $0.48$~m, $K = 3$), the transverse loss of the distributed CATI method is $0.5$ to $1.0\,\%$ below it up to 1~Hz. In the discharges of Section~\ref{sec:disc_regimes} with $\tau_\text{d} = 10$~s, the two agree within $4\,\%$ for $\tau_\text{c}/\tau_\text{d}$ up to $2\times10^{-4}$, except for $p = 0.12$~m with $\rhoc = 10^{-8}$~$\Omega$m$^2$, where assumption~(L3) fails (22\,\% above it, but only $4\times10^{-6}$ of the total loss). For larger ratios (faster discharges), Eq.~\eqref{eq_app_power} overestimates the transverse loss, e.g., by $3.7$ to $37\,\%$ from 20~T, for $\tau_\text{c}/\tau_\text{d}$ from $6\times10^{-4}$ to $0.012$.

\paragraph{Non-twisted cables.} We now estimate the length over which the coupling currents of a non-twisted cable cross the contacts, used in Section~\ref{sec:disc_nontwisted}. Without twist, $\theta$ is constant along the cable. For a straight cable of length $L$ centred at $z = 0$, in a uniform field, Eq.~\eqref{eq_app_faraday} gives, instead of Eq.~\eqref{eq_app_gradient}, a gradient that grows linearly from the centre, $g(z) = -\dot b_\parallel\,z$. If the tapes are connected only through the contacts, their net coupling currents vanish at both ends, which sets the integration constant to zero.

It is tempting to deduce a time constant from this gradient. The average of $z^2$ over the cable is $L^2/12$, so that the transverse loss per unit length is $\ptr = G L^2 \dot b_\parallel^2/12$. Writing it as $2\tau_L a\dot b_\parallel^2/\mu_0$ gives
\begin{align}\label{eq_app_tauL}
\tau_L = \frac{\mu_0\,G\,L^2}{24\,a} = \frac{2\pi^2}{3}\left(\frac{L}{p}\right)^2\tau_\text{c}.
\end{align}
This time constant is however only valid for short cables. It is not meaningful for the cable of a winding, because assumption~(L1) fails quickly as the cable gets longer.

To show this, we compute the currents that the gradient drives between the tapes. With a uniform transverse path, each of the $N-1$ interfaces between successive HTS layers carries the transverse current $G\,g/((N-1)\,d)$ per unit length, which gives the power $G g^2$. An outer tape exchanges current with one neighbour only. By Eq.~\eqref{eq_div} integrated over its cross-section, its net current $I_1$ therefore changes along the cable as $|\mathrm{d}I_1/\mathrm{d}z| = G\,|g(z)|/((N-1)\,d)$. Starting from zero at one end, it grows towards the centre of the cable, where it reaches
\begin{align}\label{eq_app_Imax}
I_{1,\max} = \frac{G\,\dot b_\parallel}{(N-1)\,d} \int_{-L/2}^{0} |z|\,\mathrm{d}z = \frac{G\,\dot b_\parallel L^2}{8\,(N-1)\,d}.
\end{align}

In a long cable, this current exceeds the critical current of the tape even at very low rates, and assumption~(L1) fails. Consider the 40-tape cable at 20~T with $\rhoc = 10^{-12}$~$\Omega$m$^2$, for which $G = 85$~S\,m, and take for the critical current of a tape its value in a perfectly parallel field, $I_{\text{c},1} = 1.2$~kA, which is an upper value. With $L = 100$~m, $I_{1,\max}$ exceeds $I_{\text{c},1}$ as soon as $\dot b_\parallel > 4\times10^{-5}$~T/s.

The coupling currents then saturate, and the cable is uniform along $z$ far from its ends. By Faraday's law on the loop above, the flux between two HTS layers can only change there through their resistive voltages. The tapes therefore screen the changes of the parallel field as coupled tapes, with net currents that do not cross the contacts, up to their critical current. The contacts only matter near the ends, where the net current of the outer tapes rises from zero to $I_{\text{c},1}$. In a stationary state, Eq.~\eqref{eq_app_Imax} with $I_{1,\max} = I_{\text{c},1}$ and $L/2 = l_\text{c}$ gives the length of this region,
\begin{align}\label{eq_app_lc}
l_\text{c} = \sqrt{\frac{2\,(N-1)\,d\,I_{\text{c},1}}{G\,\dot b_\parallel}}.
\end{align}
It has the form of the critical length of non-twisted multifilamentary conductors~\cite{wilson1983superconducting}, estimated for stacks of tapes in~\cite{uglietti2020non}. With the same values of $G$ and $I_{\text{c},1}$, it is about 2~m at the end of a ramp to 20~T in 1000~s, and about 7~mm at the start of a discharge from 20~T with $\tau_\text{d} = 10$~ms. The inner tapes follow over transition regions that we do not derive here.

\FloatBarrier

\ifiopjournal\else\section*{References}\fi %
\bibliographystyle{ieeetr}
\bibliography{references}

\end{document}